\pdfoutput=1
\documentclass[aip,jcp,reprint,amsmath,amssymb]{revtex4-2}
\usepackage[T1]{fontenc}
\usepackage{graphicx}
\usepackage{booktabs}
\usepackage{siunitx}
\usepackage{xcolor}
\usepackage{tikz}
\usepackage{longtable}
\usepackage{placeins}
\usepackage[colorlinks=true,allcolors=blue]{hyperref}
\DeclareSIUnit{\angstrom}{\text{\AA}}

\begin{document}

\title{Machine-learned electron density as a fast and accurate scattering model for X-ray and electron crystallography}

\author{Paolo Pegolo}
\email{paolo.pegolo@epfl.ch}
\affiliation{Laboratory of Computational Science and Modeling, EPFL, Lausanne, Switzerland}
\author{Joseph W. Abbott}
\affiliation{Laboratory of Computational Science and Modeling, EPFL, Lausanne, Switzerland}
\author{Rok Breznikar}
\affiliation{Biozentrum, Universit\"at Basel, Basel CH-4056, Switzerland}
\author{Michele Ceriotti}
\email{michele.ceriotti@epfl.ch}
\affiliation{Laboratory of Computational Science and Modeling, EPFL, Lausanne, Switzerland}
\author{Birger Dittrich}
\email{birger.dittrich@novartis.com}
\affiliation{Novartis Campus, Novartis Pharma AG, Postfach, Basel CH-4002, Switzerland}
\affiliation{Mathematisch-Naturwissenschaftliche Fakult\"at, Universit\"at Z\"urich, Winterthurerstrasse 190, Z\"urich CH-8057, Switzerland}

\begin{abstract}
Several types of diffraction experiments depend on scattering from the electron density (X-ray diffraction) or from the electrostatic potential generated by it (electron diffraction). 
Traditionally, structural refinement relies on an independent atom approximation, which dresses nuclear positions with the charge density of isolated atoms. 
Approaches that rely on the charge density predicted by electronic-structure calculations are more accurate, but require time-consuming quantum calculations, or the case-by-case construction of lookup tables of atom types. 
We show that a machine-learning model that predicts the ground-state electron density for a broad range of molecular systems makes it possible to achieve an accuracy on par with or better than that of fragment-based quantum calculations, at a fraction of the computational cost. 
We demonstrate the advantages of this approach on both small molecules and protein-ligand complexes, and on both X-ray and electron diffraction. The method can be combined with existing refinement software packages, and opens up new opportunities to extract more information from these experiments. Conversely, the accuracy of the model-driven refinements serves as experimental validation of the machine-learning scheme, and of the quantum calculations of the density it is trained on.
\end{abstract}

\maketitle

\section{Introduction}
\label{introduction}

The structure of most crystalline materials, as well as that of protein--ligand complexes, is determined by scattering experiments. Even though refinement against experimental scattering factors yields the position of atomic nuclei, these experiments actually probe quantities that depend explicitly on the electronic structure.
X-ray scattering factors are Fourier transforms of the electron density, and electron scattering factors are those of the electrostatic potential (ESP) generated by the density. In most crystallographic refinements, both are still described with the independent atom model (IAM)~\cite{kleemiss2021}, in which every atom is spherical and neutral, so that the density of bonds, lone pairs and $d$ orbitals is missing. In the IAM refinements of X-ray data, hydrogen atoms end up about 0.1\,\AA{} closer to their bonded atom than in structures determined by neutron diffraction~\cite{allen2010}, and the displacement parameters absorb part of the missing density. In electron diffraction (ED), the scattering at very low angles is dominated by net atomic charges~\cite{yonekura2015,yonekura2016,mahmoudi2025,suresh2024,kulik2022actad,kulik2025esp,shtyrov2026}, which the neutral atoms of the IAM cannot describe.

These systematic errors disappear when the scattering factors are computed from an aspherical electron density~\cite{jelsh1998tra,dittrich2008imp}. In multipole refinement~\cite{stewart1976,hansen1978,koritsanszky2001}, usually of X-ray data, the aspherical density is fitted with additional population parameters, which require data of charge-density quality~\cite{zhurov2008} that most experiments do not provide and are hard to determine in disordered structures. For routine data, aspherical scattering factors come instead from a quantum-chemical calculation~\cite{grabowsky2017} on each structure or from a lookup table of atom types. In Hirshfeld atom refinement (HAR)~\cite{jayatilaka2008,capelli2014}, the electron density of the structure is computed with quantum chemistry and split into atoms with Hirshfeld's stockholder partitioning~\cite{hirshfeld1977}. X--H bond lengths refined in this way from X-ray data alone are close to neutron values~\cite{woinska2016,fugel2018,sankolli2025}, without IAM artifacts such as apparent proton disorder~\cite{chalupna2026}. HAR is available in refinement tools such as NoSpherA2 and Olex2~\cite{kleemiss2021,dolomanov2009}, and has been extended to heavy elements~\cite{malaspina2019,kleemiss2025ecp}, periodic and embedded densities~\cite{ruth2022,chu2026phar,landeros2026}, other partitions~\cite{chodkiewicz2025exphar} and analytic scattering factors~\cite{kleemiss2024slater,seifert2026}, but its cost is that of a quantum-chemical calculation at every refinement cycle~\cite{brux2025benchmark}. In transferable aspherical atom models (TAAM)~\cite{brock1991ont,pichon-pesme1995onb,koritsanszky2002asp,dittrich2004asi}, the multipole parameters of each atom type come from a databank of experimental densities, as in ELMAM~\cite{pichon-pesme1995onb}, or of quantum-chemical ones, as in the invariom framework~\cite{dittrich2004asi,dittrich2013the} and MATTS~\cite{jarzembska2012ubdb,kumar2019ubdb,jha2022review,chodkiewicz2024tham}; a bond-oriented deformation density databank is available in \texttt{SHELXL}~\cite{luebben2019asp}. Databank models avoid quantum-chemical calculations and can be applied to disordered structures~\cite{dittrich2016inv}, but they cover only the atom types they list, and any other atom environment requires new calculations. Atom types also miss the small changes in the density caused by distortions of the geometry and by distant groups, so databanks should be seen as approximations of HAR.

Computing the density with density-functional theory (DFT) is routine for small molecules but rarely affordable for a whole protein--ligand complex. For proteins, HAR has so far been applied through fragmentation, as in fragHAR~\cite{bergmann2026}, and other aspherical protein refinements have used databanks~\cite{jelsch2000,guillot2008,muzet2003,paknia2026,femoen2026pydiscamb,dittrich2010rev,proepper2013inv}. Quantum chemistry of whole proteins enters refinement as geometric restraints (Q\textbar R~\cite{zheng2017qr,lundgren2024qr}, AQuaRef~\cite{aquaref2025}) rather than through the scattering factors, and recent differentiable refinement frameworks use the IAM~\cite{li2025sfcalculator,seidel2026torchref,fadini2026rocket}. In ED, multiple scattering is neglected in kinematical refinement, and including it requires a dynamical treatment~\cite{palatinus2015theory,palatinus2015tests,klar2023}, which in Jana2020~\cite{jana2020software} has been combined with TAAM~\cite{olech2024}, HAR~\cite{yoruk2025,chodkiewicz2024ice} and multipole~\cite{kumar2025tyrosine} scattering factors, whereas the dynamical refinement in Olex2~\cite{dolomanov2026}, the correction of measured intensities for multiple scattering~\cite{hopkins2026grond} and differentiable Bloch-wave refinement~\cite{malik2026diffbloch,colmey2026} use the IAM. In protein microED, the three-dimensional (3D) ED of protein microcrystals, dynamical scattering has been treated at most statistically~\cite{blum2021}, and quantum chemistry enters as restraints~\cite{lundgren2026ed}. No current scattering model has both the accuracy and the coverage of HAR at the cost of a databank lookup, especially for proteins and for ED.

Machine learning (ML) models of the electron density~\cite{grisafi2019,elsborg2025electra} trained on small systems transfer to larger ones~\cite{rackers2023}, and give densities close to DFT for whole protein--ligand complexes in seconds~\cite{pegolo2026density}. Because they predict the density of each structure, they are not limited to the atom types of a databank, and could replace the quantum-chemical calculations HAR relies on. These models, however, are often validated only against DFT densities~\cite{grisafi2019,fabrizio2019,lewis2021,rackers2023}, which do not necessarily match the density of a real molecule in a crystal. Diffraction data can provide such validation.

In this work, we compute the scattering factors of X-ray and ED refinements from an ML model of the electron density, trained on DFT densities of isolated molecules and applicable to the very diverse chemistry covered by the OMol25 dataset. The X-ray scattering factors follow from Hirshfeld partitioning of the density, as in HAR. The electron scattering factors are derived from the Mott--Bethe formula, as with the multipole model~\cite{gruza2020,olech2024}. Both are compatible with \texttt{SHELXL}~\cite{sheldrick2015} and Olex2.refine~\cite{bourhis2015,dolomanov2009}, and we also provide a GPU-compatible least-squares engine for X-ray and dynamical ED refinement based on PyTorch. X-ray refinements with the ML density reproduce DFT-based HAR on L-alanine, L-histidine, ibuprofen and thymidine. On 22 cryogenic structures, they improve the agreement factor $R_1$ by a median 26.1\,\% against the IAM with riding hydrogens, the usual protocol, are comparable to the MATTS databank, and bring X--H distances to within 24\,m\AA{} root-mean-square (RMS) of neutron values, against 134\,m\AA{} with the IAM. $R_1$ is lower than with the IAM for 3100 of 3201 structures from the Crystallography Open Database (COD) and for 75 of the 98 PDB proteins with data to 0.8\,\AA{} or better. In dynamical ED refinement, $R_\mathrm{free}$ (the $R_1$ of reflections held out from the refinement) is lowest with ML in four of five data sets. A single model evaluation takes seconds for a typical small-molecule unit cell and under two minutes for a protein of 6254 atoms on one GPU (Figure~\ref{fig:concept}b). At this cost, aspherical-atom refinement becomes affordable for dynamical ED and for whole proteins, including the protein--ligand complexes which provide crucial information to guide drug design~\cite{bauer_electrostatic_2019}.

\section{Results and Discussion}
\label{results_discussion}

\subsection{From the ML density to scattering factors}

The density model used here is a point-edge transformer (PET)~\cite{pet2023,bigi2026pushing,abbott2026unconstrained}, a deep neural network trained on the DFT electron densities of 4~million OMol25 molecules~\cite{omol25}. The model covers 83 elements (from H to Bi), with the total charge and spin multiplicity as inputs. For heavy elements (from Rb on), where the OMol25 calculations use effective core potentials, the model only predicts the valence density, to which a spherical core density is added when needed (Supporting Information, Section~\ref{ssec:formfactors}). As in earlier density models~\cite{grisafi2019,fabrizio2019,lewis2021,lou2026salted}, the model outputs, for any structure, the density-fitting (resolution-of-the-identity, RI) coefficients $c_{in\lambda\mu}$ of the electron density on an auxiliary basis of atom-centered functions $\varphi_{n\lambda\mu}$:
\begin{equation}
    \rho(\mathbf{r}) = \sum_{i n \lambda \mu} c_{i n \lambda\mu} \varphi_{n \lambda\mu}(\mathbf{r} - \mathbf{r}_i),
\end{equation}
where $i$ labels the atoms at positions $\mathbf{r}_i$, and each basis function is the product of a Gaussian radial function, labeled by $n$, and a spherical harmonic, labeled by $\lambda\mu$, here from the \texttt{def2-universal-jfit} basis~\cite{weigend2006}. A detailed description of this model, named PET-rho-OMol25, is given in a recent work~\cite{pegolo2026density}, together with benchmarks of its accuracy against reference DFT calculations.

\begin{figure*}[tb]
  \centering
  \includegraphics[width=\textwidth]{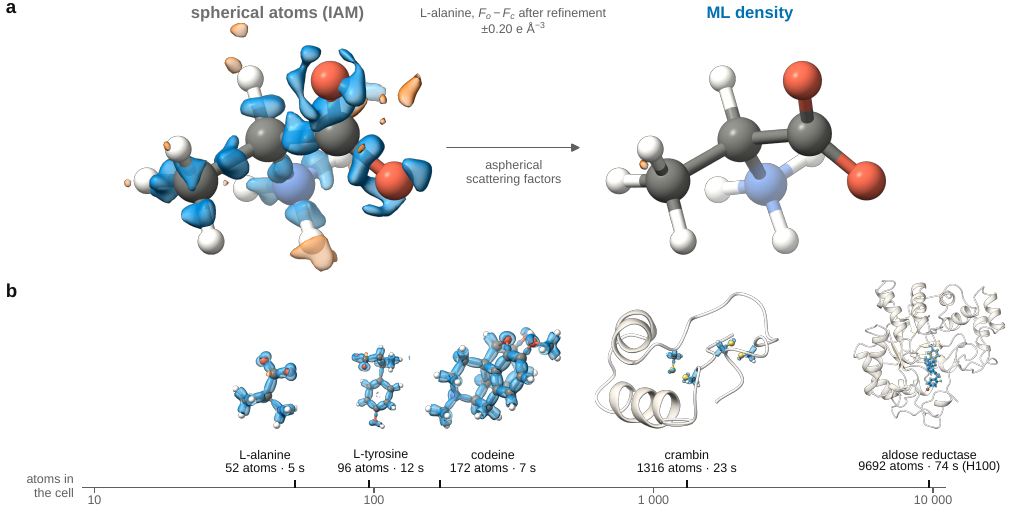}
  \caption{Residual density and cost of the ML scattering factors. (a) Residual density
    $F_\mathrm{o}-F_\mathrm{c}$ of L-alanine (isosurfaces $\pm0.20$~e\,\AA$^{-3}$, blue positive,
    orange negative) after refinement with spherical atoms (left) and with the ML scattering factors
    (right). (b) Structures refined with the same model, on a logarithmic axis of the number of atoms in the unit cell, with their ML
    deformation density; labels give this number and the time of the scattering-factor step
    for the whole cell, on one workstation GPU (RTX 4070 Ti SUPER, single precision) or, for aldose reductase, on one H100 GPU.}
  \label{fig:concept}
\end{figure*}

Refinement needs the scattering factors of individual atoms. Because each Gaussian function is centered on one atom, the RI coefficients already define a partition, whose atomic scattering factors are analytic and can be computed for a whole cell from one matrix product over all reflections~\cite{seifert2026}. Compared with Hirshfeld partitioning~\cite{hirshfeld1977} evaluated on atom-centered grids, the RI partition gives the same $R_1$ and slightly faster refinements, but slightly worse hydrogen positions (see the Supporting Information, Section~\ref{ssec:partition}). For all results in this work, we use Hirshfeld partitioning, which is the standard in HAR and makes our refinements directly comparable with published results.
The Fourier transforms of the Hirshfeld atoms are the aspherical atomic scattering factors (form factors) $f_i(\mathbf{q})$ used in X-ray refinement, and the electron scattering factors follow from the same $f_i$ through the Mott--Bethe formula~\cite{mott1930}:
\begin{equation}
    f^{e}_i(\mathbf{q}) = \frac{2}{a_0}\,\frac{Z_i - f_i(\mathbf{q})}{q^2},
    \label{eq:mott}
\end{equation}
where $Z_i$ is the nuclear charge of atom $i$, $a_0$ the Bohr radius and $q=|\mathbf{q}|=4\pi\sin\theta/\lambda$.

We interface the model with two widely used programs: \texttt{SHELXL}, through its \texttt{ABIN} instruction for external scattering factors~\cite{sheldrick2015}, and Olex2/NoSpherA2, through \texttt{.tsc} tables~\cite{dolomanov2009,kleemiss2021}. Because the density is predicted on a GPU, we also provide a least-squares refinement engine that runs on the same device, which we used for most refinements in this work. All three routes are supported by our open-source package \texttt{formfactory}, which can also be run from ShelXle~\cite{huebschle2011shelxle}, the graphical interface to \texttt{SHELXL}, and the three routes give the same $R_1$ at matched riding hydrogen distances (see the Supporting Information, Sections~\ref{ssec:methods} and \ref{ssec:setA}).

For isolated molecules of L-alanine, L-histidine, ibuprofen and thymidine at their crystal geometries, Hirshfeld atom refinements with the ML density and with density-fitted DFT differ by at most 0.003 points in $R_1$. The ML Hirshfeld charges (net charges of the Hirshfeld atoms) of these molecules match those of $\omega$B97M-V/def2-TZVPD, the reference level of OMol25 (Supporting Information, Section~\ref{ssec:dfthar}). Of these molecules, only L-alanine has geometries close to its crystal geometry in OMol25. The ML density can therefore replace DFT in HAR.

\subsection{X-ray diffraction: small molecules}

\begin{figure*}[tb]
  \centering
  \includegraphics[width=\textwidth]{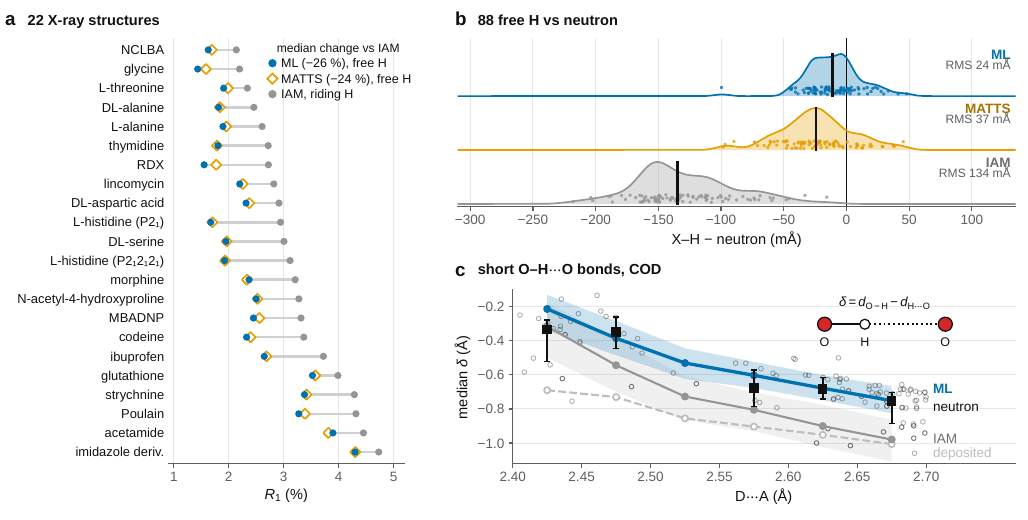}
  \caption{X-ray refinement of small molecules. (a) $R_1$ for the 22 cryogenic structures (measured at 5--25\,K) with IAM and riding hydrogens (gray) and with MATTS
    (orange) and ML (blue) and free hydrogens, sorted by the IAM value; the legend gives the median relative change
    against IAM with riding hydrogens. (b) X--H distance minus neutron for the 88 freely refined hydrogens with a neutron
    reference, with IAM, MATTS and ML: kernel density, individual hydrogens (dots), median
    (vertical bar) and RMS. (c) Proton coordinate $\delta = d_\mathrm{O-H}-d_\mathrm{H\cdots O}$
    of short O--H$\cdots$O bonds in the COD against D$\cdots$A, median in 0.05\,\AA{} bins for the
    deposited X-ray models, IAM and ML with free hydrogens (bands: interquartile range) and neutron
    structures (squares with interquartile bars, open circles: individual bonds); per-bond scatter in
    Figure~\ref{sfig:proton}.}
  \label{fig:small}
\end{figure*}

Covalent X--H bonds are polarized, and the bond density they carry is missing from spherical atoms (Figure~\ref{fig:concept}a). Because X-rays are scattered by electrons, a spherical hydrogen fitted to X-ray data sits inside the bond, shortening the X--H distance even with the contracted hydrogen scattering factor of the IAM tables~\cite{stewart1965coh}, and the missing bond density remains in the residual density.
Hydrogen positions in small-molecule crystals, for which neutron structures locate the nuclei independently, are therefore the classic test of aspherical-atom refinement.
L-alanine~\cite{destro1988} has a neutron structure~\cite{wilson2005} and a published HAR on the same data. With hydrogens free to be refined, $R_1$ from ML scattering factors equals that of the HAR (Supporting Information, Table~\ref{stab:alanine}), and the hydrogen atoms lie 13\,m\AA{} from their neutron positions on average, against 12\,m\AA{} with HAR and 95\,m\AA{} with the IAM.

In crystals, unlike in the gas phase, each molecule is polarized by its hydrogen-bonded neighbors. In HAR, this environment is modeled in steps of growing cost, from point-charge embedding~\cite{landeros2026} to quantum clusters and periodic DFT~\cite{ruth2022,chu2026phar}. Instead, we predict the density of the whole periodic cell in seconds on one workstation GPU for the cells of L-alanine, L-histidine, ibuprofen and thymidine. For DFT on isolated molecules carved from the same cells, the wall time is 10~min to 2.3~h on four CPU threads of the same workstation. Importantly, for densities predicted by PET-rho-OMol25, the crystal environment is included at no added cost. For these four compounds, $R_1$ with the ML density of the crystal is lower than with DFT on isolated molecules at the model's reference level, in otherwise identical refinements (Figure~\ref{sfig:environment}). For L-alanine, the X--H RMS deviation from neutron data falls from 21.9 to 16.5~m\AA. Point charges close only part of this gap.

Scattering-factor databanks are a computationally cheaper alternative to HAR, built on atom types assigned in each structure, and they are most accurate on organic molecules, from which these types were derived. We refined a recent compilation of 22 cryogenic structures~\cite{dittrich2025} with the same engine and protocol for every scattering model (Figure~\ref{fig:small}a). With free hydrogens, $R_1$ with ML is a median 26.1\,\% lower than with the IAM and riding hydrogens, the usual IAM protocol, and 24.7\,\% lower than with the IAM and free hydrogens, so the gain comes from the aspherical density and not from the added positional parameters. The MATTS databank~\cite{jha2022review} gives a similar gain (median 23.3\,\%; see the Supporting Information, Table~\ref{stab:setA}). The same is observed for 17 published refinements of data of ordinary quality~\cite{jha2023}, where $R_1$ with ML matches the better of the deposited TAAM and HAR refinements (see the Supporting Information, Section~\ref{ssec:jha}).

We test the quality of the ML-based refinement independently of $R_1$ by looking at the hydrogen positions of the ten structures with a neutron reference (Figure~\ref{fig:small}b). Freeing the hydrogen positions brings the X--H distances to within 24\,m\AA{} RMS of the neutron values with ML, against 37\,m\AA{} with MATTS and 134\,m\AA{} with the IAM, as found for HAR against neutron data~\cite{woinska2016} (see the Supporting Information, Section~\ref{ssec:setA}). Because the ML density is a differentiable function of the atomic positions, the refinement can also include the derivative of the scattering factors with respect to the coordinates, which is usually neglected in HAR~\cite{midgley2021}; including it leaves $R_1$ and the spread of the X--H distances unchanged but brings their median closer to the neutron values (see the Supporting Information, Section~\ref{ssec:exact}).

The proton position in a short hydrogen bond determines whether a crystal is a co-crystal, a salt or a shared-proton complex~\cite{childs2007sal}, so the IAM error in hydrogen positions can change the chemical assignment. Because the ML scattering factors need no setup per structure, we could extend surveys of proton positions from the 29 structures of the most similar earlier study, on proton disorder~\cite{chalupna2026}, to 3201 structures of the COD measured at or below 150\,K (limited to organic molecules, salts and metal complexes, all closed-shell and with a short X--H$\cdots$Y contact), refined with every hydrogen free and a single automatic protocol. $R_1$ is lower with ML for 3100 of them. For the short O--H$\cdots$O bonds, the ML protons follow the correlation between the proton coordinate $\delta = d(\mathrm{D{-}H}) - d(\mathrm{H\cdots A})$ and the donor--acceptor distance known from neutron structures, whereas IAM and deposited protons sit 0.20 and 0.27\,\AA{} too close to the donor (Figure~\ref{fig:small}c). The same behavior can be observed compound by compound, in five compounds with both an X-ray and a neutron structure, and the shared proton of a hydrogen maleate is centered as in the neutron structure (see the Supporting Information, Section~\ref{ssec:cod}).

\subsection{X-ray diffraction: proteins}

On proteins, $R_1$ improves only a little with any aspherical model, because other deficiencies of protein models~\cite{proepper2013inv} dominate the disagreement with the data (the ``R-factor gap''~\cite{holton2014the}). We therefore also compare the hydrogen positions with neutron data, as for the small molecules, and check the displacement parameters, which in IAM refinements absorb part of the bonding density. Two atoms joined by a stiff covalent bond should vibrate with the same amplitude along it, and the rigid-bond test~\cite{hirshfeld1976} measures how far the refined displacement parameters are from this condition.

\begin{figure*}[tb]
  \centering
  \includegraphics[width=\textwidth]{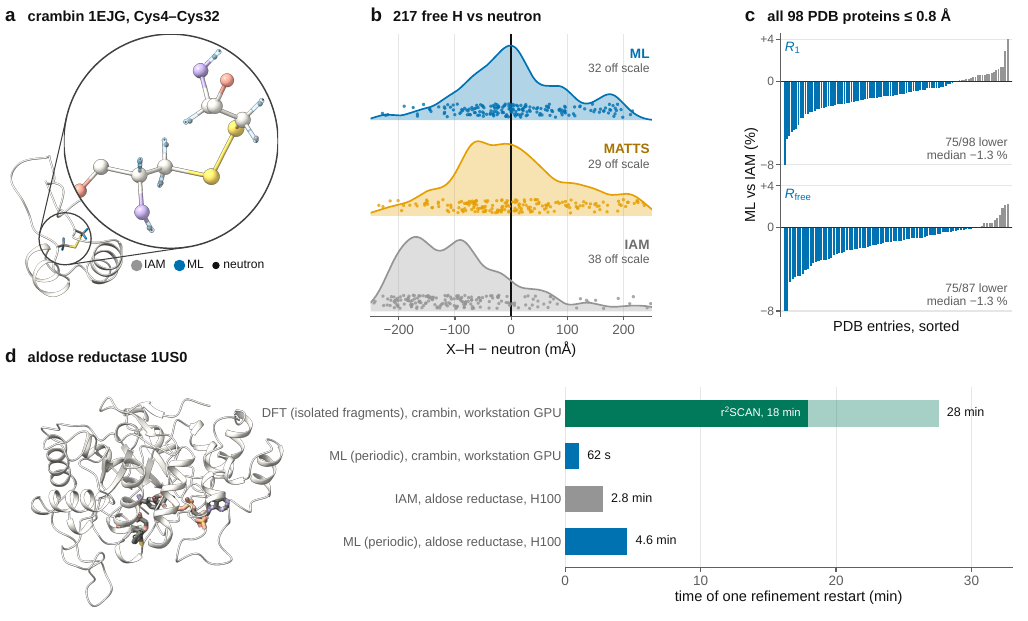}
  \caption{Proteins (X-ray). (a) Crambin (1EJG, 0.54~\AA) from the ML free-hydrogen refinement, with the Cys4--Cys32 disulfide as sticks; the lens shows each hydrogen from the IAM (gray) and ML (blue) free-hydrogen refinements and the neutron X--H distance along the ML bond (black). \protect(b) X--H distance minus neutron for all 217 freely refined hydrogens of ordered atoms with IAM, MATTS and ML: kernel density, individual hydrogens (points) and the number of hydrogens outside the plotted range, from the final refinement. (c) Relative change of $R_1$ and $R_\mathrm{free}$ (ML against IAM) for every protein in the PDB with data to 0.8\,\AA{} or better, one bar per entry, sorted (blue: ML lower; 2 bars of $R_1$ and 2 of $R_\mathrm{free}$ extend beyond the axis and are clipped). (d) Aldose reductase (1US0, 0.66~\AA, 6254 atoms) with NADP$^+$ and the inhibitor IDD594, and the time of one restart of the refinement in our engine (single precision), on the hardware given in each label: aldose reductase with IAM and ML, and crambin with the ML density of the crystal and with the ML prediction replaced by one DFT calculation of the 65 isolated fragments of fragment-based HAR~\cite{bergmann2026}, at the reference level of the model (whole bar) and at the r$^2$SCAN/cc-pVTZ level (dark part).}
  \label{fig:ar}
\end{figure*}

We begin with crambin (PDB code 1EJG, 0.54~\AA{} resolution)~\cite{jelsch2000}, the reference protein for aspherical refinement, whose deposited model contains alternate conformers and an ethanol molecule for which MATTS has no atom types. For this refinement, hydrogen-less waters are treated as spherical atoms. The scattering models barely differ in $R_1$, but with the IAM the freely refined hydrogens sit too close to their parent atoms, by a median of 113~m\AA{} against neutron data~\cite{chen2012}, and with MATTS and ML this shortening disappears (Figure~\ref{fig:ar}a,b). With the ML density, the CH$_2$ bonds are slightly longer than those given by neutron scattering data (Supporting Information, Table~\ref{stab:crambin_xh}). Both aspherical models also improve the rigid-bond agreement, MATTS slightly more than ML (see the Supporting Information, Section~\ref{ssec:crambin}). ML thus matches the databank on crambin, at about a minute per refinement restart on one workstation GPU, of which 5~s are spent predicting the density of the crystal. Computing the density with DFT for the 65 isolated fragments of the deposited fragment-based HAR model~\cite{bergmann2026} takes 27~min on the same GPU at the reference level of the model, and 17~min at the r$^2$SCAN/cc-pVTZ level (Figure~\ref{fig:ar}d), and a refinement with this density gives the same $R_1$ and X--H distances as with ML (Supporting Information, Section~\ref{ssec:crambin}).

Aldose reductase in complex with NADP$^+$ and the inhibitor IDD594 (1US0, 0.66~\AA{} resolution), determined for structure-based drug design~\cite{howard2004} and studied earlier with a multipole databank~\cite{muzet2003,guillot2008}, has 6254 atoms including hydrogens (Figure~\ref{fig:ar}d). We refine it with ML in two restarts of 4.6~min each on one H100 GPU. With ML, $R_1$ falls from 9.38 to 8.88\,\% (8.89\,\% with MATTS), and the rigid-bond agreement improves.

To test whether these gains hold beyond curated showcases, we refined every protein structure in the PDB with data to 0.8\,\AA{} or better (98 entries) with the same automatic protocol (Figure~\ref{fig:ar}c). $R_1$ is lower with ML in 75 entries, and $R_\mathrm{free}$ in 75 of the 87 entries deposited with a free set (see the Supporting Information, Section~\ref{ssec:pdb}).

\subsection{Electron diffraction}

Electrons are scattered by the ESP rather than by the density, so net charges on atoms and groups affect electron scattering much more than X-ray scattering. A charge of a few tenths of an electron on an ammonium or carboxylate group is a small change of the density, but by Eq.~(\ref{eq:mott}) it adds to the electron scattering factor a term that grows as $q^{-2}$ at low angle. In $\alpha$-glycine, the ML and IAM electron scattering factors of the charged groups are most different even where the ML and IAM X-ray scattering factors of those groups are nearly identical (Figure~\ref{sfig:dynsummary}a). ED data are therefore a test of the model's ESP, and of its charged groups in particular~\cite{yonekura2015,yonekura2016,mahmoudi2025}.

Most structures from 3D ED are refined kinematically, neglecting multiple scattering, and their $R$ values stay at 10--20\,\%~\cite{klar2023,gemmi2026roundrobin}, which leaves little room to discriminate scattering model accuracy. Even so, $R_1$ is lower with ML than with IAM in all 23 kinematical data sets of L-tyrosine, L-histidine and $\alpha$-glycine, and about as low as with MATTS. On a single L-tyrosine crystal from a charge-density study, refining an extinction correction (one parameter that damps the strongest reflections) removes the gain of the aspherical tables (Supporting Information, Section~\ref{ssec:kintyrcd}). Extinction and the net charges both act on the strong low-angle reflections, and a refined extinction parameter can absorb the charge term. The charges themselves can be compared directly: atomic charges fitted with the iSFAC model~\cite{mahmoudi2025} to the ML structure factors, without any refinement against data, correlate with those fitted to the measured intensities of 21 data sets, with Pearson $r$ between 0.81 and 0.97 (see the Supporting Information, Section~\ref{ssec:kintyr}).

Going beyond kinematical refinement requires a dynamical treatment of the scattering~\cite{palatinus2015theory,palatinus2015tests,klar2023}, whose lower $R$ values make differences between scattering models stand out more clearly. For this, \texttt{formfactory} includes a dynamical refinement that follows an established Bloch-wave approach~\cite{palatinus2015theory,palatinus2015tests} and accepts IAM, MATTS and ML scattering factors. With the IAM, the scattering model of the deposited refinements, our $R$ values match theirs (Supporting Information, Table~\ref{stab:dyn}), so our refinements agree with established software before the scattering factors are changed.
The ML scattering factors are computed once from the starting model, while positions and displacement parameters enter the structure factors exactly.

\begin{figure*}[tb]
  \centering
  \includegraphics[width=\textwidth]{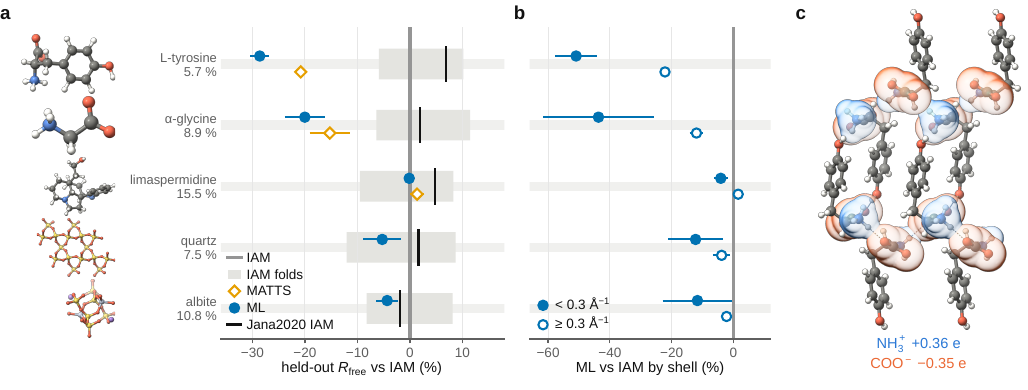}
  \caption{Dynamical refinement of five 3D ED data sets, one row per set, with its molecule or a
    block of the mineral framework (quartz seen down $c$). (a) Relative change of the
    held-out $R_\mathrm{free}$ (5-fold cross-validation; mean and standard error over the folds)
    with MATTS (open diamonds; spherical atoms for quartz and albite, which MATTS does not type) and ML (dots) with respect to IAM (gray line); the labels give the
    pooled IAM $R_\mathrm{free}$; gray bands, range of the IAM $R_\mathrm{free}$ over the five folds.
    Black ticks: deposited Jana2020 IAM $R$ relative to our IAM $R$ on all data, inside the IAM fold range for all five sets (see the Supporting Information, Section~\ref{ssec:dyn}).
    (b) Relative change of the held-out $R$ with ML with respect to IAM,
    for reflections below (filled) and above (open) $\sin\theta/\lambda = 0.3$~\AA$^{-1}$.
    (c) L-tyrosine crystal at the ML-refined geometry ($2\times1$ unit cells seen down $a$; dashes:
    hydrogen bonds), with the ML Hirshfeld net charges of the periodic crystal density summed over
    the NH$_3^+$ (blue envelopes) and COO$^-$ (red envelopes) groups.}
  \label{fig:ed}
\end{figure*}

We refined five data sets, from molecular crystals to minerals (L-tyrosine~\cite{kumar2025tyrosine}; $\alpha$-glycine, limaspermidine, quartz and albite~\cite{klar2023}), and compared the scattering models by the held-out $R_\mathrm{free}$~\cite{brunger1992fre} of cross-validation (Figure~\ref{fig:ed}a). $R_\mathrm{free}$ is lowest with ML in four of the five, and the gain is largest for the zwitterionic amino acids L-tyrosine and $\alpha$-glycine, where the charges of the ammonium and carboxylate groups, which the IAM sets to zero, dominate the reflections below $\sin\theta/\lambda = 0.3$~\AA$^{-1}$ (Figure~\ref{fig:ed}b,c). On L-tyrosine, $R$ falls from 4.96\,\% with the IAM to 3.71\,\% with ML, the same drop as with the multipole model of the deposited refinement~\cite{kumar2025tyrosine}, which fits 84 additional parameters to these data. For the minerals quartz and albite, which lie outside the MATTS databank and have few analogs in the molecular training data, $R_\mathrm{free}$ is 4--5\,\% lower with ML than with the IAM (for quartz, a difference within the scatter between cross-validation folds), and on clusters cut from them the ML charges match DFT (see the Supporting Information, Section~\ref{ssec:mineraldft}); for the neutral limaspermidine, ML and IAM agree within the scatter between folds. Each refinement takes 1.0--19\,min on one workstation GPU in single precision, of which the ML scattering factors take seconds (see the Supporting Information, Sections~\ref{ssec:dyn} and \ref{ssec:timings}).

Hydrogen positions do not improve consistently with aspherical scattering factors in ED, in our refinements as in earlier kinematical ones~\cite{chodkiewicz2024ice,kumar2024taam}. In dynamical refinement, every aspherical table shortens the X--H bonds by a similar amount. This brings them closer to neutron values in L-tyrosine, where the IAM bonds are too long, but makes them too short in $\alpha$-glycine, where they were therefore restrained (see the Supporting Information, Sections~\ref{ssec:ed-gly} and \ref{ssec:dyn}). Dynamical TAAM refinement, in contrast, improved the X--H distances of 1-methyluracil~\cite{olech2024}.

Protein microED data are refined kinematically, and there $R_\mathrm{free}$ is not distinguishably lower with ML than with the IAM, for proteinase K (7SKX, 1.5~\AA) or crambin (9PIS, 0.85~\AA)~\cite{martynowycz2022,vasireddy2026}. The solvent mask of the deposited crambin model does not change this picture (see the Supporting Information, Section~\ref{ssec:microed}), and the kinematical approximation and the solvent model likely limit the agreement more than the choice of electronic-structure model. Dynamical refinement needs the intensities of each frame, which the 7SKX deposit does not contain; for crambin, one evaluation of the Bloch-wave problem with its gradient takes 21--37\,s at 1.2--1.0\,\AA{} on one workstation GPU, so dynamical refinement of protein microED with aspherical scattering factors is now well within reach.

\section{Conclusion}
\label{conclusion}

We have validated an ML model of the electron density, trained on DFT densities of isolated molecules, against X-ray and electron diffraction data of organic molecules, salts, metal complexes, minerals and proteins, by refining their structures with scattering factors computed from it, with the same model and settings for every structure. Across these diverse structure-determination problems, refinements with the ML density are as good as, or better than, those obtained with DFT-based HAR and with the MATTS databank wherever these apply, place hydrogen atoms close to neutron positions, and resolve the net charges that dominate electron scattering, without any calculation or atom typing specific to the structure.

On a single workstation GPU, an ML refinement of a small-molecule structure takes 19\,s (median over the 22 cryogenic structures), whereas a HAR with DFT is reported to take minutes to hours on a four-core laptop~\cite{jha2023}. A restart of the crambin refinement takes 62\,s (Supporting Information, Table~\ref{stab:timings}), and aldose reductase, with 6254 atoms, refines in two restarts of 4.6~min each on one H100 GPU. Fragment-based HAR of rubredoxin, a protein of 1014 atoms, ``can be performed on a standard desktop or laptop computer in a few hours''~\cite{bergmann2026}. The ML scattering factors are compatible with \texttt{SHELXL} and Olex2.refine and fit into routine small-molecule~\cite{balmohammadi2025aqu} and macromolecular workflows, so they can replace IAM or databank scattering factors in most refinements without changes to the protocol.

The ML density also gives access to the associated ESP, which can be used in the refinement of protein microED data~\cite{vasireddy2026}. However, the resulting $R_\mathrm{free}$ is limited by other factors, such as the use of the kinematic approximation, and there is no clear improvement over the IAM. In the small-molecule and mineral data sets that allow dynamical refinement, the advantage of an ML aspherical density becomes clear.

The availability of a fast, generally applicable ML model of the density opens up many opportunities to increase the accuracy of X-ray and electron diffraction, without the computational cost of DFT calculations or the need to generate lookup tables. The improved refinement also implies that the model itself is accurate, providing experimental validation of PET-rho-OMol25 and of the electronic structure method it is trained against.

\section{Data and code availability}

The \texttt{formfactory} code is available at \url{https://github.com/ppegolo/formfactory}, with worked examples of its use with SHELXL and Olex2 in its documentation (\url{https://ppegolo.github.io/formfactory}), and the trained density model at \url{https://huggingface.co/lab-cosmo/pet-rho}. The refinement inputs and results, and the scripts that produce the numbers and figures of this work, are archived on Zenodo [DOI to be included upon publication]. The diffraction data are from the sources listed in the Supporting Information, Section~\ref{ssec:data}.

\begin{acknowledgments}
P.P. acknowledges support from Novartis Pharma AG through the Early Impact Fund (EIF),
agreement No.~6480068733. J.W.A. and M.C. acknowledge support from the European Research
Council (ERC) under the European Union's Horizon 2020 research and innovation programme
(grant agreement No.~101001890, FIAMMA). The calculations were run at the Swiss National
Supercomputing Centre (CSCS) under project IDs lp161 and ab010, and on the EPFL HPC platform
(SCITAS). We thank A.~Schlesinger, M.~Hoever, Y.~Cheng, M.~van~Eis and R.~Wyler for their
support at Novartis Pharma AG.

AI tools (Claude, Anthropic) were used to polish the text of the manuscript and the Supporting Information. The use of AI-assisted coding is described in the Supporting Information, Section~\ref{ssec:methods}.
\end{acknowledgments}

\clearpage
\onecolumngrid
\begin{center}
{\large\sffamily Supporting Information for}\\[0.5em]
{\LARGE\sffamily\bfseries Machine-learned electron density as a fast and accurate scattering model for X-ray and electron crystallography}
\end{center}
\suppressfloats[t]
\setcounter{section}{0}
\setcounter{figure}{0}
\setcounter{table}{0}
\setcounter{equation}{0}
\renewcommand{\thesection}{S\arabic{section}}
\renewcommand{\thefigure}{S\arabic{figure}}
\renewcommand{\thetable}{S\arabic{table}}
\renewcommand{\theequation}{S\arabic{equation}}
\section{Computational methods}
\label{ssec:methods}

\subsection{Scattering models compared}
\label{ssec:models}

Three scattering models are compared throughout this work. In the independent atom model (IAM),
every atom is a spherical, neutral free atom, with the scattering factors of the International
Tables for Crystallography (Vol.~C) for X-rays and of Peng~\cite{peng1999} for electrons. MATTS
(Multipolar Atom Types from Theory and Statistical clustering) is the databank of the DiSCaMB
library~\cite{chodkiewicz2018,jha2022review}, a transferable aspherical atom model (TAAM) in which
each atom type carries multipole parameters~\cite{hansen1978} derived from quantum-chemical
densities; it is evaluated at the refined geometry, and atoms without a databank type stay
spherical. ML denotes the density that our model predicts for the whole unit cell, split into atoms
by the Hirshfeld partition (Section~\ref{ssec:formfactors}). It is used as in Hirshfeld atom
refinement (HAR)~\cite{jayatilaka2008,capelli2014}, where the density is computed by quantum
chemistry at the current geometry and the table of atomic scattering factors is rebuilt at the
refined geometry, with the model in place of the quantum-chemical calculation. The table is
rebuilt a fixed number of times for small molecules and until a convergence criterion is met for
proteins (Section~\ref{ssec:refroutes}). MATTS enters every refinement route as a NoSpherA2 \texttt{.tsc} table, the text file
of atomic scattering factors per reflection that Olex2 reads~\cite{kleemiss2021}. For Set A (the 22
cryogenic structures of Dittrich et al.~\cite{dittrich2025}, Section~\ref{ssec:setA}), the model of
the original publication, which adds the deformation terms of the bond-oriented deformation density
(BODD) databank~\cite{luebben2019asp} to the spherical atoms within SHELXL, was also rerun in
SHELXL, as deposited and with released hydrogens. DFT denotes density-functional theory and SCF a
self-consistent-field calculation.

\subsection{Notation and conventions}
\label{ssec:conventions}

\paragraph{Diffraction quantities.} A reflection is labeled by its Miller indices $\mathbf h=(hkl)$. Its
scattering vector $\mathbf q$ (defined in Section~\ref{ssec:formfactors}) has the length
$q=|\mathbf q|=4\pi\sin\theta/\lambda=2\pi/d$, with $\theta$ the Bragg angle, $\lambda$ the
wavelength and $d$ the spacing of the lattice planes; resolution shells are given in
$\sin\theta/\lambda$. The atomic scattering factor $f_i(\mathbf q)$ is the Fourier transform of the
electron density assigned to atom $i$, so that $f_i(0)$ is its electron count. Thermal motion
enters through the Debye--Waller factor $T_i(\mathbf q)=\exp(-\mathbf q^{\mathsf T}\mathbf U_i\,\mathbf q/2)$,
where the anisotropic displacement parameters (ADPs) $U_{11},\dots,U_{23}$ (SHELXL convention) are the components of the
mean-square displacement tensor $\mathbf U_i$ (\AA$^2$). An isotropic atom has
$\mathbf U_i=U_\mathrm{iso}\mathbf 1$ and $T_i=\exp(-8\pi^2U_\mathrm{iso}\sin^2\theta/\lambda^2)$,
and $U_\mathrm{eq}$ is one third of the trace of $\mathbf U_i$. A non-positive-definite ADP
tensor has no physical displacement ellipsoid. The calculated structure factor of a
reflection is the sum over the atoms of the unit cell,
$F_\mathrm c(\mathbf h)=\sum_i o_i f_i(\mathbf q)T_i(\mathbf q)e^{i\mathbf q\cdot\mathbf r_i}$, with
occupancies $o_i$ and positions $\mathbf r_i$, and it is compared with the data after
multiplication by an overall scale factor $k$. The measured intensity $I$ is proportional to
$F_\mathrm o^2$, with standard uncertainty $\sigma(I)$, and $F_\mathrm o$ and $F_\mathrm c$ in
agreement factors denote the observed and calculated structure-factor amplitudes. In the SHELX
least-squares target, $\sum w(F_\mathrm o^2-k^2F_\mathrm c^2)^2$ plus restraint terms, the weights are
$w=1/[\sigma^2(F_\mathrm o^2)+(aP)^2+bP]$ with $P=[\max(F_\mathrm o^2,0)+2k^2F_\mathrm c^2]/3$, and the
parameters $a$ and $b$ are set by the \texttt{WGHT} instruction~\cite{sheldrick2015}.

\paragraph{Agreement factors.}
$R_1=\sum_{\mathbf h}\bigl||F_\mathrm o|-k|F_\mathrm c|\bigr|/\sum_{\mathbf h}|F_\mathrm o|$, with
$k$ the overall scale factor, is
computed for reflections with $I>2\sigma(I)$ (written $I>2\sigma$) unless stated otherwise;
$wR_2=[\sum w(F_\mathrm o^2-k^2F_\mathrm c^2)^2/\sum w(F_\mathrm o^2)^2]^{1/2}$ and the goodness of fit
$S=[\sum w(F_\mathrm o^2-k^2F_\mathrm c^2)^2/(n-p)]^{1/2}$, with $n$ reflections and $p$ parameters,
run over all reflections. $R_\mathrm{free}$ is $R_1$ over reflections excluded from the refinement
(a free set of 5\,\% unless stated), and $R_\mathrm{work}$ is $R_1$ over the reflections refined
against. In cross-validation, the unique reflections are split into five or ten disjoint folds, each
fold is held out once while the model is refined against the others, and the pooled
$R_\mathrm{free}$ is computed over all held-out reflections together (details in
Section~\ref{ssec:cv}). For dynamical refinements, $R(\mathrm{obs})$ is the Jana2020
statistic~\cite{jana2020software}, $R_1$ over reflections with $I>3\sigma(I)$, and $R$ without a
subscript refers to it. Differences of $R$ values are given in points (percentage points), relative
changes in \%: an $R_1$ going from 3.00 to 2.25\,\% is a change of $-0.75$ points or $-25\,\%$. The rigid-bond difference $|\Delta\mathrm{MSDA}|$
of two bonded atoms is the absolute difference of their mean-square displacement amplitudes along
the bond; it vanishes for a rigid bond, and its median over the bonded non-hydrogen pairs measures
how physical the ADPs are (Hirshfeld's rigid-bond test~\cite{hirshfeld1976}).

\paragraph{Hydrogens and electron diffraction.} Riding hydrogens are placed from their parent atoms by the SHELX
\texttt{AFIX} constraints, whose code selects the geometry (for example \texttt{AFIX 23} for a CH$_2$
group and \texttt{AFIX 137} for a rotating CH$_3$ group), at the X-ray default X--H distances or at
the neutron distances of Allen and Bruno~\cite{allen2010}. ``Free hydrogens'' means refined hydrogen
positions with $U_\mathrm{iso}$ tied to the parent atom (1.2 or 1.5 $U_\mathrm{eq}$); in the
Olex2 route, methyl groups stay rotating riding groups. In electron diffraction (ED), the data are
three-dimensional (3D ED) rotation series of single crystals; microED denotes 3D ED of protein
microcrystals. In kinematical refinement, ED data are treated as X-ray data, with $I\propto|F_\mathrm c|^2$,
so the multiple scattering of the electrons is neglected; in dynamical refinement it is computed
(Section~\ref{sec:dynrefinement}).

\paragraph{Refinement terms.} For each structure, the refinements with the IAM, MATTS and ML share
data, restraints, weights and starting model, so that only the scattering model differs between
them. A \emph{macrocycle} is a block of least-squares iterations at a fixed scattering-factor
table. In the engine, a macrocycle is 60 L-BFGS iterations for the small molecules of Set A and 40
for proteins, and 15 in dynamical refinement. In Olex2 the table is rebuilt after every macrocycle; in the GPU engine it is rebuilt after
eight, and these eight macrocycles form one \emph{HAR iteration}. A protein \emph{restart} is a new
refinement (eight macrocycles) from the previous refined model with a rebuilt table, and the
\emph{restart noise} is the scatter of $R$ between repeated restarts of the same model
(Sections~\ref{ssec:refroutes} and~\ref{ssec:pdb}). The refinements of 1EJG and 1US0
(Sections~\ref{ssec:crambin} and~\ref{ssec:ar}) were run for two restarts, after which $R_1$ is stable to the
third decimal; the free-hydrogen X--H distances of 1EJG were followed over 30 restarts.

\subsection{Density model}

All ML scattering factors of this work come from one density model, trained once on molecular
DFT data, with no parameter fitted to any crystal of this work. It predicts the electron density as an
expansion on atom-centered functions,
\begin{equation}
    \rho(\mathbf r)=\sum_{in\lambda\mu}c_{in\lambda\mu}\,\varphi_{n\lambda\mu}(\mathbf r-\mathbf r_i),
    \label{eq:si_density}
\end{equation}
where $i$ labels the atoms at positions $\mathbf r_i$, $n$ the radial functions and $\lambda\mu$ the
angular momentum and its component. The functions $\varphi_{n\lambda\mu}$ are Gaussian-type
functions of the def2-universal-jfit auxiliary basis~\cite{weigend2006}, the basis used in density
fitting (resolution of the identity, RI) of DFT. The training targets are
$\omega$B97M-V/def2-TZVPD~\cite{mardirossian2016} densities fitted on this basis in the Coulomb
metric, that is, with the coefficients that minimize the Coulomb self-energy of the fitting error,
$\iint\Delta\rho(\mathbf r)\Delta\rho(\mathbf r')/|\mathbf r-\mathbf r'|\,d\mathbf r\,d\mathbf r'$.
The model is a point-edge transformer (PET)~\cite{pet2023}, a graph neural network, with about 145 million parameters and an
8~\AA{} cutoff, with the total charge and spin multiplicity as inputs. It was trained using \texttt{metatrain}~\cite{bigi2026metatensor} on the 3\,986\,754
structures of OMol25~\cite{omol25} (83 elements, H--Bi), split 98:1:1 into training, validation and test
sets and stratified by category, first with a mean-squared error on the coefficients and then with a
fine-tuning in the Coulomb metric (details in Ref.~\onlinecite{abbott2026unconstrained}). On the 39\,865 test structures,
the median normalized mean absolute error of the density against DFT,
$\mathrm{NMAE}=\int|\rho_\mathrm{ML}-\rho_\mathrm{DFT}|\,d\mathbf r/N_\mathrm e$ with $N_\mathrm e$
the number of electrons, is 1.01\,\% for the ML density and 0.98\,\% for the density-fitted
(RI) training target itself, both against the DFT density and evaluated on a PySCF~\cite{pyscf2020} integration grid with densities normalized to the electron count.
Against the RI-fitted target itself, the NMAE of the ML density is 0.10, 0.11, 0.06 and 0.09\,\% for L-alanine, L-histidine, ibuprofen and thymidine (isolated molecules at the geometry of the ML refinement, $\omega$B97M-V/def2-TZVPD; against the DFT density, 1.02, 0.95, 1.01 and 0.98\,\%).
A unit cell is predicted as one periodic system, and the predicted electron count is then projected
onto the formal count of the structure, as in charge-constrained density
fitting~\cite{dunlap2010}. The projection is the minimum-norm shift of the
coefficients in the Coulomb metric of the atom-centered functions (the metric restricted to the
block of each atom, which keeps the cost linear in the number of atoms): the missing electrons are
distributed over the atoms in proportion to their response in that metric. Before the projection, the electron count deviates by at
most 0.27\,\% over the 98 Protein Data Bank (PDB) entries of
Section~\ref{ssec:pdb}, which is tens of electrons for a protein cell. Because the shift enters the Hirshfeld charges, it affects the charges used in electron
diffraction directly. \texttt{formfactory} warns when the projection moves more than the larger of 0.5\,e and
0.3\,\% of the electron count, which in practice signals a wrong formula or missing hydrogens.
The model is not exactly rotationally equivariant and the output is not symmetrized: the whole
cell is predicted as a P1 system, and the engine takes the coefficients of each atom of the
asymmetric unit from its own copy and rotates that density to the other symmetry images, so the
predictions for symmetry-equivalent atoms are discarded and not averaged. For L-alanine, monoclinic L-histidine and RDX (2, 4 and 8
symmetry operations), the Hirshfeld charges of symmetry-equivalent atoms in the predicted cell differ by at most 0.003~e
(below 0.001~e root-mean-square, RMS) and their scattering factors by less than $4\times10^{-4}$ RMS in relative terms.
The
global charge input does not determine where an added electron goes when distant sites (more than
6~\AA{} apart) compete for it; this does not matter for crystals, whose charges are fixed by
composition and protonation, but it does for redox-active or charge-ambiguous sites. The whole unit cell is predicted at once, so on a 16~GB GPU cells of up to about 11\,000 atoms fit
(Section~\ref{ssec:timings}).

\subsection{Scattering factors from the predicted density}
\label{ssec:formfactors}

Because the density is a sum of Gaussian-type functions, its Fourier transform, and hence every
scattering factor, is analytic. Structure factors follow the convention $F(\mathbf q)=\int\rho(\mathbf r)\,e^{i\mathbf q\cdot\mathbf r}\,d\mathbf r$,
with $F(0)$ equal to the number of electrons. With the auxiliary functions written as
$\varphi_{n\lambda\mu}(\mathbf{r}) = R_{n\lambda}(r) X_{\lambda\mu}(\hat{\mathbf{r}})$, with radial
functions $R_{n\lambda}$ and real spherical harmonics $X_{\lambda\mu}$, the structure factor of the
density of Eq.~(\ref{eq:si_density}) is
\begin{gather}
    F(\mathbf{q}) = \sum_{i} e^{i\mathbf{q}\cdot\mathbf{r}_i} \sum_{n\lambda\mu} c_{in\lambda\mu}\,
    \tilde\varphi_{n\lambda\mu}(\mathbf{q}),
    \\
    \tilde\varphi_{n\lambda\mu}(\mathbf{q}) = 4\pi\, i^{\lambda} X_{\lambda\mu}(\hat{\mathbf{q}})
    \int_0^\infty R_{n\lambda}(r)\, j_\lambda(qr)\, r^2\, dr,
\end{gather}
with $\mathbf{q} = 2\pi\,\mathbf{h}\cdot\mathbf{B}$ for Miller indices $\mathbf{h}$ and the matrix
$\mathbf{B}$ of the reciprocal basis vectors, and $j_\lambda$ the spherical Bessel functions. For Gaussian radial functions the
integral is closed-form. Displacement parameters enter as Debye--Waller factors of the atomic scattering
factors. The density is split into atoms with Hirshfeld's stockholder
partitioning scheme~\cite{hirshfeld1977}, in which each atom receives the fraction
$\rho_i^0(\mathbf r)/\sum_j\rho_j^0(\mathbf r)$ of the density at every point, with $\rho_i^0$ the
spherical density of the free atom. The pro-atom densities are the spherically averaged
restricted Hartree--Fock densities of the free atoms in the def2-SVP basis (valence electrons only
for the elements with an ECP). The partition is evaluated on atom-centered PySCF grids of level 2
(Gauss--Chebyshev radial and pruned Lebedev angular points), with the
periodic images of the cell included, and the atomic scattering factors are written as NoSpherA2
\texttt{.tsc} tables~\cite{kleemiss2021} or evaluated in process by the refinement engine. Each
Hirshfeld atom is integrated on its own single-center grid, without a Becke partition between
centers. Its scattering factor is expanded in real spherical harmonics up to angular momentum
$\lambda=12$ and tabulated on $q$ in steps of 0.02~\AA$^{-1}$, with four-point Lagrange interpolation
between the nodes. The
Hirshfeld charge of atom $i$ is its net charge $Z_i-f_i(0)$, with $Z_i$ its nuclear charge. Electron
scattering factors follow from the X-ray ones by the Mott--Bethe formula~\cite{mott1930},
\begin{equation}
    f^e_i(\mathbf q)=\frac{2}{a_0}\,\frac{Z_i-f_i(\mathbf q)}{q^2},
\end{equation}
with $a_0$ the Bohr radius. As $q\to0$, the numerator tends to the net charge $Z_i-f_i(0)$, so a
charged atom adds a term that grows as $q^{-2}$ at low angle.

From Rb on, the def2 basis sets use effective core potentials~\cite{weigend2005}, so the ML density
of these atoms contains only their valence electrons, and the Hirshfeld weights use valence-only
free atoms. The core is added back as a spherical scattering factor, the tabulated all-electron free atom
minus the valence-only one, in the X-ray scattering factors and the \texttt{ABIN} contribution.
Electron scattering factors from the density model are computed for H to Kr only. Elements from Rb on occur in 293 COD structures (29 elements, Rb
to Bi) and as gadolinium in the PDB entry 8ZST, an open-shell element predicted there with spin multiplicity 1
(Section~\ref{ssec:pdb}).

The auxiliary coefficients also define a faster partition, in which each basis function belongs to
its center; Section~\ref{ssec:partition} compares it with the Hirshfeld partition.

\subsection{Refinement programs}
\label{ssec:refroutes}

The same scattering factors can be used in three least-squares programs: the GPU engine of this
work, which computes the ML table in process, Olex2 through \texttt{.tsc} tables, and SHELXL
through the \texttt{ABIN} instruction. The engine is validated against SHELXL below.

\paragraph{GPU engine.} The refinement engine of this work (\texttt{formfactory refine kinematical}), implemented in
PyTorch~\cite{paszke2019}, minimizes the SHELX least-squares target on $F^2$ with SHELX weights.
Structure factors are summed explicitly over all symmetry operations, with the aspherical scattering
factor and the displacement factor of each symmetry image evaluated at its rotated scattering
vector. Scattering factors are spherical (International Tables, Peng~\cite{peng1999}; an updated
parameterization from Dirac--Fock densities is available~\cite{lobato2026}), ML (computed in
process) or read from any NoSpherA2 table (MATTS). The engine is matrix-free: the objective and its
gradient come from chunked automatic differentiation, and L-BFGS (limited-memory quasi-Newton) steps act on parameters rescaled
by the Gauss--Newton diagonal, with one dense Gauss--Newton step per macrocycle (a block of L-BFGS
iterations) in the subspace of
alternate conformers and occupancies, where the normal matrix is ill-conditioned. The engine
supports SHELX riding geometry (rotating groups refined), special positions, refined disorder
occupancies of \texttt{PART} components (alternate conformers) with \texttt{SUMP} (a linear
restraint on sums of occupancies), and twinning (\texttt{TWIN}, with the twin fraction \texttt{BASF}). It also supports
\texttt{EXTI} (one refined isotropic extinction parameter, which damps the strongest reflections),
the geometry restraints \texttt{DFIX}, \texttt{DANG}, \texttt{SADI} and \texttt{FLAT} (target 1,2-
and 1,3-distances, equal distances and planarity) in the SHELXL definitions, and the global ADP
restraints \texttt{RIGU} and \texttt{DELU} (rigid-bond), \texttt{SIMU} (similar ADPs of neighboring
atoms) and \texttt{ISOR} (nearly isotropic ADPs), all in the SHELXL definitions. It refuses unsupported instructions. Standard
uncertainties of derived quantities are obtained by conjugate gradients on the normal equations,
in which a Friedel pair of a non-centrosymmetric structure counts as one observation, as in SHELXL.

\paragraph{Restraint weights.} Each restraint enters the target with weight $1/\mathrm{esd}^2$, where the esd (estimated standard
deviation) sets its strength. As
in SHELXL, the restraint terms of the target are multiplied by the squared goodness of fit $S^2$ of the data.
Equivalent reflections are merged by the engine. The merged intensities are those of SHELXL, and the standard
uncertainties differ from SHELXL's where three or more equivalents are merged. Refining the four Set A structures with redundant
data against the SHELXL merged list instead changes $R_1$ by $-0.07$ to $-0.10$ points for acetamide (\texttt{ACET23K}), $+0.02$ for
ibuprofen (\texttt{IBU}), $+0.04$ for \texttt{IMI} and less than 0.002 for glutathione (\texttt{GLUTATHION}). As SHELXL does not combine them, extinction is not refined together with \texttt{SWAT}.
The weights are recomputed from the current $F_\mathrm c$ at the start of each macrocycle. From the second macrocycle on, the new weights
are mixed with the previous ones in the ratio 0.3 to 0.7, because alternating a minimization at fixed weights with a full refit does not
settle for a model whose goodness of fit is far from 1. The reported agreement factors and standard uncertainties use the weights
refitted at the final model.
\texttt{RIGU}~\cite{thorn2012} has the esds of the SHELXL implementation for the component along the bond and the two
perpendicular to it, and the derivatives of \texttt{RIGU} and \texttt{DELU} are taken with the interatomic direction held fixed,
as in SHELXL. The strength of \texttt{RIGU} is given as
an esd scale, the factor that multiplies the esds of the starting model (\texttt{RIGU 0.005
0.005}, in~\AA$^2$, for 1EJG, 1US0 and 7SKX): a scale of 2 doubles the esds, so each \texttt{RIGU}
term has a quarter of its weight in the model. For each protein, the scale was scanned against
$R_\mathrm{free}$, with the same scale for every scattering model. The free set is that of the
deposit (1US0 and 7SKX) or, for 1EJG, whose deposit has none, a random 5\,\% of the reflections. For 1EJG and 1US0, $R_\mathrm{free}$ changes by about 0.1 points or less over the
scan, and the model's own esds (scale 1) are used. For 7SKX, the scale with the lowest mean $R_\mathrm{free}$ of IAM and ML, 0.2, is used (Section~\ref{ssec:microed}).

\paragraph{Solvent model.} Proteins use the SHELXL bulk-solvent model \texttt{SWAT},
$F_\mathrm c\to F_\mathrm c\,[1-g\exp(-8\pi^2Us^2)]$ with $s=\sin\theta/\lambda$ and the solvent
scale $g$ and displacement parameter $U$ refined (Section~\ref{ssec:crambin} explains why not a
solvent mask); small molecules have no solvent model.

\paragraph{Refinement protocol.} An engine refinement runs eight macrocycles of L-BFGS iterations at a fixed scattering-factor table. With
an aspherical model, the table is then rebuilt at the refined geometry and the refinement repeated
(one HAR iteration per table): small molecules use two HAR iterations with riding hydrogens and three
with free hydrogens, whose positions move further from the start
(a fixed number of iterations, without a convergence test). In the last iteration, after the final table rebuild, the heavy atoms of the 22 structures of Set A move by 0.03~m\AA{} RMS or less (median; at most 0.16~m\AA{} for any structure, and 0.7~m\AA{} for any atom) and the hydrogens by 0.5~m\AA{} RMS with riding hydrogens (at most 2.8~m\AA{}; 8.2~m\AA{} for any atom) and 2.8~m\AA{} with free hydrogens (at most 6.3~m\AA{}; 17.6~m\AA{} for any atom). In the DFT-HAR rows of Table~\ref{stab:dftbench}, which use free hydrogens, the heavy atoms move by at most 0.09~m\AA{} RMS and the hydrogens by 2.5 to 7.0~m\AA{} RMS (12.5~m\AA{} for any atom).
Proteins are instead restarted
from the previous refined model, with the table rebuilt at each restart, until $R_1$ changes by
less than 0.02 points between consecutive restarts, because $R_1$ can stay flat within one restart
while the model still drifts; the PDB survey uses the stopping rule of Section~\ref{ssec:pdb}.
The restarts are run by the scripts of the archive (Section~\ref{ssec:data}).
In dynamical ED refinement, the table is computed once from the starting model (Section~\ref{ssec:dyn}).

\paragraph{Validation against SHELXL.} On the same models, data and weights, the engine reproduces SHELXL with spherical atoms: ten structures of Set A (ACET23K, ALA, GLUTATHION, GLY, HYPRO, IBU, IMI, LINCO11, NCLBA and SER, in the labels of Table~\ref{stab:setA}) agree in
$R_1$, $wR_2$ and goodness of fit to the printed digits and in atomic positions to 0.5~m\AA,
crambin 1EJG without \texttt{RIGU} agrees to 0.27~m\AA{} (median over ordered atoms), and
proteinase K agrees in the structure factors of the starting model.

\paragraph{Olex2 route.} \texttt{formfactory tsc} writes a \texttt{.tsc} table, which
\texttt{olex2.refine}~\cite{bourhis2015,dolomanov2009} reads (20 least-squares cycles per
macrocycle); the table is rebuilt at the refined geometry and the cycle repeats until the largest coordinate shift is below
1~m\AA, for at most eight macrocycles (L-alanine converges in four). For ED, Olex2
applies no Mott--Bethe conversion to a supplied table, so the electron table is written in Peng's
units; the conversion factor was checked by the agreement of the ML and Peng factors above
$\sin\theta/\lambda=0.6$~\AA$^{-1}$ (0.3--0.7\,\% per atom for C, N and O, 1.0--2.5\,\% for H).

\paragraph{SHELXL route.} SHELXL refines with its own least squares~\cite{sheldrick2015}
(full-matrix \texttt{L.S.} or conjugate-gradient \texttt{CGLS}) and receives the aspherical
contribution through the \texttt{ABIN} instruction, which adds the real and imaginary
parts of a fixed structure-factor contribution read from a \texttt{.fab} file, here
$F(\mathrm{ML})-F(\mathrm{IAM})$. The \texttt{formfactory-shelxl} command, called like \texttt{shelxl}, writes
this file at the geometry of the \texttt{.ins} file and runs SHELXL. With \texttt{--rounds}, it repeats the two
until the term and $R_1$ stop changing. The settings of the structure (radiation, charge,
multiplicity) are read from a YAML file beside the \texttt{.ins} file. The refinements of this work run these rounds
with the loop script of the package (\texttt{examples/shelxl\_loop.py}), which also refits the weights in every
round and ends with a round for the standard uncertainties. It writes \texttt{.cif} files (crystallographic
information files) and \texttt{.fcf} files (observed and calculated structure factors). Its results on Set A are in Section~\ref{ssec:small}. For protein-sized structures the final cycle for standard uncertainties switches to block-diagonal least
squares (SHELXL \texttt{BLOC}), with blocks of parameters set automatically.

\paragraph{Precision and reproducibility.} The engine computes phases in double precision and the
rest in single precision by default. Single precision reproduces $R_1$ to 0.002 points and
heavy-atom positions to less than 0.01~m\AA{} RMS on L-alanine and codeine (ML) and to 0.5 to 5.5~m\AA{} RMS on crambin, 7SKX and 1US0 (ML and IAM; the 1US0 reference is mixed precision), and
refines 3.4 to 6.1 times faster than double precision on an RTX 4070 Ti SUPER, a card with
1/64 of the single-precision rate in double precision (Table~\ref{stab:timings}). The X-ray and
kinematical ED refinements of this work were run in double precision, except 1US0 (mixed) and the
PDB survey (single); the dynamical ones were run in single precision. GPU reductions are not bit-reproducible, so repeated
refinements of large structures differ slightly; differences in $R_1$ below about 0.05 points
between scattering models on proteins are not resolved.

\paragraph{Software development.} The \texttt{formfactory} code was developed by AI-assisted coding (Claude Code, Anthropic), supervised and validated by the authors, who take full responsibility for it. It was validated against established software: independent-atom refinements reproduce \texttt{SHELXL}, refinements with the ML density reproduce DFT-based HAR, and dynamical ED refinements reproduce the deposited Jana2020 refinements.

\subsection{Free-set statistics and cross-validation}
\label{ssec:cv}

An aspherical model with more parameters, or a solvent model fitted to all data, can lower $R_1$
without describing the crystal better; held-out reflections guard against both. Every
$R_\mathrm{free}$ in this work comes from the GPU engine, with the held-out reflections
excluded from the objective and from \texttt{SWAT}, from held-out evaluation of Olex2 refinements
without a solvent mask, or, for 9PIS, from a \texttt{SHELXL} run without cycles in which the free
reflections carry the \texttt{.fab} contribution. A
solvent mask adds to $F_\mathrm c$ the contribution of the disordered solvent in the voids of the
model, as a flat density or as the difference density in the voids (as in the SQUEEZE procedure).
SHELXL's printed $R_1(\mathrm{free})$ is not used: SHELXL omits the \texttt{.fab} contribution from
the $F_\mathrm c$ of the free reflections, so the printed value is that of a model without the aspherical
or mask contribution.

Where the deposit has a free set (1US0, 7SKX, 9PIS and the PDB survey), it is used. A free set or
fold cut by us from reflections that the starting model was refined against is not independent of
that model: its $R_\mathrm{free}$ starts close to $R_1$, and a refinement that stays near the
starting model keeps this advantage. The 1EJG deposit has no free set, and its $R_\mathrm{free}$
serves only to choose the \texttt{RIGU} scale (Section~\ref{ssec:crambin}). The ED data sets of
small molecules and minerals have no deposited free set either, so their folds are cut from
reflections that the deposited model was refined against. Every fold starts from that model
(the IAM model in dynamical refinement, the fitted-charge model for the iSFAC refinements). The held-out $R$ therefore favors these models, and the held-out gain of
ML is likely underestimated. Cross-validation folds are disjoint in symmetry-equivalence orbits (the sets
of reflections related by the Laue symmetry): each
unique reflection is held out once with all its equivalents, and $R_\mathrm{free}$ is pooled over
the folds.

\subsection{Dynamical refinement of 3D ED data}
\label{sec:dynrefinement}

Kinematical refinement of 3D ED data leaves $R$ values of 10--20\,\%, a floor set by multiple
scattering at which scattering models differ by about one point. Dynamical refinement computes the
multiple scattering with the Bloch-wave method~\cite{palatinus2013,palatinus2015theory,palatinus2015tests,klar2023},
in which the electron wave in the crystal is expanded in Bloch waves, the eigenvectors of a
structure matrix built from the Fourier coefficients of the crystal potential, and the diffracted
amplitudes follow from the propagation of these waves through the crystal thickness. Its reference
implementation is Dyngo in Jana2020~\cite{jana2020software}. To refine with
aspherical tables, we implemented the published method independently in PyTorch
(\texttt{formfactory refine dynamical}), with all gradients by automatic differentiation, and checked its
conventions numerically against the deposited refinements (validation at the end of this section). The data are rotation series reduced with PETS2
into virtual frames, each of which merges a few consecutive frames over a small tilt range. Each
crystal has a thickness $t_0$, and a frame
tilted by $\alpha$ has thickness $t(\alpha)=t_0\,[C/\cos\alpha+1-C]$ (the tilt correction~\cite{suresh2024} implemented in Jana2020, with the tilt parameter $C$, the weight of the $1/\cos\alpha$ term).
A thickness distribution within the frame (the ribbon profile of Palatinus et
al.~\cite{palatinus2015theory}, the thickness distribution of a ribbon-shaped crystal) and a mosaic
spread (a spread of crystal orientations) averaged over two quadrature points are used where the
deposit uses them. Beams and reflections are selected by the criteria of
Palatinus et al.\ and Klar et al.~\cite{palatinus2015theory,klar2023} on the excitation error $S_g$
of a reflection (its distance from the Ewald sphere). $R_{S_g}$ is $|S_g|$ relative to the range of
excitation errors that the reflection sweeps within its virtual frame, and $D_{S_g}$ is the minimum
distance of $|S_g|$ from the edge of that range; a reflection is kept when $R_{S_g}\le R_{S_g}^\mathrm{max}$
and $D_{S_g}\ge D_{S_g}^\mathrm{min}$, with the thresholds of the deposit for each data set (defaults 0.66 and 0~\AA$^{-1}$; values in Section~\ref{ssec:dyn}).
Where a deposited
refinement exists, its settings are copied, so that the IAM refinement reproduces it before any table is
changed; the settings of each data set are listed in Section~\ref{ssec:dyn}.

Beams are labeled by reciprocal-lattice vectors $\mathbf g$ in the convention of electron
crystallography, $|\mathbf g|=1/d=2\sin\theta/\lambda$, so that $q=2\pi|\mathbf g|$ and the
limit $|\mathbf g|<1.9$~\AA$^{-1}$ below corresponds to $\sin\theta/\lambda<0.95$~\AA$^{-1}$. The Fourier coefficients of the potential are $U_g=\gamma F_e(-\mathbf g)/(\pi V)$,
with $V$ the cell volume, $\gamma$ the relativistic factor and $F_e$ the electron structure factor
of the cell, the sum of the electron scattering factors $f^e_i$ in the Peng convention~\cite{peng1999}
with Debye--Waller factors from the ADPs; for an aspherical table, every symmetry image with
rotation matrix $R$ contributes $f(R^{\mathsf T}\mathbf g)$. The structure matrix has
$M_{gg}=S_g$ and $M_{gh}=U_{g-h}/2K$, with $K=1/\lambda$, for beams with
$|g|<g_\mathrm{max}$ and $|S_g|<0.01$~\AA$^{-1}$, the values of the deposited Jana2020 refinements
($g_\mathrm{max}=1.9$~\AA$^{-1}$, except 1.25 for limaspermidine and 2.0 for quartz)
(raising $|g|$ to 2.2~\AA$^{-1}$ changes $R$ by less than 0.01 points on glycine and by 0.05 on
tyrosine). Amplitudes are propagated through the thickness by eigendecomposition, and intensities
are integrated over each virtual frame at 90 steps per degree, 60 for $\alpha$-glycine (for the deposited Jana2020 model of tyrosine with spherical atoms, evaluated without refinement and without mosaic spread, $R(\mathrm{obs})$ is 11.00, 6.68, 5.71 and 5.57\,\% at 30, 45, 60 and 90 steps per degree, and unchanged at 120 and 180). The target is
$\sum w(\sqrt{I_\mathrm o}-\sqrt{kI_\mathrm c})^2$, with $I_\mathrm o$ and $I_\mathrm c$ the
measured and calculated intensities, a scale $k$ per frame that is profiled out analytically, and
the Jana2020 weights $w=1/[\sigma^2(F_\mathrm o)+(uF_\mathrm o)^2]$ with instability factor $u$. L-BFGS refines positions and displacement parameters, with
site-symmetry constraints for atoms on special positions. Frame orientations stay at the deposited
values.
Absorption is off, as in the
deposited refinements. Single precision changes $R(\mathrm{obs})$ of tyrosine by 0.001 points and
the gradient by $1.5\times10^{-4}$ relative to double precision.

\paragraph{Validation of the dynamical engine.} The excitation errors of our implementation reproduce those of
CrysAlisPro for the L-tyrosine example data set shipped with CrysAlisPro (5446 measured reflections) to $2.5\times10^{-5}$~\AA$^{-1}$, and the reflection selection
reproduces the per-frame counts of Jana2020 on tyrosine (7876 against 7863). Unit tests cover the
two-beam Pendell\"osung and rocking curve (to $10^{-10}$), the thin-crystal kinematical limit, flux
conservation and the agreement of eigendecomposition and matrix-exponential propagation. The
electron structure factors match the values printed by Jana2020 to 0.14\,\%, a table holding only
the Peng factors reproduces the built-in IAM to every digit, and conjugating the ML table raises
the tyrosine $R$ by 0.26 points. Two further tests detect errors that pass every spherical control:
with $U_g$ built from $F_e(+\mathbf g)$, the other enantiomorph of tyrosine is refined and
$R$ doubles, and an aspherical table looked up at $\mathbf g$ instead of $R^{\mathsf T}\mathbf g$ for
the symmetry images turns the aspherical gain into a penalty. The second error is detected by comparing
the total structure factor from the per-atom table with the Mott--Bethe transform of the
unpartitioned density, which agree to 0.15\,\%.

\subsection{Hardware and timings}
\label{ssec:timings}

All timings of Table~\ref{stab:timings} except those marked H100 were measured with an NVIDIA RTX 4070 Ti SUPER (16~GB) on a
host with an AMD Ryzen Threadripper PRO 5945WX (12 cores, 24 threads, 125~GB RAM), with no other
process on the GPU and no other user on the CPU, in single precision except in the rows that
compare precisions (Table~\ref{stab:timings}). Most X-ray and kinematical refinements whose $R$ values are reported
were run in double precision (Section~\ref{ssec:refroutes}), 3 to 6 times slower on this card than the
single-precision timings quoted here. The wall times of Table~\ref{stab:timings} for the proteins are for one restart
of eight macrocycles, and the refinements of 1EJG and 1US0
take two restarts. Of the 62~s of the crambin restart, 23~s are spent on the ML table, 30~s on the eight macrocycles and the rest on start-up, loading the model and writing the output. The ML timings of Table~\ref{stab:dftdiff} and Figure~\ref{sfig:environment} were measured on the same card in single precision. X-ray and kinematical rows are the median of three
timed runs after one discarded warm-up run; for a set of structures, the entry is the median over
the structures with the range in parentheses. Dynamical rows are single cold-start runs. Wall time
covers the whole program: reading the input, loading the model, the ML prediction, the scattering-factor
tables and the refinement. Peak GPU memory is the largest value that \texttt{nvidia-smi} attributes
to the process, including the CUDA context and the cache of PyTorch's allocator; the values
for small molecules therefore do not measure a requirement, and whether a system fits is judged by
completion of the run. On 16~GB, the ML refinement of a protein fits for cells of up to about 11\,000 atoms: 2WFI
(10\,876 atoms in the cell) fits and 5KWM (12\,540) does not. Aldose reductase was refined on one H100 GPU (94~GB), where the IAM and ML rows are the mean of two runs of the same
restart with the same options and a warm cache of compiled kernels. Without a GPU, the ML scattering-factor table of the SHELXL and Olex2
routes is computed on the 12 CPU cores of the same host in 6.5~s for L-alanine,
15.5~s for ibuprofen and 6~min for crambin (1EJG), so these two routes do
not require a GPU. The DFT timings of Table~\ref{stab:dftdiff} and Figure~\ref{sfig:environment} are sums of SCF wall times on four threads of the CPU of the same host.

\begin{table}[tb]
\centering\small
\caption[Wall time and GPU memory]{Wall time and peak GPU memory per refinement (protocol in Section~\ref{ssec:timings}).
Engine: the GPU refinement engine of this work; ABIN: SHELXL with ML scattering factors through
\texttt{ABIN}, with the number of table iterations; Olex2: NoSpherA2 \texttt{.tsc} route (20
least-squares cycles per macrocycle). For Set A, the median over the 22 structures with the range
in parentheses. Dynamical rows: IAM / ML refinement time, then the time to build the ML table.
Single precision except the last block, which compares single with double (or mixed)
precision. Protein rows (crambin, 1US0 and the largest systems) are one restart of eight macrocycles; the
atom counts of the largest systems are per asymmetric unit, followed by the space group and the atoms in the predicted cell
(one disorder configuration, without hydrogen-less waters). Atoms in the cell: L-alanine 52, codeine 172, L-tyrosine 96, crambin
(1EJG, $P2_1$) 1316 and aldose reductase (1US0, $P2_1$) 9692.}
\label{stab:timings}
\begin{tabular}{llrr}
\toprule
System & Route & Wall time & GPU memory \\
\midrule
\multicolumn{4}{l}{\textit{X-ray, small molecules}}\\
22 structures of Set A & Engine, ML, riding H & 19.3\,s (16.0--27.5) & $\leq$11.0\,GB \\
 & Olex2, ML table & 29.0\,s (20.5--54.5) & $\leq$11.0\,GB \\
L-alanine & Engine, ML, free H & 15.5\,s & 4.2\,GB \\
 & Engine, ML, riding H, on CPU (12 cores) & 13.5\,s & -- \\
 & ABIN, ML, 8 iterations & 17.0\,s & 2.4\,GB \\
 & Olex2, ML table on CPU & 31.0\,s & -- \\
Ibuprofen & Engine, ML, free H & 18.5\,s & 8.5\,GB \\
 & Engine, ML, riding H, on CPU (12 cores) & 41.0\,s & -- \\
 & ABIN, ML, 8 iterations & 36.0\,s & 8.3\,GB \\
\multicolumn{4}{l}{\textit{X-ray, proteins}}\\
Crambin (1EJG) & Engine, IAM & 31.6\,s & 2.3\,GB \\
 & Engine, ML & 62.3\,s & 9.9\,GB \\
 & Olex2, ML table, one macrocycle & 4.8\,min & 9.2\,GB \\
 & ABIN, ML, 6 iterations & 29.3\,min & 15.0\,GB \\
Aldose reductase (1US0) & Engine, IAM & 6.6\,min & 6.5\,GB \\
 & Engine, IAM (H100) & 2.8\,min & -- \\
 & Engine, ML (H100) & 4.6\,min & 59\,GB \\
\multicolumn{4}{l}{\textit{X-ray, largest systems on 16\,GB (engine, ML, one macrocycle)}}\\
1R6J (1713 atoms; $P2_1$, 2630 in the cell) & Engine, ML & 1.8\,min & 8.5\,GB \\
5D8V (1969 atoms; $P2_12_12_1$, 5376 in the cell) & Engine, ML & 6.1\,min & 10.6\,GB \\
1X6Z (2072 atoms; $P4_12_12$, 13\,872 in the cell) & Engine, ML & out of memory & -- \\
\multicolumn{4}{l}{\textit{Kinematical 3D ED}}\\
$\alpha$-Glycine & Olex2, ML table & 38.5\,s & 3.4\,GB \\
 & ABIN, ML, 3 iterations & 13.0\,s & 2.5\,GB \\
\multicolumn{4}{l}{\textit{Dynamical 3D ED, cold start (IAM / ML; ML table)}}\\
Quartz & Engine & 1.0 / 1.9\,min; 4\,s & 0.9\,GB \\
$\alpha$-Glycine & Engine & 2.2 / 2.4\,min; 5\,s & 1.4\,GB \\
Albite & Engine & 3.9 / 4.9\,min; 5\,s & 3.0\,GB \\
L-Tyrosine & Engine & 15.1 / 14.4\,min; 12\,s & 11.2\,GB \\
Limaspermidine & Engine & 17.8 / 19.0\,min; 9\,s & 9.0\,GB \\
Crambin (9PIS), 1.2 / 1.0\,\AA & Forward + backward pass & 21 / 37\,s & 2.8 / 3.5\,GB \\
\multicolumn{4}{l}{\textit{Single / double precision, engine refinement stage (8 macrocycles)}}\\
L-Alanine & Engine, ML & 5.7 / 19.2\,s & -- \\
Codeine & Engine, ML & 4.6 / 21.9\,s & -- \\
Crambin (1EJG) & Engine, IAM & 23 / 105\,s & -- \\
 & Engine, ML & 30 / 109\,s & -- \\
7SKX & Engine, IAM & 67 / 408\,s & -- \\
Aldose reductase (1US0) & Engine, IAM (single / mixed) & 6.5 / 20.1\,min & -- \\
\bottomrule
\end{tabular}
\end{table}
\FloatBarrier
\section{Small molecules (X-ray)}
\label{ssec:small}

\subsection{Free hydrogens in L-alanine and tri-aspartic acid}

\begin{figure}[tbp]
  \centering
  \includegraphics[width=\textwidth]{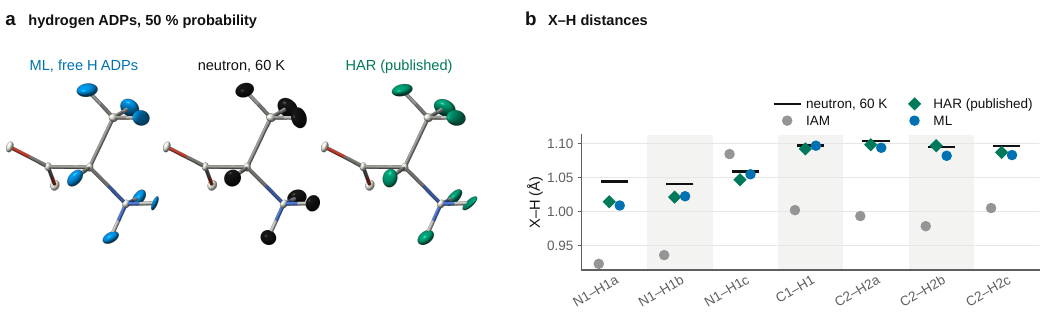}
  \caption[L-alanine at 23~K]{L-alanine at 23~K. (a) Hydrogen displacement
    ellipsoids at the 50~\% probability surface, same view: freely refined against the ML
    density, neutron at 60~K, and the published HAR (one hydrogen not positive definite there);
    heavy-atom ellipsoids are those of the ML model in all three. (b) X--H
    distances of the refined models (spherical atoms, ML) and of the published HAR structure
    against the 60~K neutron structure.}
  \label{sfig:alanine}
\end{figure}

L-alanine at 23~K~\cite{destro1988} has both a published HAR and a 60~K neutron
structure~\cite{wilson2005}, so it was refined with free hydrogens against the ML density and
compared with both (Figure~\ref{sfig:alanine},
Table~\ref{stab:alanine}). With ML, the X--H distances of the seven hydrogens deviate from the
neutron values by $-13$~m\AA{} on average (RMS~17~m\AA) with free hydrogen
displacement parameters (Olex2, reflection file of the published HAR) and by $-12$ (RMS~17)~m\AA{} with the hydrogen
$U_\mathrm{iso}$ tied to the parent atom (GPU engine, Set A reflection file). The deviation is $-28$ (RMS
31)~m\AA{} with MATTS and $-11$ (RMS~15)~m\AA{} for the published
HAR (SCAN functional, free anisotropic hydrogens). With the exact gradient of
Section~\ref{ssec:exact} and free anisotropic hydrogen displacement parameters on the reflection
file of the published HAR, the ML deviation is $-12$ (RMS~16)~m\AA, the same as without it, and
$-7.2$~m\AA{} with $U_\mathrm{iso}$ tied and the Set A reflection file. Without
the exact gradient, the ML result does not depend on the treatment of the hydrogen displacement
parameters, the weighting scheme, the program (GPU engine or Olex2), the starting model or the
reflection file (two processings of the same crystal).

Freely refined anisotropic hydrogens are poorly determined by X-ray data and can require
restraints~\cite{sankolli2025}. In tri-aspartic acid trihydrate at 8~K, refined in Olex2 with the
deposited instructions, several hydrogen ADPs are not positive definite with either scattering
model once the deposited hydrogen ADP restraints are removed (Table~\ref{stab:ddd}).

\begin{table}[tb]
  \centering\footnotesize
  \caption[L-alanine: Olex2 refinements]{L-alanine at 23~K, Olex2 (\texttt{olex2.refine}), free hydrogens: $R_1$, $wR_2$, mean X--H
    (\AA) and mean $|\Delta r|$ of the hydrogen positions from the 60~K neutron structure.}
  \label{stab:alanine}
  \begin{tabular}{lcccccc}
\toprule
refinement & $R_1$ (\%) & $wR_2$ (\%) & N--H (mean, \AA) & C$_\alpha$--H (\AA) & C$_\beta$--H (mean, \AA) & $\langle|\Delta r|\rangle$ (m\AA) \\
\midrule
independent atoms, olex2.refine & 2.73 & 6.05 & 0.981 & 1.002 & 0.992 & 95 \\
HAR with SCAN, published & 1.87 & 3.10 & 1.028 & 1.092 & 1.094 & 12 \\
ML scattering factors, olex2.refine & 1.86 & 3.08 & 1.029 & 1.097 & 1.087 & 13 \\
\midrule
neutron, 60 K & & & 1.048 & 1.097 & 1.099 & \\
\bottomrule
\end{tabular}
\end{table}

\begin{table}[tb]
  \centering\footnotesize
  \caption[Tri-aspartic acid trihydrate: hydrogen ADPs]{Tri-aspartic acid trihydrate at 8~K, refined in Olex2 from the deposited instructions:
    $R_1$, $wR_2$ and hydrogen ADPs that are not positive definite, with and without the deposited
    hydrogen ADP restraints.}
  \label{stab:ddd}
  \begin{tabular}{lccc}
\toprule
refinement & $R_1$ (\%) & $wR_2$ (\%) & NPD hydrogen ADPs (of 17) \\
\midrule
HAR with DFT, published (restrained H ADPs) & 3.87 & 10.09 & 0 \\
independent atoms, their restraints & 4.31 & 11.24 & 6 \\
independent atoms, H ADP restraints removed & 4.24 & 10.99 & 17 \\
ML scattering factors, their restraints & 3.87 & 10.08 & 1 \\
ML scattering factors, H ADP restraints removed & 3.86 & 9.99 & 11 \\
\bottomrule
\end{tabular}
\end{table}

\subsection{Set A: 22 cryogenic structures}
\label{ssec:setA}

Set A~\cite{dittrich2025} tests whether the gain of the ML density holds across 22 cryogenic
small-molecule structures, in every refinement program. The structures were refined from the models
and data as received,
with the restraints of the original publication, in the GPU engine (Table~\ref{stab:setA}a), in
Olex2 (Table~\ref{stab:setA}b) and in SHELXL (Table~\ref{stab:setA}c). DL-aspartic acid
is deposited on $F$ (\texttt{HKLF~3}), which Olex2 reads incorrectly, so its data were converted to
$F^2$ (\texttt{HKLF~4}) for every route.

\paragraph{Data outliers.} A few low-order reflections can determine the free-hydrogen geometry of a
structure (L-threonine below), so outliers are removed by one rule that does not depend on the
scattering model. A reflection is omitted when $|F_\mathrm o^2-F_\mathrm c^2|/\sigma(F_\mathrm o^2)>10$ in all three
SHELXL riding fits (IAM, BODD and ML), with reflections matched up to Laue symmetry, and only in
structures where such reflections are at most 0.5\,\% of the unique data. Twelve structures lose
1--7 reflections (41 in total, mostly at low order). Acetamide, DL-aspartic acid, ibuprofen, MBADNP
and RDX (0.7--3.0\,\%, systematic misfit rather than isolated outliers) and the five structures
without outliers keep all data. The rule changes the medians of the set by at most 0.1
points, and it is applied in every route.

\paragraph{Hydrogen treatment.} With riding hydrogens, each model is quoted at its usual riding
distances: the IAM at the X-ray default X--H distances and the aspherical models at the neutron
distances. In Olex2, the neutron distances are set by \texttt{UpdateAfix}, the command that resets
the riding X--H distances and adds a low-temperature increment of 0.02~\AA{} at 20~K; one NH$_3$
group of lincomycin has no table entry and stays at 0.93~\AA. Moving the IAM hydrogens to neutron
distances raises the IAM $R_1$ in all 22 structures (median $+5.1\,\%$), so the IAM at X-ray
distances is the stronger baseline. The three programs agree in $R_1$ only at matched riding distances:
with the IAM at neutron distances, the Olex2 $R_1$ is higher than that of the engine by up to 0.12 points (\texttt{LHIS1}, 3.52
against 3.40\,\%), because \texttt{UpdateAfix} adds the 0.02~\AA{} increment, which the engine does not apply
(Table~\ref{stab:setA}a,b).

In the GPU engine, $R_1$ falls against this baseline (the IAM with riding hydrogens at X-ray distances, the usual IAM protocol; Table~\ref{stab:setA}a) in all 22 structures, by a median
24.2\,\% with ML and 22.8\,\% with MATTS for riding hydrogens and by
26.1 and 24.0\,\% for free hydrogens. $R_1$ with ML and with MATTS agree within about 0.1 points in 20 of the 22 structures for both hydrogen treatments, and
in glycine and RDX it is lower with ML by 0.14 to 0.22 points. Single-precision runs on different devices differ by up to
0.006 points, so smaller differences are not resolved. Freeing the hydrogens
helps the IAM little (median $-1.1\,\%$ against the riding IAM, range $-3.4$ to $+0.3\,\%$), and
against the IAM with free hydrogens (the like-for-like comparison, in the free-hydrogen column of Table~\ref{stab:setA}a), $R_1$ is lower by a median 24.7\,\% with ML and 23.3\,\% with
MATTS, in all 22 structures, so the gain from freeing the hydrogens needs the aspherical density.

Ten structures have a single-crystal neutron reference (88 hydrogens; sources in Table~\ref{stab:data}): L-alanine
(60~K), glycine (288~K), DL-serine, L-threonine and RDX (295~K), N-acetyl-4-hydroxyproline (9~K), acetamide
(23~K), both L-histidine polymorphs (5~K) and ibuprofen (100~K). Over the 6\
references at 100~K or below (61 hydrogens), which are least affected by the
libration shortening of room-temperature X--H distances, the free-hydrogen X--H RMS deviation is
27 (ML), 38 (MATTS) and 133~m\AA{} (IAM), against
24, 37 and 134~m\AA{} over all ten.

\paragraph{ML scattering factors in SHELXL.} In the SHELXL route, SHELXL refines with its own least squares and receives the
aspherical part of the ML scattering factors through \texttt{ABIN} (Section~\ref{ssec:refroutes}). With the inputs of the engine and the weighting scheme of the deposited model,
kept in every round, this route gives the same $R_1$
in all 22 structures (Table~\ref{stab:setA}c): within 0.06 points for the IAM, 0.07 for ML with
riding hydrogens and 0.01 for ML with free hydrogens. As in the engine, $R_1$ with
ML is below the IAM by a median 24.3\,\% with riding and
26.0\,\% with free hydrogens. Against the BODD databank model of the original publication, also
refined in SHELXL with free hydrogens, ML is lower in 22 of 22 structures (median
$-13.6\,\%$). A free-hydrogen refinement of one structure takes under a minute on
one GPU (RTX 4070 Ti SUPER, single precision; Table~\ref{stab:timings}).

\paragraph{Acetamide and L-threonine.} Acetamide is limited by its data (0.77~\AA, 751 unique reflections,
$R_\mathrm{int}=0.13$, hydrogen coordinate uncertainties five times those of the other
structures). L-Threonine (Ag~K$\alpha$, 0.37~\AA, 12~K) has the weakest low-angle shells of the ten
structures with a neutron reference (median $I/\sigma(I)$ of 38 below 0.3~\AA$^{-1}$, against
46--537), and its free-hydrogen geometry depends on the seven low-order outliers removed by the rule
above. With them omitted, the ML refinement gives N--H distances of 0.98--1.05~\AA{} (neutron
1.02--1.04~\AA) and an RMS deviation of 26~m\AA{} over the nine
hydrogens; the neutron reference is a 1973 room-temperature structure, the only one available.

Refining extinction does not replace the omission. With \texttt{EXTI} on all data, the ML
free-hydrogen $R_1$ is 2.03\,\% and the X--H RMS deviation 62~m\AA{}
(2.05\,\% and 62~m\AA{} without it), against 1.91\,\% and
26~m\AA{} with the seven reflections omitted. The outliers do not look like
extinction either: extinction lowers the strong low-angle intensities, whereas 3 of the seven outliers have
$F_\mathrm o^2$ above $F_\mathrm c^2$ (by 15.5--16.6$\sigma$).

\FloatBarrier
{\footnotesize
\setlength{\tabcolsep}{4.5pt}
\begin{longtable}{lccccccc@{\hspace{12pt}}cccc}
  \caption[Set A: $R_1$ in the three refinement programs]{Set A: $R_1$ (\%) in the GPU engine, in
    Olex2 (\texttt{olex2.refine}, deposited weights) and in SHELXL (\texttt{ABIN} route), data outliers omitted. Riding hydrogens are at the X-ray default (X) or
    neutron (N) X--H distances; free hydrogens have refined positions and $U_\mathrm{iso}$ tied to
    the parent atom. BODD: the databank model of the original publication~\cite{dittrich2025}, as
    published and rerun in SHELXL. Dashes: refinement not run with that program. Structures are labeled by the file names
    of the original publication.}\label{stab:setA}\\
  \toprule
  & \multicolumn{7}{c}{riding H} & \multicolumn{4}{c}{free H}\\
  \cmidrule(lr){2-8}\cmidrule(lr){9-12}
  & \multicolumn{2}{c}{IAM} & \multicolumn{2}{c}{ML} & MATTS & \multicolumn{2}{c}{BODD}
  & IAM & ML & MATTS & BODD\\
  \cmidrule(lr){2-3}\cmidrule(lr){4-5}\cmidrule(lr){6-6}\cmidrule(lr){7-8}
  structure & X & N & X & N & N & publ. & rerun & & & & \\
  \midrule\endfirsthead
  \toprule
  & \multicolumn{7}{c}{riding H} & \multicolumn{4}{c}{free H}\\
  \cmidrule(lr){2-8}\cmidrule(lr){9-12}
  & \multicolumn{2}{c}{IAM} & \multicolumn{2}{c}{ML} & MATTS & \multicolumn{2}{c}{BODD}
  & IAM & ML & MATTS & BODD\\
  \cmidrule(lr){2-3}\cmidrule(lr){4-5}\cmidrule(lr){6-6}\cmidrule(lr){7-8}
  structure & X & N & X & N & N & publ. & rerun & & & & \\
  \midrule\endhead
  \bottomrule\endfoot
  \multicolumn{12}{l}{\textit{(a) GPU engine}}\\
      \texttt{ACET23K} & 4.45 & 4.89 & -- & 3.99 & 4.00 & -- & -- & 4.31 & 3.90 & 3.81 & -- \\
    \texttt{ALA} & 2.61 & 2.85 & -- & 1.92 & 1.97 & -- & -- & 2.59 & 1.89 & 1.95 & -- \\
    \texttt{CODEINE} & 3.36 & 3.48 & -- & 2.44 & 2.50 & -- & -- & 3.29 & 2.33 & 2.40 & -- \\
    \texttt{DLALA} & 2.46 & 2.66 & -- & 1.83 & 1.85 & -- & -- & 2.44 & 1.82 & 1.84 & -- \\
    \texttt{DLASP} & 2.92 & 3.05 & -- & 2.29 & 2.37 & -- & -- & 2.90 & 2.31 & 2.37 & -- \\
    \texttt{GLUTATHION} & 3.96 & 4.10 & -- & 3.59 & 3.63 & -- & -- & 3.91 & 3.52 & 3.57 & -- \\
    \texttt{GLY} & 2.20 & 2.38 & -- & 1.48 & 1.62 & -- & -- & 2.20 & 1.44 & 1.59 & -- \\
    \texttt{HYPRO} & 3.26 & 3.43 & -- & 2.56 & 2.59 & -- & -- & 3.18 & 2.50 & 2.52 & -- \\
    \texttt{IBU} & 3.72 & 3.89 & -- & 2.68 & 2.71 & -- & -- & 3.73 & 2.65 & 2.69 & -- \\
    \texttt{IMI} & 4.73 & 4.82 & -- & 4.39 & 4.40 & -- & -- & 4.62 & 4.30 & 4.30 & -- \\
    \texttt{LHIS1} & 2.94 & 3.40 & -- & 1.73 & 1.80 & -- & -- & 2.86 & 1.67 & 1.70 & -- \\
    \texttt{LHIS2} & 3.12 & 3.46 & -- & 1.97 & 2.00 & -- & -- & 3.07 & 1.93 & 1.93 & -- \\
    \texttt{LINCO11} & 2.81 & 2.97 & -- & 2.26 & 2.30 & -- & -- & 2.73 & 2.20 & 2.25 & -- \\
    \texttt{MBADNP} & 3.32 & 3.45 & -- & 2.49 & 2.61 & -- & -- & 3.28 & 2.45 & 2.56 & -- \\
    \texttt{MORPHINE} & 3.20 & 3.38 & -- & 2.44 & 2.43 & -- & -- & 3.12 & 2.37 & 2.33 & -- \\
    \texttt{NCLBA} & 2.14 & 2.21 & -- & 1.63 & 1.70 & -- & -- & 2.14 & 1.63 & 1.69 & -- \\
    \texttt{POULAIN} & 4.32 & 4.48 & -- & 3.31 & 3.41 & -- & -- & 4.30 & 3.28 & 3.39 & -- \\
    \texttt{RDX20} & 2.72 & 2.85 & -- & 1.67 & 1.86 & -- & -- & 2.68 & 1.55 & 1.77 & -- \\
    \texttt{SER} & 3.01 & 3.22 & -- & 2.00 & 2.04 & -- & -- & 2.98 & 1.95 & 1.97 & -- \\
    \texttt{STRYCHNINE} & 4.29 & 4.47 & -- & 3.44 & 3.48 & -- & -- & 4.25 & 3.38 & 3.42 & -- \\
    \texttt{THR} & 2.32 & 2.47 & -- & 1.90 & 1.98 & -- & -- & 2.33 & 1.91 & 1.99 & -- \\
    \texttt{THYMIDIN} & 2.69 & 2.83 & -- & 1.84 & 1.85 & -- & -- & 2.66 & 1.80 & 1.79 & -- \\ 
  \midrule
  \multicolumn{12}{l}{\textit{(b) Olex2}}\\
      \texttt{ACET23K} & 4.37 & 4.93 & 4.20 & 3.91 & -- & -- & -- & 4.21 & 3.81 & -- & -- \\
    \texttt{ALA} & 2.61 & 2.91 & 2.35 & 1.93 & -- & -- & -- & 2.59 & 1.90 & -- & -- \\
    \texttt{CODEINE} & 3.37 & 3.53 & 2.84 & 2.44 & -- & -- & -- & 3.29 & 2.33 & -- & -- \\
    \texttt{DLALA} & 2.46 & 2.72 & 2.11 & 1.84 & -- & -- & -- & 2.44 & 1.82 & -- & -- \\
    \texttt{DLASP} & 2.92 & 3.09 & 2.52 & 2.30 & -- & -- & -- & 2.90 & 2.31 & -- & -- \\
    \texttt{GLUTATHION} & 3.99 & 4.19 & 3.83 & 3.62 & -- & -- & -- & 3.91 & 3.52 & -- & -- \\
    \texttt{GLY} & 2.15 & 2.39 & 1.91 & 1.43 & -- & -- & -- & 2.14 & 1.38 & -- & -- \\
    \texttt{HYPRO} & 3.28 & 3.49 & 2.76 & 2.61 & -- & -- & -- & 3.18 & 2.50 & -- & -- \\
    \texttt{IBU} & 3.74 & 3.98 & 3.25 & 2.71 & -- & -- & -- & 3.75 & 2.67 & -- & -- \\
    \texttt{IMI} & 4.77 & 4.89 & 4.58 & 4.44 & -- & -- & -- & 4.66 & 4.34 & -- & -- \\
    \texttt{LHIS1} & 2.95 & 3.52 & 2.19 & 1.77 & -- & -- & -- & 2.86 & 1.67 & -- & -- \\
    \texttt{LHIS2} & 3.12 & 3.55 & 2.37 & 2.01 & -- & -- & -- & 3.07 & 1.93 & -- & -- \\
    \texttt{LINCO11} & 2.82 & 3.03 & 2.54 & 2.30 & -- & -- & -- & 2.74 & 2.20 & -- & -- \\
    \texttt{MBADNP} & 3.32 & 3.49 & 2.86 & 2.50 & -- & -- & -- & 3.28 & 2.45 & -- & -- \\
    \texttt{MORPHINE} & 3.21 & 3.44 & 2.76 & 2.46 & -- & -- & -- & 3.12 & 2.37 & -- & -- \\
    \texttt{NCLBA} & 2.14 & 2.23 & 1.82 & 1.64 & -- & -- & -- & 2.14 & 1.63 & -- & -- \\
    \texttt{POULAIN} & 4.32 & 4.52 & 3.77 & 3.31 & -- & -- & -- & 4.30 & 3.28 & -- & -- \\
    \texttt{RDX20} & 2.72 & 2.88 & 1.93 & 1.67 & -- & -- & -- & 2.68 & 1.55 & -- & -- \\
    \texttt{SER} & 3.01 & 3.29 & 2.33 & 2.03 & -- & -- & -- & 2.98 & 1.95 & -- & -- \\
    \texttt{STRYCHNINE} & 4.29 & 4.53 & 3.79 & 3.45 & -- & -- & -- & 4.26 & 3.38 & -- & -- \\
    \texttt{THR} & 2.34 & 2.53 & 2.20 & 1.95 & -- & -- & -- & 2.33 & 1.91 & -- & -- \\
    \texttt{THYMIDIN} & 2.72 & 2.91 & 2.13 & 1.91 & -- & -- & -- & 2.66 & 1.81 & -- & -- \\ 
  \midrule
  \multicolumn{12}{l}{\textit{(c) SHELXL}}\\
      \texttt{ACET23K} & 4.32 & -- & -- & 3.87 & -- & 4.09 & 4.09 & 4.20 & 3.81 & -- & 3.95 \\
    \texttt{ALA} & 2.61 & -- & -- & 1.92 & -- & 2.39 & 2.36 & 2.59 & 1.90 & -- & 2.35 \\
    \texttt{CODEINE} & 3.37 & -- & -- & 2.45 & -- & 2.98 & 2.98 & 3.29 & 2.33 & -- & 2.87 \\
    \texttt{DLALA} & 2.46 & -- & -- & 1.83 & -- & 2.23 & 2.23 & 2.44 & 1.82 & -- & 2.20 \\
    \texttt{DLASP} & 2.91 & -- & -- & 2.29 & -- & 2.62 & 2.62 & 2.90 & 2.33 & -- & 2.62 \\
    \texttt{GLUTATHION} & 3.99 & -- & -- & 3.61 & -- & 3.90 & 3.84 & 3.91 & 3.52 & -- & 3.77 \\
    \texttt{GLY} & 2.20 & -- & -- & 1.48 & -- & 1.93 & 1.94 & 2.20 & 1.44 & -- & 1.93 \\
    \texttt{HYPRO} & 3.28 & -- & -- & 2.59 & -- & 2.89 & 2.89 & 3.18 & 2.50 & -- & 2.80 \\
    \texttt{IBU} & 3.74 & -- & -- & 2.70 & -- & 3.40 & 3.46 & 3.75 & 2.67 & -- & 3.45 \\
    \texttt{IMI} & 4.78 & -- & -- & 4.44 & -- & 4.67 & 4.66 & 4.67 & 4.35 & -- & 4.50 \\
    \texttt{LHIS1} & 2.95 & -- & -- & 1.73 & -- & 2.25 & 2.24 & 2.86 & 1.67 & -- & 2.17 \\
    \texttt{LHIS2} & 3.12 & -- & -- & 1.97 & -- & 2.43 & 2.43 & 3.07 & 1.93 & -- & 2.39 \\
    \texttt{LINCO11} & 2.82 & -- & -- & 2.28 & -- & 2.63 & 2.62 & 2.74 & 2.20 & -- & 2.54 \\
    \texttt{MBADNP} & 3.32 & -- & -- & 2.50 & -- & 2.87 & 2.87 & 3.29 & 2.46 & -- & 2.82 \\
    \texttt{MORPHINE} & 3.21 & -- & -- & 2.45 & -- & 2.65 & 2.65 & 3.11 & 2.36 & -- & 2.54 \\
    \texttt{NCLBA} & 2.14 & -- & -- & 1.63 & -- & 1.88 & 1.88 & 2.14 & 1.63 & -- & 1.88 \\
    \texttt{POULAIN} & 4.31 & -- & -- & 3.31 & -- & 3.89 & 3.89 & 4.30 & 3.28 & -- & 3.85 \\
    \texttt{RDX20} & 2.72 & -- & -- & 1.67 & -- & 2.47 & 2.47 & 2.68 & 1.55 & -- & 2.43 \\
    \texttt{SER} & 3.01 & -- & -- & 2.01 & -- & 2.41 & 2.35 & 2.98 & 1.95 & -- & 2.30 \\
    \texttt{STRYCHNINE} & 4.30 & -- & -- & 3.44 & -- & 3.86 & 3.86 & 4.26 & 3.39 & -- & 3.79 \\
    \texttt{THR} & 2.34 & -- & -- & 1.95 & -- & 2.19 & 2.12 & 2.33 & 1.91 & -- & 2.08 \\
    \texttt{THYMIDIN} & 2.72 & -- & -- & 1.91 & -- & 2.23 & 2.20 & 2.66 & 1.81 & -- & 2.10 \\ 
\end{longtable}}
\FloatBarrier

\subsection{Routine-quality data: the refinements of Jha et al.}
\label{ssec:jha}

Set A consists of cryogenic data of high quality. The 17 refinements of Jha et
al.~\cite{jha2023} cover data of normal quality (100 and 300~K, a twin, frameworks
with a solvent mask), for which TAAM and HAR refinements are deposited. With the deposited
instructions, our IAM re-runs reproduce the deposited $R_1$ within 0.01 points, except for the twin
(0.11 points) and for 6 at 300~K, whose deposited IAM file is a copy of the TAAM one. With ML,
$R_1$ reaches or improves on the lowest deposited aspherical $R_1$ (TAAM or HAR) in
15 of the 17 refinements (Table~\ref{stab:jha}), and is 0.03 and 0.04 points above
it for 7 and for 3 at 100~K. On the two frameworks, every aspherical model stays
within 0.11 points of the IAM, since the diffuse pore content limits every model.

\begin{table}[tb]
  \centering\footnotesize
  \caption[Refinements of Jha et al.]{The 17 refinements of Jha et al.: $R_1$ (\%) of the deposited IAM, TAAM and HAR models
    (HAR: the lowest of the deposited basis sets), our IAM rerun and the ML refinement with the
    deposited instructions, and the cost of the ML table per cycle on one CPU (s; AMD Threadripper
    PRO 5945WX, 24 threads, otherwise idle). $^a$The deposited IAM file is a copy of the TAAM one.}
  \label{stab:jha}
  \begin{tabular}{llcccccc}
\toprule
structure & formula & IAM (dep.) & TAAM (dep.) & HAR (dep.) & IAM (ours) & ML (ours) & ML table (s/cycle) \\
\midrule
1 & C$_{4}$ H$_{4}$ N & 3.33 & 2.27 & -- & 3.33 & 2.19 & 2 \\
2 & C$_{6}$ H$_{7.5}$ N$_{3.5}$ O & 3.48 & 1.62 & -- & 3.48 & 1.55 & 4 \\
3 (100 K) & C$_{31}$ H$_{26}$ N$_{6}$ O$_{5}$ & 9.25 & 9.17 & 8.84 & 9.25 & 8.88 & 11 \\
3 (300 K) & C$_{31}$ H$_{26}$ N$_{6}$ O$_{5}$ & 9.92 & 9.20 & -- & 9.91 & 9.20 & 11 \\
4 (100 K) & C$_{44}$ H$_{25}$ N$_{11}$ & 4.92 & 3.53 & -- & 4.92 & 3.52 & 8 \\
4 (300 K) & C$_{44}$ H$_{25}$ N$_{11}$ & 6.18 & 5.30 & -- & 6.18 & 5.21 & 8 \\
5 (100 K) & C$_{23}$ H$_{23}$ N$_{5}$ O$_{4}$ & 5.64 & 4.89 & -- & 5.63 & 4.82 & 9 \\
5 (300 K) & C$_{23}$ H$_{23}$ N$_{5}$ O$_{4}$ & 5.34 & 4.42 & -- & 5.34 & 4.38 & 9 \\
6 (100 K) & C$_{26}$ H$_{22}$ N$_{6}$ & 4.94 & 3.56 & -- & 4.94 & 3.48 & 3 \\
6 (300 K) & C$_{26}$ H$_{22}$ N$_{6}$ & --$^a$ & 4.22 & -- & 5.02 & 4.15 & 3 \\
7 & C$_{19}$ H$_{23}$ N$_{3}$ O$_{3}$ & 5.75 & 5.04 & -- & 5.75 & 5.07 & 6 \\
7 (disorder modelled) & C$_{19}$ H$_{23}$ N$_{3}$ O$_{3}$ & 3.32 & 2.32 & 2.41 & 3.32 & 2.30 & 8 \\
8 (COF, mask) & C$_{1.691}$ H$_{1.155}$ N$_{0.165}$ & 6.18 & 6.29 & -- & 6.18 & 6.25 & 4 \\
9 (COF, mask) & C$_{1.065}$ H$_{0.727}$ N$_{0.104}$ & 7.81 & 7.83 & -- & 7.81 & 7.75 & 7 \\
10 & C$_{77}$ H$_{93}$ N$_{3}$ O$_{6}$ & 5.17 & 3.71 & -- & 5.16 & 3.69 & 18 \\
11 (twin) & C$_{10}$ H$_{13}$ N O$_{4}$ S & 4.32 & 3.92 & -- & 4.21 & 3.89 & 6 \\
12 & C$_{6}$ H$_{10}$ N Na O$_{3}$ & 3.35 & -- & 2.64 & 3.35 & 2.49 & 4 \\
\bottomrule
\end{tabular}
\end{table}

\subsection{ML against DFT densities: model error and crystal environment}
\label{ssec:dfthar}

Two effects separate an ML-HAR from a standard HAR: the error of the model against its reference
DFT, and the crystal environment, which the ML density of the periodic cell includes and an
isolated-molecule DFT calculation does not. To separate them, L-alanine, L-histidine, ibuprofen and thymidine
of Set A were refined with DFT densities at the reference level of the model
($\omega$B97M-V/def2-TZVPD, density fitted in the Coulomb metric on the def2-universal-jfit
basis~\cite{weigend2006}, computed with PySCF~\cite{pyscf2020}), with free hydrogens and three HAR
iterations. We find that the model reproduces its reference density and that the remaining
difference in $R_1$ comes from the crystal environment. ``DFT'' here is the density-fitted DFT density, the training target
of the model; the exact DFT density (row ``exact density'' of Table~\ref{stab:dftbench}) gives $R_1$ values that differ from it by up to 0.013 points (ibuprofen, where this difference equals the gap between the ML density and the DFT molecules in the cell).
The agreement is a comparison of the model with DFT at the crystal geometries of the four molecules. In the OMol25 training
data, L-alanine is present with 22 structures whose heavy-atom geometry lies within 0.15~\AA{} RMS of the crystal geometry, L-histidine only through conformers
at least 0.41~\AA{} from it, thymidine only through nucleoside fragments of DNA at least 0.45~\AA{} from it, and neutral ibuprofen not at all (searched by formula and heavy-atom skeleton among neutral systems; charged
variants were not searched).

Only the source of the density changes between these refinements: the refinement code, the
geometry of each iteration, the expansion to the unit cell, the periodic Hirshfeld partition (27
lattice images, same grids), the data, restraints and options are the same, and the DFT density
enters through the interface the ML model uses. The density sources, one per row of
Table~\ref{stab:dftbench}, are:
\begin{itemize}
\item the ML density of the periodic cell, used throughout this work;
\item ML and DFT for one isolated molecule, assembled in the cell, so that the crystal enters the
  partition but not the SCF (DFT also with the exact density on the Hirshfeld grids);
\item DFT with one isolated-molecule SCF per molecule of the cell;
\item DFT with each molecule in the field of the Hirshfeld charges of all other molecules within
  12~\AA{} (Gaussian-smeared with 0.8~\AA, neutralized per molecule, taken from the
  isolated-molecule densities);
\item as a check of the level of theory, DFT molecules in the cell of L-alanine with the def2-SVP
  orbital basis.
\end{itemize}
Riding hydrogens at neutron distances give the same ordering of the density sources.

\begin{figure}[tbp]
  \centering
  \includegraphics[width=0.6\textwidth]{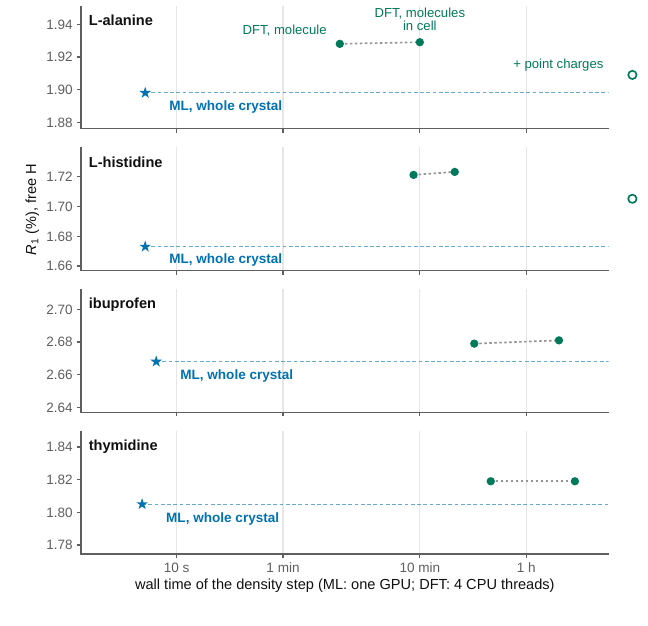}
  \caption[Crystal environment in HAR]{Crystal environment in HAR. Free-hydrogen $R_1$ of L-alanine, L-histidine, ibuprofen and thymidine
    against the wall time of the density step of the three-iteration HAR loop (Table~\ref{stab:dftdiff}).
    Green dots: HAR with DFT at the reference level of the model on the isolated molecule and on the
    molecules in the cell, at the sum of the SCF wall times on four threads of the workstation CPU.
    Blue star: the ML density of the whole crystal, at the wall time of the scattering-factor step on
    the RTX 4070 Ti SUPER of the same workstation in single precision; dashed line: its $R_1$.
    Open circles, right of the time axis: $R_1$ of HAR with DFT and point charges for the crystal
    (L-alanine, L-histidine), plotted without a time. The $R_1$ values are those of Table~\ref{stab:dftbench}.}
  \label{sfig:environment}
\end{figure}

For isolated molecules, ML and DFT scattering factors differ by at most 3$\times10^{-4}$
relative RMS (RMS of the difference over all atoms and measured reflections, divided by the RMS of
the DFT scattering factors) and the free-hydrogen $R_1$ by at most 0.003 points,
whereas the DFT density with the smaller def2-SVP basis differs from the ML one by
55.6$\times10^{-4}$ (L-alanine, Table~\ref{stab:dftdiff}), so the model reproduces
the density at its reference level. With the periodic ML density, $R_1$ is lower than with the DFT
molecules in the cell by 0.013--0.05 points (Figure~\ref{sfig:environment},
Table~\ref{stab:dftbench}). Point charges close 29--64\,\% of this
gap (computed for all but thymidine), so the gap comes from the crystal
environment. The embedding charges are not self-consistent, and the
charge projection of the ML densities is not applied to the DFT densities. These CPU refinements are
deterministic.

\begin{table}[tb]
  \centering\footnotesize
  \caption[DFT-HAR against ML-HAR]{DFT-HAR at the reference level of the model against ML-HAR, free hydrogens: $R_1$ (\%)
    and X--H deviation from the neutron structure (mean/RMS, m\AA) for L-alanine, L-histidine,
    ibuprofen and thymidine (no neutron structure available). Every row is a HAR loop of three iterations.
    DFT is the density-fitted density.}
  \label{stab:dftbench}
  \begin{tabular}{lrrrrrrr}
  \toprule
   & \multicolumn{4}{c}{$R_1$} & \multicolumn{3}{c}{X--H vs neutron} \\
  density & Ala & His & Ibu & Thy & Ala & His & Ibu \\
  \midrule
  IAM, riding H & 2.609 & 2.948 & 3.741 & 2.720 &$-123.9$/124.8 & $-130.0$/131.3 & $-101.5$/103.8 \\
  ML, periodic cell & 1.898 & 1.673 & 2.668 & 1.805 & $-12.0$/16.5 & $-20.6$/23.1 & $13.5$/22.8 \\
  ML, isolated molecule & 1.931 & 1.720 & 2.682 & 1.820 & $-18.0$/22.1 & $-25.3$/29.0 & $10.7$/21.1 \\
  DFT, isolated molecule & 1.928 & 1.721 & 2.679 & 1.819 & $-17.8$/21.9 & $-25.2$/29.1 & $10.7$/21.1 \\
  DFT, isolated molecule, exact density & 1.924 & 1.724 & 2.666 & -- & $-16.7$/21.3 & $-23.0$/26.5 & $12.3$/22.1 \\
  DFT, molecules in cell & 1.929 & 1.723 & 2.681 & 1.819 & $-17.8$/21.9 & $-24.7$/28.2 & $10.9$/21.2 \\
  DFT, point-charge embedding & 1.909 & 1.705 & 2.677 & -- & $-16.1$/20.1 & $-23.2$/26.3 & $11.2$/21.4 \\
  DFT, molecules in cell, def2-SVP & 1.959 & -- & -- & -- & $-16.4$/21.1 & -- & -- \\
  \bottomrule
  \end{tabular}
\end{table}

\begin{table}[tb]
  \centering\footnotesize
  \caption[ML against DFT densities: differences and cost]{Differences between the ML density and the DFT densities at the ML-refined free-H
    geometry: relative RMS of the scattering-factor difference ($10^{-4}$) / RMS Hirshfeld charge
    difference ($10^{-3}$\,e), and wall time of the density step of the three-iteration free-H loop.
    ML scattering factors: one RTX 4070 Ti SUPER in single precision; DFT: sum of the SCF wall times on
    four threads of the CPU of the same host (AMD Ryzen Threadripper PRO 5945WX).}
  \label{stab:dftdiff}
  \begin{tabular}{lrrrr}
  \toprule
  pair & Ala & His & Ibu & Thy \\
  \midrule
  ML vs DFT, isolated molecule & 2.6/1.6 & 2.8/0.9 & 1.5/0.6 & 1.9/0.6 \\
  ML vs DFT, isolated molecule, def2-SVP & 55.6/7.0 & 58.8/6.2 & -- & -- \\
  ML cell vs DFT molecules in cell & 50.5/24.1 & 50.5/18.6 & 26.8/9.9 & 30.3/16.2 \\
  ML cell vs DFT point-charge embedding & 37.5/16.7 & 39.2/13.8 & 23.3/7.6 & -- \\
  \midrule
  ML scattering factors, one GPU (s) & 5.9 & 5.9 & 7.1 & 5.6 \\
  DFT isolated molecule, 4 threads (min) & 2.6 & 9.0 & 25 & 33 \\
  DFT molecules in cell, 4 threads (min) & 10 & 18 & 104 & 136 \\
  \bottomrule
  \end{tabular}
\end{table}

\subsection{Exact scattering-factor gradient}
\label{ssec:exact}

\begin{figure}[tbp]
  \centering
  \includegraphics[width=0.45\textwidth]{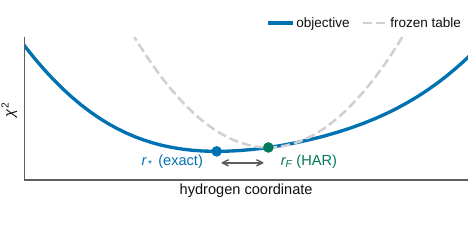}\\[1ex]
  \includegraphics[width=\columnwidth]{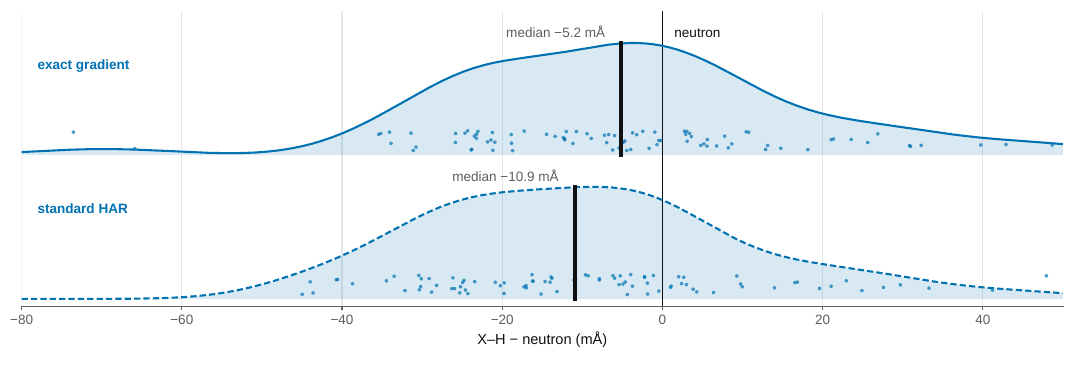}
  \caption[The scattering-factor derivative]{The scattering-factor derivative. Top: a Hirshfeld atom refinement converges where the
    frozen-table normal equations are stationary, $r_F$; the objective itself is stationary
    at $r_*$, and the difference is the derivative of the scattering factors with respect to the
    coordinates. Bottom: X--H distance minus neutron distance for the 88 freely refined hydrogens of the
    ten structures with a neutron reference, ML density, GPU engine. Dashed outline: standard HAR
    (frozen scattering-factor table); solid outline: exact gradient. Each outline is a kernel density estimate;
    dots are the individual hydrogens, thick vertical bars the medians, and the thin vertical line is
    the neutron value (zero). Hydrogens outside $-80$ to $+50$~m\AA{} are not shown.}
  \label{sfig:exact}
\end{figure}

In HAR, the scattering-factor table is held fixed inside the least squares and rebuilt between
macrocycles, so the converged model is a fixed point of the frozen-table normal equations, which in
general differs from a stationary point of the objective (Figure~\ref{sfig:exact}, top). The missing term
needs the derivative of the scattering factors with respect to the coordinates, which is available
for a differentiable density model. We find that including the term leaves $R_1$ nearly unchanged
and lengthens the X--H bonds by 5~m\AA{} on average. In each macrocycle, the derivative of the objective with respect to the
structure factors is propagated back through the Hirshfeld scattering factors and the predicted
coefficients to the coordinates, giving a gradient term $v$ (the density at fixed geometry does not depend on the
displacement parameters, so $v$ has no part along them). With $x$ the
vector of atomic coordinates (\AA), $x_0$ its value at the start of the macrocycle and
$S_\mathrm{frozen}$ the least-squares objective with the table held at $x_0$, the macrocycle then
minimizes $S_\mathrm{frozen}+v\cdot(x-x_0)+\|x-x_0\|^2/2\sigma_p^2$, where the last (proximal)
term, which acts on the coordinates only, with $\sigma_p=0.01$~\AA{} limits the step. The fixed point of this iteration is the
stationary point of the exact objective whatever the value of $\sigma_p$, so
$\sigma_p$ affects only the stability of the iteration; without the proximal term, the free
hydrogens of two of the 22 structures (glutathione and morphine) run away along $-v$. The Fourier transforms of the auxiliary functions are evaluated
in PyTorch and agree with PySCF to $10^{-8}$.

On Set A, the exact gradient changes $R_1$ by at most 0.07 points. Over the 56\
X--H bonds of L-alanine, N-acetyl-4-hydroxyproline, both L-histidine polymorphs and ibuprofen with
low-temperature neutron structures (acetamide is left out; see the weak cases above), the mean / RMS deviation is $-9.4$ /
22.7~m\AA{} with the frozen table, $-3.7$ / 20.7~m\AA{} with the
exact gradient and $-22.4$ / 35.5~m\AA{} with MATTS. Freeing the hydrogens
against the ML density moves the X--H distances by 79--140~m\AA{} (10th to 90th percentile; mean 107); the gradient term
adds $+5$~m\AA{} on average (RMS~10~m\AA), 5\,\% of the mean shift from freeing.

Over all ten structures with a neutron reference (88 hydrogens, free positions,
$U_\mathrm{iso}$ tied to the parent atom), the exact gradient moves the median X--H deviation from
$-10.9$ to $-5.2$~m\AA{} (mean $-10.4$ and
$-4.9$~m\AA) and the RMS from 24.2 to 22.5~m\AA{}
(Table~\ref{stab:exact_neutron}, Figure~\ref{sfig:exact}, bottom). The mean X--H distance grows in all ten
structures. The term shifts the distribution without narrowing it: both the mean deviation and the
RMS grow for $\alpha$-glycine, ibuprofen and RDX. For L-alanine, the mean deviation with the exact gradient is
$-7.2$~m\AA{} in this protocol and $-12$~m\AA{} with free
anisotropic hydrogen displacement parameters on the reflection file of the published HAR
(Section~\ref{ssec:small}). With the frozen table, both protocols give $-12.4$~m\AA{} in the GPU engine
($-13$~m\AA{} in Olex2 with free anisotropic hydrogens), so the effect of the exact gradient depends on the hydrogen displacement model, the reflection file
or both.

\begin{table}[tb]
  \centering\footnotesize
  \caption[Exact gradient: X--H per structure]{Mean X--H minus neutron (m\AA) per structure, GPU engine with the ML density, free
    hydrogen positions with $U_\mathrm{iso}$ tied to the parent atom, with the frozen scattering-factor
    table and with the exact gradient; data outliers omitted. The last two rows are the median and RMS over
    the 88 hydrogens; the median of the ten per-structure values is $-13.7$ (frozen) and $-9.4$~m\AA{} (exact).}
  \label{stab:exact_neutron}
    \begin{tabular}{lrr}
  \toprule
  structure & frozen (m\AA) & exact (m\AA) \\
  \midrule
  acetamide (23~K) & $-39.7$ & $-37.2$ \\
  L-alanine (60~K) & $-12.4$ & $-7.2$ \\
  $\alpha$-glycine (288~K) & $-2.0$ & $5.9$ \\
  \emph{N}-acetyl-4-hydroxyproline (9~K) & $-20.4$ & $-12.8$ \\
  ibuprofen (100~K) & $13.4$ & $18.5$ \\
  L-histidine, monoclinic (5~K) & $-21.0$ & $-16.6$ \\
  L-histidine, orthorhombic (5~K) & $-25.3$ & $-19.4$ \\
  RDX (295~K) & $5.1$ & $13.8$ \\
  DL-serine (295~K) & $-10.6$ & $-6.4$ \\
  L-threonine (295~K) & $-15.1$ & $-11.7$ \\
  \midrule
  all, median & $-10.9$ & $-5.2$ \\
  all, RMS & 24.2 & 22.5 \\
  \bottomrule
  \end{tabular}%
\end{table}

\subsection{Proton positions in short hydrogen bonds across the COD}
\label{ssec:cod}

In a short hydrogen bond the proton can be shared between donor and acceptor, so its position is a
sensitive test of free hydrogens refined from X-ray data. We find that the protons refined against
the ML density follow the neutron relation between proton position and donor--acceptor distance,
whereas the IAM protons lie too close to the donor. The survey covers every X-ray structure of the
Crystallography Open Database (COD) with deposited
$F_\mathrm o$, measured at or below 150~K, with
all elements in the domain of the model and a closed-shell ground state (16284\
screened), and with a short X--H$\cdots$Y contact (3710; distance D$\cdots$A
between donor D and acceptor A $\le2.65$~\AA{} for N and O donors and acceptors). The temperature cut keeps the thermal smearing of
the hydrogen density small, and the distance cut selects the short, strong hydrogen bonds in which
the proton can be shared. Of these, 3263 have usable
reflection files, and 3201 were refined with both models
(2780 organic, 421 with metals or other inorganic
components); the others fail conversion or refinement, for example for missing dispersion data,
refinement codes on coordinates or an impossible wavelength in the deposited files. Each deposited
CIF was converted with \texttt{formfactory refine prepare cif} and refined in the GPU engine with every hydrogen free, no restraints and no
per-structure adjustment, with the IAM and with ML (table rebuilt twice). In the refined models,
every N/O--H$\cdots$N/O contact with D$\cdots$A $\le2.70$~\AA{} is analyzed (structures are selected by a contact of at most 2.65~\AA, so
contacts between 2.65 and 2.70~\AA{} enter only for structures that also contain a shorter one).

\begin{figure}[tbp]
  \centering
  \includegraphics[width=0.6\textwidth]{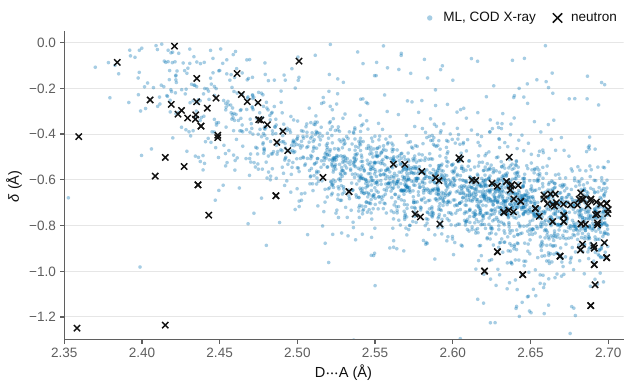}
  \caption[Proton coordinate in short O--H$\cdots$O bonds]{Proton coordinate $\delta=d(\mathrm{D{-}H})-d(\mathrm{H\cdots A})$ of every short
    O--H$\cdots$O bond (D$\cdots$A $\le2.70$~\AA) of the ML refinements of the COD survey (dots,
    free hydrogens) and of the single-crystal neutron structures of other compounds (crosses, same
    bond class). The binned medians are in Figure~2c of the main text.}
  \label{sfig:proton}
\end{figure}

$R_1$ is lower with ML in 3100 of 3201 structures (median
$-16.8\,\%$; organic $-18.5\,\%$, non-organic
$-7.0\,\%$, where heavy atoms dominate the scattering).
The 101 structures with a higher ML $R_1$ are mostly those that the IAM fits poorly: their median IAM $R_1$ is 6.5\,\% (4.0\,\% for all structures), and ML is worse in 28\,\% of the 152 structures with an IAM $R_1$ of 8\,\% or more, against 1\,\% of the 2412 below 5\,\%. In 86 of them $R_1$ rises by less than 5\,\% (61 by less than 2\,\%), and in one the ML refinement ends at $R_1$ above 30\,\% (the only such ML refinement, against two with the IAM). Of the 101 structures, 63 are organic and 38 contain metals or other inorganic components (38\,\%, against 13\,\% of all structures), with enrichment for Mo (3 of 15 structures containing it) and Re (3 of 8). Their resolution and temperature are close to those of the full set (median $d_\mathrm{min}$ 0.79 against 0.77~\AA, 100~K for both).
Over
2487 O--H$\cdots$O bonds, the proton coordinate $\delta=d(\mathrm{D{-}H})-d(\mathrm{H\cdots A})$
follows the relation between $\delta$ and D$\cdots$A of 132 bonds in
54 single-crystal neutron structures of other compounds
(Figure~\ref{sfig:proton}): the binned medians lie within $-0.04$ to
$+0.12$~\AA{} of the neutron medians (median offset $+0.005$~\AA),
against median offsets of $-0.20$~\AA{} for the IAM and $-0.27$~\AA{} for the deposited
models, whose hydrogens sit at X-ray distances. For the non-organic structures, the offset is
$+0.02$~\AA{} with ML and $-0.29$~\AA{} with the IAM. The
donor changes side between the deposited and the ML model in 71 of
3430 bonds (2\,\%), the bonds being all N/O--H$\cdots$N/O contacts of the analysis above with a fully occupied hydrogen in the ML-refined models of the 3201 structures, and the donor the nearer of the two N or O atoms.

For five compounds with both an X-ray and a neutron structure, the X--H
distances deviate from the neutron ones by 18--37~m\AA{}
RMS with ML and 102--156~m\AA{} with the IAM. The shared
proton of a hydrogen maleate is centered with ML ($\delta=-0.030$~\AA, neutron
$-0.001$~\AA) and off-center with the IAM ($-0.43$~\AA);
in the deposited X-ray model it already sits near the center ($-0.021$~\AA).

\FloatBarrier
\section{Proteins (X-ray)}
\label{ssec:proteins}

\subsection{Crambin (1EJG)}
\label{ssec:crambin}

Crambin is the protein on which we compare the three scattering models under three protocols of
increasing freedom, from the restrained deposited model to free hydrogens and released restraints.
In every protocol, $R_1$ is lower by 0.08--0.18 points with MATTS and ML than with the IAM, and the
two aspherical models are within 0.05 points of each other (Table~\ref{stab:crambin_rone}). With
free hydrogens, the median X--H distance is about 0.1~\AA{} too short with the IAM and within
30~m\AA{} of the neutron value with MATTS and ML.

The model is a SHELXL model of 1EJG (0.54~\AA, 100~K)~\cite{jelsch2000}, generated from the
deposited CIF file including disorder, with riding
hydrogens at the neutron distances of Allen and Bruno~\cite{allen2010}. It was refined in the GPU
engine against the SHELXL-merged data, with the two-parameter \texttt{SWAT} solvent model of SHELXL,
eight macrocycles and the same weights for every scattering model. In the ML refinements of all
proteins in this work, waters deposited without hydrogen atoms are left out of the density
prediction and given spherical free-atom scattering factors. Disorder is handled with one density
prediction per configuration (the ordered part plus one alternate per overlapping assembly), and the
occupancies are applied in the structure-factor sum.

The three protocols differ in what the data alone determine. With riding hydrogens, all restraints
of the model are kept. With free hydrogens, only the 217 hydrogens bonded to atoms outside alternate
conformers and solvent are freed, because the hydrogens of disordered parts and solvent are not
determined by the data and run away. With released restraints, the geometry and displacement
restraints (\texttt{DFIX}, \texttt{DANG}, \texttt{SADI}, \texttt{RIGU}, \texttt{ISOR}) are removed
wherever they bind only well-ordered atoms (non-hydrogen, outside alternate conformers and solvent,
starting $U_\mathrm{eq}<0.05$~\AA$^2$), so that these atoms follow the data alone.

\begin{table}[tb]
  \centering\small
  \caption[Crambin (1EJG): $R_1$ by protocol]{Crambin 1EJG, GPU engine with \texttt{SWAT}: $R_1$ (\%, $I>2\sigma$) of the IAM, MATTS
    and ML refinements under the three protocols.}
  \label{stab:crambin_rone}
  \begin{tabular}{lccc}
  \toprule
  protocol & IAM & MATTS & ML \\
  \midrule
  riding hydrogens & 7.75 & 7.60 & 7.57 \\
  217 hydrogens of ordered atoms free & 7.68 & 7.60 & 7.58 \\
  restraints of well-ordered atoms released & 7.74 & 7.60 & 7.57 \\
  \bottomrule
  \end{tabular}
\end{table}

$R_\mathrm{free}$ (5\,\% of the reflections) does not depend on the \texttt{RIGU} strength (esd
scales 0.2 to 3.2: IAM 8.35--8.47, ML
8.23--8.34\,\%). This free set is a random 5\,\% of reflections that
the deposited model was refined against (1EJG was deposited without free flags), so it is used to
choose the \texttt{RIGU} scale and not to compare scattering models. MATTS has no type for 76 of the
721 atoms of the first disorder configuration and 80 of
716 of the second (alternate conformers, ethanol and waters), which are modeled
as spherical atoms. The ML density covers the alternate conformers and the ethanol molecule, and
the waters, which carry no hydrogen atoms, are spherical in every model. On one RTX 4070 Ti SUPER
in single precision, the wall time of one restart is 62~s, of which 23~s for the ML table and
30~s for the eight macrocycles (Table~\ref{stab:timings}; the converged refinement takes two restarts).

Table~\ref{stab:crambin_xh} gives the X--H distances of the free hydrogens by bond class (all 217
are plotted in Figure~3b of the main text). Over all 217, the median X--H distance minus the
neutron value~\cite{chen2012} (PDB 4FC1, measured at 290~K, against X-ray data at 100~K) is $-113$~m\AA{} with the IAM, $+7$~m\AA{}
with MATTS and $+13$ to $+16$~m\AA{} with ML over the last
three restarts (restarts 28 to 30 of a chain of 30). In the last restart, after removing the 38, 29 and
32 outliers beyond 0.25~\AA, the RMS deviation is 134, 105\
and 95~m\AA, against a median standard uncertainty of 0.05~\AA. The
engine standard uncertainties of the individual ML X--H distances have a median of
0.047~\AA{} (5--95\,\%: 0.036--0.097~\AA,
largest 0.14~\AA). A few weakly determined hydrogens (for example Gly\,37 HA3 and
Leu\,18 HD13) move between restarts of the ML refinement, so the ML median X--H deviation varies
over this range while $R_1$ stays at 7.58\,\%; the table gives the last restart. Of the 34 backbone N--H bonds of residues without alternate conformers, three (IAM and MATTS) and two (ML) refine more
than $20^\circ$ out of the peptide plane, and four with SHELXL and \texttt{SWAT}.

With released restraints, the backbone bond lengths deviate from the Engh--Huber
values~\cite{engh1991} (the standard protein geometry targets) by 0.0096 (IAM),
0.0093 (MATTS) and 0.0094~\AA{} RMS (ML), from
0.0095~\AA{} at the start, with a C=O spread of 0.006~\AA{} for all three. The
median rigid-bond $|\Delta\mathrm{MSDA}|$ over bonded non-hydrogen pairs outside the solvent
(IAM / MATTS / ML, $10^{-4}$~\AA$^2$) is 14.1 / 11.4 /
12.1 with riding hydrogens, 15.3 / 12.4 /
12.8 with free hydrogens and 13.9 / 11.3 /
12.0 with released restraints.

\begin{table}[tb]
  \centering\small
  \caption[Crambin (1EJG): X--H distances by bond class]{Crambin 1EJG: median X--H distance of the free hydrogens minus the neutron
    value~\cite{chen2012} by bond class (m\AA; number of outliers beyond 0.25~\AA{} in parentheses).}
  \label{stab:crambin_xh}
  \begin{tabular}{lrrrr}
  \toprule
  bond class & $n$ & IAM & MATTS & ML \\
  \midrule
  C--H (CH) & 38 & $-108$ (3) & $-4$ (3) & $0$ (5) \\
  C--H (CH$_2$) & 46 & $-90$ (9) & $+43$ (5) & $+57$ (8) \\
  C--H (CH$_3$) & 48 & $-105$ (14) & $+14$ (9) & $+20$ (10) \\
  C--H (sp$^2$) & 4 & $-172$ (0) & $-31$ (0) & $-5$ (0) \\
  C--H (other) & 30 & $-112$ (6) & $+3$ (6) & $+31$ (3) \\
  N--H (amide, sp$^2$) & 12 & $-151$ (3) & $-28$ (1) & $-6$ (1) \\
  N--H (other) & 33 & $-141$ (3) & $-9$ (4) & $0$ (4) \\
  O--H (hydroxyl) & 5 & $-116$ (0) & $+65$ (1) & $+26$ (1) \\
  O--H (other) & 1 & $+82$ & $+119$ & $+66$ \\
  all, RMS without outliers & 217 & 134 & 105 & 95 \\
  \bottomrule
  \end{tabular}
\end{table}

\paragraph{Solvent model.} We use \texttt{SWAT} rather than a solvent mask because the mask
changes $R_1$ more than the scattering model does. In Olex2 1.5 (\texttt{olex2.refine}, riding
hydrogens), the solvent mask moves $R_1$ of 1EJG by up to two points, against a few tenths between
density models. The published IAM $R_1$ of Bergmann et al.~\cite{bergmann2026}
(6.01\,\%) is reproduced only with their deposited mask held fixed; recomputing the
mask from the same model gives 4.37\,\%, below their fragment-based HAR (fragHAR)
5.32\,\%. With the mask recomputed twice from the previous refinement, the IAM
$R_1$ of our model falls from 6.68 to 4.54\,\%. An aspherical refinement in which the mask is recomputed at every
macrocycle, compared with an IAM reference on one fixed mask, therefore overstates the aspherical
gain. The low $R_1$ of a recomputed mask (4.4--4.5\,\%, against 7.6--7.8\,\% with \texttt{SWAT}) is therefore likely an overfit of the mask
to the working reflections, and it is not comparable with the fragHAR value of Bergmann et al.

\paragraph{Fragment-based DFT.} We computed the density of the 63 fragments of our model (65 in the deposited model of Bergmann et al.), defined
as in fragHAR~\cite{bergmann2026} (one per residue and alternate conformer), with
$\omega$B97M-V/def2-TZVPD, and refined crambin with it in our engine with the protocol of the ML
refinement, as two-restart refinements of all three densities. With free hydrogens, $R_1$ is 7.59\,\% with fragment DFT, 7.57\,\% with ML and 7.67\,\%
with the IAM, and the X--H distances deviate from the neutron values by a median (RMS) of 18 (94),
14 (96) and $-108$ (135)\,m\AA. In the deposited Olex2 project of Bergmann et al.~\cite{bergmann2026},
with their model, restraints and solvent mask, replacing their fragHAR table with the ML table gives
$R_1 = 5.31$\,\%, against 5.32\,\% with their table. On one RTX 4070 Ti SUPER in double precision, the two-restart refinement with riding hydrogens in
our engine took 3280\,s with the fragment-DFT density and 266\,s with ML.

\subsection{Aldose reductase (1US0)}
\label{ssec:ar}

Aldose reductase tests whether the comparison of crambin carries over to a protein of more than
6000 atoms with extensive disorder. With MATTS and ML, $R_1$ and $wR_2$ are lower than with the IAM,
with ML the rigid-bond $|\Delta\mathrm{MSDA}|$ is lower as well, and most of the drop in $R_1$
remains when the coordinates and displacement parameters are held at their IAM values.

The data of 1US0 (0.66~\AA, 100~K, $P2_1$, 511\,264 unique reflections)~\cite{howard2004} were
refined from a SHELXL model generated from the deposited CIF file. It has 6254 atoms including hydrogens, alternate
conformations (948 atoms) as \texttt{PART} groups with refined occupancies, 548 waters without
hydrogens, two citrates, NADP$^+$ and the inhibitor IDD594; its riding hydrogens were moved to
neutron distances and the \texttt{SWAT} solvent model was used. The 25\,587 reflections flagged as free in the data (batch $-1$, 5\,\%) were held out. The other 485\,677 were refined in the
GPU engine, with the same protocol for IAM, MATTS and ML: the weights of the model, mixed precision,
one Gauss--Newton step for the disorder per macrocycle and eight macrocycles. $R_1$ is 9.38,
8.89 and 8.88\,\%, $wR_2$ 27.12, 26.23 and 26.19\,\% and the goodness of fit 1.11,
1.07 and 1.07 for IAM, MATTS and ML. The median rigid-bond $|\Delta\mathrm{MSDA}|$ falls from
23.2 (IAM) to 21.2$\times10^{-4}$\,\AA$^2$ (ML). On one H100 GPU, the ML refinement
runs in 4.6~min and the IAM refinement in the same engine in 2.8~min
per restart (single precision; the refinement takes two restarts; Table~\ref{stab:timings}). Releasing the restraints of the well-ordered atoms, as for 1EJG, leaves
these values unchanged. With all hydrogens riding at neutron distances, waters included, $R_1$ is
9.28 (IAM) and 8.76\,\% (ML).
$R_\mathrm{free}$ (5\,\%) varies by less than 0.1 points over \texttt{RIGU} esd scales of 0.2 to
3.2 (IAM 9.94--10.00, ML 9.42--9.48\,\%).

On one H100 GPU in single precision, 74~s of the 4.6~min of the ML refinement restart are spent
on the density and the scattering factors. Of the 881 atoms of the first disorder configuration without a
MATTS type (16\,\% of its atoms), 548 are water oxygens, which are spherical in the ML refinement as well; the inhibitor
is fully typed.

\subsection{Survey of PDB entries below 0.8~\AA}
\label{ssec:pdb}

The survey asks whether the gain of the ML density holds across every protein in the PDB with data
to 0.8~\AA{} or better, refined from the deposited models with one automatic protocol and no
per-entry choices. With ML, $R_1$, $R_\mathrm{free}$ and the rigid-bond $|\Delta\mathrm{MSDA}|$ are
lower in most entries (Table~\ref{stab:pdb}).

A search of the RCSB PDB on 2026-09-26 for X-ray structures at 0.8~\AA{} or better with at least one
protein entity gave 104 entries. Six were not processed: 2DSX, 1HJE and 1GCI have no
structure factors, the structure-factor file of 2IZQ could not be retrieved, and the automatic
preparation of 5YCE and 7AF2 fails. Each entry was prepared with \texttt{formfactory pdb}
and refined in the GPU engine with riding hydrogens and \texttt{SWAT}, without
extinction, which SHELXL does not combine with \texttt{SWAT}. In the preparation, every water oxygen
is made isotropic at the mean of its deposited diagonal displacement parameters, because anisotropic
waters carry no restraint and are poorly determined in an unattended refinement. In four entries
refined both ways (7TMI, 2YGI, 5OME and 1R6J), keeping the deposited anisotropic waters lowers $R_1$
by 0.5 to 1.9 points with both the IAM and ML, and changes the difference between the two by at most
0.12 points. The refinements ran in single
precision on one H100 GPU (94~GB). Each cell is predicted as one
system with a single total charge and spin multiplicity, also in 8ZST, whose gadolinium complexes
are open-shell but were predicted with multiplicity 1 (the model takes one value per cell), a caveat for the gadolinium density; predictions for separate fragments, each with its own charge and spin, were not
used.

The IAM and ML refinements of each entry are restarted from their previous models, with eight
macrocycles per restart. After every macrocycle, the principal
displacement values are kept between 0.002 and 1.5~\AA$^2$
($B_\mathrm{iso}=8\pi^2U_\mathrm{iso}\approx118$~\AA$^2$), which keeps an unattended refinement of
a deposited model from failing. $R_\mathrm{free}$ uses
the deposited flags where present (87 entries). The automatic protocol is not meant to
reproduce the deposited models, and in most entries it stops short of the strict convergence
criterion below.

Each refinement was run as a chain of restarts, each starting from the model refined in the previous one. After every restart, an atom lying more than 5~\AA{} from its position in the deposited model (measured to the nearest lattice image) was held at the deposited position. The hold uses the SHELX code for fixed coordinates, applies from the next restart on and lasts for the rest of the chain. A chain ended at the first restart from the fifth on that flagged no new atom, or earlier when $R_1$, the atomic positions and the displacement parameters no longer changed and no atom had been newly held; the longest chain has 12 restarts. In total, 129 atoms were held, all of them water oxygens, in 49 of the 196 refinements (65 atoms in the IAM refinements and 64 in the ML ones) and in 36 of the 98 entries. The comparison between IAM and ML does not depend on this rule: the median change of $R_1$ is $-1.41$\% for the 62 entries without a held atom (lower with ML in 49) and $-1.10$\% for the other 36 entries (lower with ML in 26).

With ML, $R_1$ is lower in 75 of the 98 entries (median
relative change $-1.3\,\%$), $R_\mathrm{free}$ in 75 of the
87 entries with free-set flags ($-1.3\,\%$) and the median rigid-bond
$|\Delta\mathrm{MSDA}|$ in 78 ($-4.3\,\%$). The median change in
$R_1$ from IAM to ML is stable to 0.1 points from the first to the fifth restart, while poorly
determined atoms (waters, partial occupancies) still move by a median of 52~m\AA{} RMS (interquartile range 13--112~m\AA{}) between the last two
restarts. Both refinements meet a strict convergence criterion
($|\Delta R_1|<0.02$ points, RMS heavy-atom shift below 3~m\AA{} and RMS $\Delta U_\mathrm{eq}$
below 0.003~\AA$^2$ between restarts, and no newly held atom) in 26 entries, where $R_1$ is lower with ML in 23 (median
$-1.7\,\%$). The displacement ceiling is still active in the final model of 35 entries, mostly on held water oxygens.

To measure the restart noise, the converged models of five entries (9TA6, 1YK4, 7TLS, 6TOV and
4G13, 211--1289 atoms) were perturbed by 0.02~\AA{} RMS in the coordinates, with three seeds and the
same perturbation for IAM and ML, and refined for one restart. The standard deviation over seeds is
at most 0.04 points in $R_1$ and 0.07 points in $R_\mathrm{free}$, while the paired change from IAM
to ML is $-0.13$ to $-0.38$ points in $R_1$ for all five entries and $-0.19$ to $-0.53$ points in
$R_\mathrm{free}$ for four of them (7TLS: $+0.06\pm0.07$).

The largest loss with ML is that of 9EWK ($+5.3\,\%$).
The largest gain in $R_1$ is that of 6UF7 ($-18.5\,\%$; next 4G13, $-5.6\,\%$), whose $R_\mathrm{free}$ is below $R_1$ for both models (6.19 against 6.41\,\% for the IAM and 5.15 against 5.22\,\% for ML).
Two entries of
Table~\ref{stab:pdb} also appear above with a different model. The deposited 1EJG entry carries no
solvent model, so its $R_1$ is far above that of the CIF-converted model in
Section~\ref{ssec:crambin}, and the survey values of 1US0, from the deposited model and the
automatic protocol, are higher than those of the refinement from the CIF-converted model in
Section~\ref{ssec:ar}.

{\footnotesize
\setlength{\tabcolsep}{3pt}
\begin{longtable}{lccccccc@{\hspace{14pt}}lccccccc}
  \caption[PDB entries below 0.8~\AA: IAM against ML]{Every processed protein entry below 0.8~\AA,
    sorted by resolution and listed in two columns: resolution $d_\mathrm{min}$ (\AA), $R_1$ and
    $R_\mathrm{free}$ (\%) and the median rigid-bond $|\Delta\mathrm{MSDA}|$
    ($10^{-4}$~\AA$^2$), IAM and ML, same automatic protocol. Equal printed values (7TLU, 1IUA, 6E6O and 9M22
    in $R_1$, 6ZM8, 4I8G and 5AL6 in $R_\mathrm{free}$) differ by less than 0.01 points, and the counts in the text
    use the unrounded values.}\label{stab:pdb}\\
  \toprule
  entry & $d_\mathrm{min}$ & \multicolumn{2}{c}{$R_1$} & \multicolumn{2}{c}{$R_\mathrm{free}$}
  & \multicolumn{2}{c}{$|\Delta\mathrm{MSDA}|$}
  & entry & $d_\mathrm{min}$ & \multicolumn{2}{c}{$R_1$} & \multicolumn{2}{c}{$R_\mathrm{free}$}
  & \multicolumn{2}{c}{$|\Delta\mathrm{MSDA}|$}\\
  \cmidrule(lr){3-4}\cmidrule(lr){5-6}\cmidrule(lr){7-8}\cmidrule(lr){11-12}\cmidrule(lr){13-14}\cmidrule(lr){15-16}
  & & IAM & ML & IAM & ML & IAM & ML & & & IAM & ML & IAM & ML & IAM & ML\\
  \midrule\endfirsthead
  \toprule
  entry & $d_\mathrm{min}$ & \multicolumn{2}{c}{$R_1$} & \multicolumn{2}{c}{$R_\mathrm{free}$}
  & \multicolumn{2}{c}{$|\Delta\mathrm{MSDA}|$}
  & entry & $d_\mathrm{min}$ & \multicolumn{2}{c}{$R_1$} & \multicolumn{2}{c}{$R_\mathrm{free}$}
  & \multicolumn{2}{c}{$|\Delta\mathrm{MSDA}|$}\\
  \cmidrule(lr){3-4}\cmidrule(lr){5-6}\cmidrule(lr){7-8}\cmidrule(lr){11-12}\cmidrule(lr){13-14}\cmidrule(lr){15-16}
  & & IAM & ML & IAM & ML & IAM & ML & & & IAM & ML & IAM & ML & IAM & ML\\
  \midrule\endhead
  \bottomrule\endfoot
  30OH & 0.434 & 7.85 & 7.48 & 8.59 & 8.18 & 13.4 & 12.7 & 3W5H & 0.78 & 13.39 & 13.18 & 15.35 & 14.98 & 24.5 & 24.4 \\
30OR & 0.434 & 7.82 & 7.44 & 8.52 & 8.09 & 14.2 & 12.1 & 5GV8 & 0.78 & 12.71 & 12.45 & 14.21 & 14.01 & 25.3 & 23.4 \\
3NIR & 0.48 & 13.22 & 12.91 & -- & -- & 23.0 & 21.2 & 6JGJ & 0.78 & 11.68 & 11.46 & 13.40 & 13.04 & 22.8 & 22.2 \\
5D8V & 0.48 & 8.38 & 8.18 & 8.86 & 8.68 & 13.9 & 13.9 & 6MW0 & 0.78 & 13.22 & 12.98 & -- & -- & 19.7 & 16.6 \\
1EJG & 0.54 & 16.61 & 16.47 & -- & -- & 17.7 & 15.6 & 6ZM8 & 0.78 & 12.15 & 12.07 & 13.31 & 13.31 & 26.9 & 26.7 \\
9TA4 & 0.545 & 7.88 & 7.59 & 9.30 & 9.33 & 17.2 & 14.9 & 7A5M & 0.78 & 13.00 & 12.99 & 16.06 & 15.95 & 26.5 & 26.9 \\
9TA6 & 0.567 & 7.94 & 7.68 & 9.12 & 8.82 & 18.4 & 16.4 & 9Y2E & 0.78 & 12.45 & 12.27 & 13.95 & 13.80 & 26.5 & 25.8 \\
5NW3 & 0.59 & 10.42 & 10.20 & 12.10 & 12.05 & 15.7 & 13.4 & 2PVE & 0.79 & 12.41 & 12.20 & 13.87 & 13.55 & 29.1 & 27.9 \\
1UCS & 0.62 & 17.01 & 16.44 & -- & -- & 62.2 & 61.1 & 4UA6 & 0.79 & 11.16 & 10.85 & 12.41 & 12.06 & 20.0 & 19.9 \\
3X2M & 0.64 & 12.17 & 12.18 & 13.09 & 13.07 & 17.9 & 16.2 & 5MN1 & 0.79 & 13.33 & 13.16 & 14.92 & 14.70 & 22.2 & 23.3 \\
4HP2 & 0.64 & 7.40 & 7.22 & -- & -- & 22.1 & 22.8 & 5TDA & 0.79 & 11.11 & 11.01 & 12.72 & 12.12 & 23.2 & 25.0 \\
6ANM & 0.64 & 9.02 & 8.89 & 9.98 & 9.20 & 15.6 & 19.1 & 7R2H & 0.79 & 12.62 & 12.51 & 14.32 & 13.87 & 25.3 & 24.8 \\
2VB1 & 0.65 & 9.57 & 9.24 & -- & -- & 19.4 & 17.5 & 7TLU & 0.79 & 10.95 & 10.95 & 13.02 & 12.93 & 22.8 & 22.5 \\
1US0 & 0.66 & 9.94 & 9.41 & 10.77 & 10.21 & 19.3 & 17.6 & 6KL0 & 0.798 & 8.52 & 8.27 & 10.32 & 10.13 & 21.3 & 21.0 \\
7VOS & 0.66 & 7.08 & 6.94 & 8.03 & 7.97 & 15.5 & 14.8 & 5MNK & 0.799 & 14.31 & 14.13 & 16.23 & 15.79 & 24.9 & 23.3 \\
1YK4 & 0.69 & 10.03 & 9.88 & 10.48 & 10.35 & 19.7 & 18.6 & 1IUA & 0.8 & 10.41 & 10.41 & 11.83 & 11.59 & 23.0 & 22.5 \\
3A38 & 0.7 & 8.12 & 8.15 & 8.96 & 8.86 & 17.0 & 17.7 & 1PQ7 & 0.8 & 12.03 & 11.80 & 13.30 & 13.17 & 21.5 & 22.5 \\
6E6O & 0.7 & 15.21 & 15.21 & 17.35 & 17.11 & 28.9 & 30.0 & 1W0N & 0.8 & 13.27 & 13.16 & -- & -- & 28.6 & 27.0 \\
9EWK & 0.7 & 10.88 & 9.38 & -- & -- & 13.3 & 13.6 & 2IXT & 0.8 & 14.06 & 14.07 & 16.12 & 16.05 & 22.1 & 22.7 \\
4ZM7 & 0.701 & 12.17 & 11.78 & 13.76 & 13.39 & 18.3 & 17.2 & 2QXW & 0.8 & 10.88 & 10.60 & 11.65 & 11.40 & 22.7 & 21.3 \\
3A39 & 0.72 & 7.46 & 7.38 & 8.21 & 8.17 & 20.5 & 17.5 & 2YGI & 0.8 & 7.52 & 7.49 & 8.59 & 8.62 & 15.7 & 16.1 \\
6S2M & 0.72 & 12.07 & 12.01 & 14.06 & 13.65 & 30.8 & 31.0 & 2YGJ & 0.8 & 8.79 & 8.70 & 10.22 & 9.97 & 15.8 & 16.9 \\
1R6J & 0.73 & 8.54 & 8.45 & 9.52 & 9.21 & 20.7 & 18.8 & 3D43 & 0.8 & 14.56 & 14.53 & 16.35 & 16.31 & 22.1 & 22.2 \\
7TLS & 0.73 & 12.57 & 12.36 & 13.34 & 13.42 & 47.0 & 43.0 & 3MFJ & 0.8 & 13.66 & 13.51 & 13.81 & 13.96 & 25.1 & 23.9 \\
4REK & 0.74 & 11.42 & 11.48 & 13.22 & 13.23 & 25.8 & 25.3 & 3MI4 & 0.8 & 13.49 & 13.57 & 14.01 & 14.13 & 24.9 & 25.3 \\
5OME & 0.747 & 10.27 & 9.96 & 11.85 & 11.39 & 20.0 & 18.8 & 3UI4 & 0.8 & 10.43 & 10.02 & 11.51 & 10.81 & 19.3 & 19.4 \\
2B97 & 0.75 & 13.01 & 12.82 & 14.48 & 14.30 & 24.2 & 22.7 & 4G13 & 0.8 & 7.32 & 6.94 & 7.94 & 7.59 & 30.4 & 29.4 \\
2OV0 & 0.75 & 13.29 & 12.85 & 15.25 & 14.63 & 20.9 & 21.5 & 4I8G & 0.8 & 14.04 & 13.95 & 15.44 & 15.44 & 22.5 & 21.4 \\
2WFI & 0.75 & 11.96 & 11.78 & 13.05 & 13.09 & 25.0 & 23.5 & 4LB3 & 0.8 & 11.00 & 10.86 & 12.50 & 12.26 & 23.0 & 22.1 \\
2WFJ & 0.75 & 11.76 & 11.53 & 13.18 & 12.87 & 28.5 & 27.6 & 4LB4 & 0.8 & 11.49 & 11.27 & 12.84 & 12.69 & 23.5 & 23.4 \\
3AL1 & 0.75 & 12.25 & 11.69 & -- & -- & 24.8 & 23.5 & 4LBR & 0.8 & 11.43 & 11.16 & 13.20 & 12.96 & 25.0 & 23.5 \\
4I8H & 0.75 & 13.24 & 13.37 & 14.57 & 14.50 & 22.4 & 20.5 & 5AL6 & 0.8 & 11.63 & 11.45 & 12.09 & 12.09 & 18.9 & 18.3 \\
8C5N & 0.75 & 14.71 & 14.55 & 15.99 & 15.77 & 24.3 & 23.4 & 5GV7 & 0.8 & 13.29 & 13.06 & 14.76 & 14.64 & 25.8 & 25.2 \\
8DTS & 0.75 & 16.37 & 15.88 & 20.27 & 20.21 & 16.8 & 18.0 & 5NFM & 0.8 & 10.75 & 10.47 & 11.78 & 11.40 & 19.2 & 17.4 \\
3X34 & 0.76 & 12.20 & 12.06 & 14.41 & 13.99 & 26.1 & 25.2 & 5WQQ & 0.8 & 8.61 & 8.49 & 9.77 & 9.82 & 18.7 & 18.0 \\
4LBS & 0.76 & 11.65 & 11.42 & 12.80 & 12.57 & 22.4 & 21.4 & 5WQR & 0.8 & 8.71 & 8.60 & 9.77 & 9.70 & 18.5 & 18.1 \\
6ANN & 0.76 & 14.02 & 13.87 & 15.47 & 15.10 & 15.5 & 18.3 & 6UF7 & 0.8 & 6.41 & 5.30 & 6.19 & 5.30 & 15.1 & 8.6 \\
7FEZ & 0.76 & 11.28 & 11.11 & 12.74 & 12.66 & 24.7 & 22.2 & 6UF8 & 0.8 & 15.63 & 15.19 & 18.63 & 18.75 & 25.4 & 28.0 \\
8GL4 & 0.76 & 11.40 & 11.41 & 11.59 & 12.52 & 22.3 & 24.4 & 7TME & 0.8 & 11.40 & 11.30 & 13.27 & 12.62 & 25.0 & 22.0 \\
6TOV & 0.767 & 9.18 & 9.00 & 10.89 & 10.68 & 18.9 & 19.0 & 7TMH & 0.8 & 11.23 & 11.10 & 13.00 & 12.40 & 18.3 & 18.5 \\
6L27 & 0.77 & 10.64 & 10.37 & 11.61 & 11.22 & 21.3 & 20.7 & 7TMI & 0.8 & 10.47 & 11.23 & 11.36 & 11.98 & 20.6 & 17.5 \\
6MW1 & 0.77 & 7.67 & 7.29 & -- & -- & 16.9 & 15.2 & 8W8U & 0.8 & 10.70 & 10.52 & 11.85 & 11.62 & 20.6 & 19.5 \\
6MW2 & 0.77 & 6.81 & 6.40 & -- & -- & 19.3 & 17.8 & 8ZST & 0.8 & 12.64 & 12.36 & 14.65 & 14.05 & 26.2 & 26.9 \\
6UFA & 0.77 & 13.97 & 13.81 & 15.82 & 15.61 & 20.4 & 17.3 & 9BZV & 0.8 & 9.26 & 8.91 & 10.60 & 10.10 & 19.9 & 20.1 \\
7KR0 & 0.77 & 12.08 & 11.80 & 13.47 & 12.94 & 20.4 & 18.3 & 9CY0 & 0.8 & 14.50 & 14.39 & 19.25 & 18.98 & 39.6 & 40.2 \\
32OA & 0.775 & 11.29 & 11.05 & 12.99 & 12.67 & 20.4 & 18.8 & 9EH3 & 0.8 & 11.12 & 10.81 & 13.26 & 12.86 & 20.2 & 20.1 \\
5KWM & 0.777 & 13.63 & 13.47 & 14.95 & 14.88 & 21.6 & 20.9 & 9M1X & 0.8 & 12.72 & 12.55 & 14.72 & 14.43 & 21.2 & 20.3 \\
1X6Z & 0.78 & 14.95 & 14.94 & 16.66 & 16.56 & 26.6 & 26.0 & 9M22 & 0.8 & 12.45 & 12.45 & 13.72 & 13.66 & 24.2 & 23.8 \\
3BCJ & 0.78 & 11.55 & 11.28 & 13.05 & 12.74 & 20.5 & 19.0 & 9MNV & 0.8 & 10.43 & 10.10 & 11.44 & 11.01 & 20.2 & 20.5 \\ 
\end{longtable}}
\FloatBarrier
\section{Electron diffraction}
\label{ssec:ed}

\begin{figure}[tbp]
  \centering
  \includegraphics[width=\textwidth]{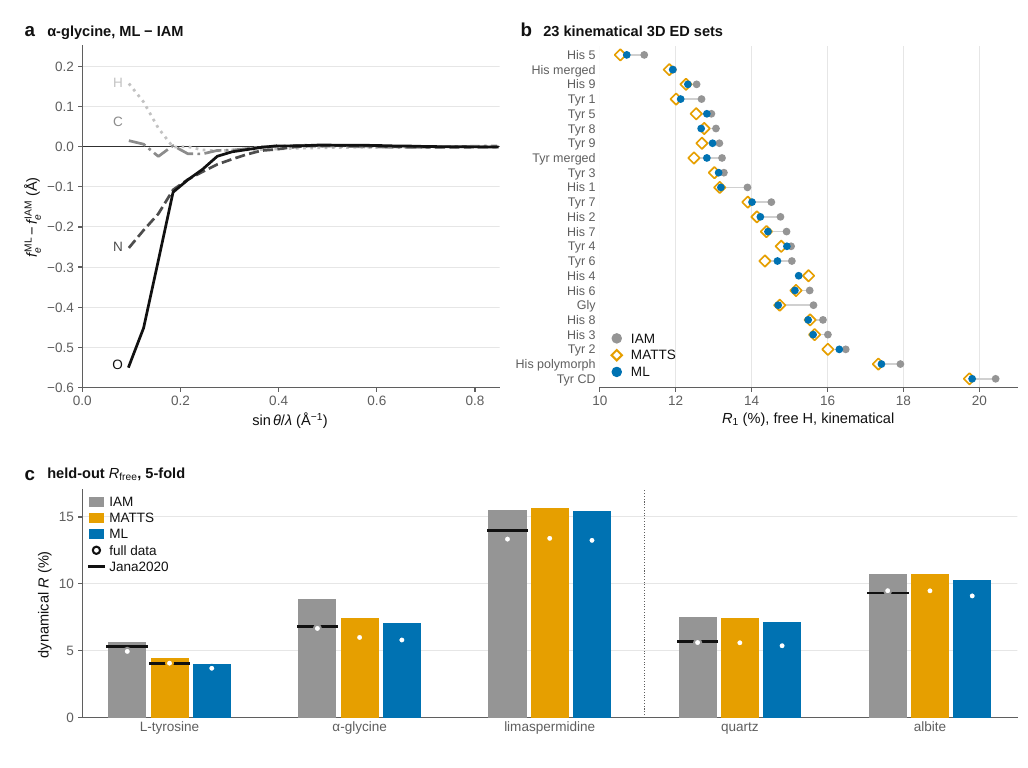}
  \caption[Electron diffraction: summary]{Electron diffraction of small molecules and minerals. (a) ML $-$ IAM electron scattering
    factors of $\alpha$-glycine; the net charges of N (ammonium) and O (carboxylate) depart from
    neutral below $\sin\theta/\lambda\approx0.3$~\AA$^{-1}$. (b) Free-hydrogen $R_1$ of the
    kinematical refinements of the 23 3D ED data sets of L-tyrosine, L-histidine and
    $\alpha$-glycine with the IAM, MATTS and ML scattering factors, sorted by IAM $R_1$ (Tyr CD: the
    L-tyrosine charge-density crystal of Section~\ref{ssec:kintyrcd}); ML is below the IAM in every
    set, MATTS in all but one (a histidine data set, 0.03 points above IAM). (c) Held-out $R_\mathrm{free}$ (pooled 5-fold, dynamical) of IAM, MATTS and ML
    for the five dynamical sets; circles, full-data $R(\mathrm{obs})$; ticks, deposited Jana2020
    values; right of the divider, quartz and albite, where the databank types no atom and MATTS is a
    spherical control.}
  \label{sfig:dynsummary}
\end{figure}

This section asks whether the ML density improves the refinement of three-dimensional electron
diffraction (3D ED) data as it does for X-rays, first in kinematical refinements, which treat the data
as X-ray data, and then in dynamical refinements, which compute the multiple scattering of the
electrons. Figure~\ref{sfig:dynsummary} summarizes both.

\subsection{Kinematical refinement: $\alpha$-glycine}
\label{ssec:ed-gly}

$\alpha$-Glycine, a zwitterion with a charged ammonium and a charged carboxylate group, tests whether
the net atomic charges of the ML density improve a kinematical refinement; with ML, $R_1$ is lower
than with the IAM for every hydrogen treatment, and the gain lies at low angle.
The data are the continuous-rotation 3D ED data of $\alpha$-glycine of Klar et al.~\cite{klar2023}
(200~keV, $\lambda=0.02508$~\AA, 100~K, $P2_1/n$, $a=5.0893$, $b=11.8124$, $c=5.4668$~\AA,
$\beta=112.006^\circ$): the merged kinematical intensities exported by the data-reduction program PETS2 for the deposited
kinematical refinement (668 unique reflections to 0.53~\AA), converted to SHELX \texttt{HKLF~4}. Results are given at the cut
of the deposit, $\sin\theta/\lambda\leq0.85$~\AA$^{-1}$ (619 reflections, 528 with $I\geq2\sigma$),
and for all reflections. The deposited kinematical refinement (free hydrogens with distance
restraints) has $R(\mathrm{obs})=13.6\,\%$, and the dynamical refinement of the same crystal
6.8\,\%. The model is the deposited model refined kinematically in Jana2020, with anisotropic non-hydrogen atoms and
hydrogens riding (\texttt{AFIX 23} and \texttt{137}, $U_\mathrm{iso}$ 1.2 and 1.5 $U_\mathrm{eq}$) or
free (positions refined, $U_\mathrm{iso}$ tied, no distance restraints), refined in Olex2 with
\texttt{WGHT 0.1} fixed for every scattering model, so that only the scattering model differs, and
without anomalous dispersion, which does not apply to electrons. Extinction, which the deposit uses as a
proxy for dynamical damping, is reported separately below, because it absorbs part of the
aspherical gain. The IAM uses Peng's electron
scattering factors~\cite{peng1999}; the ML table is rebuilt at the refined geometry in each
macrocycle (3--4 macrocycles to a maximum shift below 1~m\AA). Table~\ref{stab:edgly} gives $R_1$
for four hydrogen treatments, and Table~\ref{stab:edglyshells} gives it by resolution shell, where
the gain is concentrated at low angle.

\begin{table}[tb]
\centering\small
\caption[Kinematical $\alpha$-glycine: $R_1$]{Kinematical refinement of $\alpha$-glycine in Olex2: $R_1$ (\%, $I\geq2\sigma$) with the IAM
  and ML, at the cut of the deposit ($\sin\theta/\lambda\leq0.85$~\AA$^{-1}$) and for all
  reflections, with riding hydrogens at three sets of X--H distances and with free hydrogens.
  The neutron distances are those that \texttt{UpdateAfix} sets in Olex2, which include its low-temperature
  increment of 0.02~\AA{} for 20~K (Section~\ref{ssec:setA}); the data were measured at 100~K.}
\label{stab:edgly}
\begin{tabular}{lcccc}
\toprule
& \multicolumn{2}{c}{deposit cut} & \multicolumn{2}{c}{all data}\\
\cmidrule(lr){2-3}\cmidrule(lr){4-5}
hydrogens & IAM & ML & IAM & ML\\
\midrule
riding, each at its usual distances (IAM X-ray, ML neutron X--H) & 16.33 & 14.69 & 16.59 & 14.86\\
riding, both at X-ray X--H (0.99/0.91~\AA) & 16.33 & 15.29 & 16.59 & 15.50\\
riding, both at neutron X--H (1.111/1.056~\AA) & 15.52 & 14.69 & 15.73 & 14.86\\
free & 15.63 & 14.71 & 15.83 & 14.81\\
\bottomrule
\end{tabular}
\end{table}

\begin{table}[tb]
\centering\small
\caption[Kinematical $\alpha$-glycine: $R_1$ by resolution shell]{Kinematical refinement of $\alpha$-glycine by resolution shell: $R_1$ (\%) over all
  reflections of each shell, deposit cut, with $n$ the number of reflections in the shell.}
\label{stab:edglyshells}
\begin{tabular}{lrcccc}
\toprule
$\sin\theta/\lambda$ (\AA$^{-1}$) & $n$ & IAM riding & ML riding & IAM free & ML free\\
\midrule
0.00--0.30 & 33 & 20.1 & 15.6 & 19.2 & 15.4\\
0.30--0.40 & 48 & 13.6 & 12.1 & 12.2 & 11.5\\
0.40--0.50 & 76 & 12.8 & 12.3 & 13.0 & 12.7\\
0.50--0.60 & 128 & 15.5 & 14.1 & 14.7 & 14.2\\
0.60--0.70 & 162 & 21.1 & 20.3 & 20.8 & 20.8\\
0.70--0.85 & 172 & 25.7 & 25.0 & 25.2 & 24.9\\
\bottomrule
\end{tabular}
\end{table}

With MATTS (DiSCaMB pseudoatoms with the Mott--Bethe conversion), $R_1$ is 15.35\
(riding, X-ray X--H), 14.69 (riding, neutron X--H) and 14.74\,\%
(free H), within 0.06 points of ML. With isotropic extinction, $R_1$ is 15.44 / 14.77 / 14.86 (IAM),
14.82 / 14.15 / 14.21 (ML) and 14.97 /
14.32 / 14.22\,\% (MATTS) for the same three hydrogen treatments.

In ED, the riding-hydrogen distances affect $R_1$ more than in X-ray diffraction: moving only the
riding IAM hydrogens to neutron distances lowers $R_1$ by 0.7--1.0 points. Free hydrogens, in
contrast, are located only to 0.05--0.1~\AA{} by these data with either model. The X--H distances
deviate from the neutron structure at 288~K by 52~m\AA{} RMS with the IAM and
66~m\AA{} with ML (Table~\ref{stab:edglyxh}). In the X-ray refinement of the same molecule in Set A, the ML hydrogens lie within
10~m\AA{} of the neutron values, so this limit is set by the ED data.

\begin{table}[tb]
\centering\small
\caption[Kinematical $\alpha$-glycine: X--H distances]{Kinematical refinement of $\alpha$-glycine with free hydrogens: X--H distances (\AA) with
  the IAM and ML against the neutron structure at 288~K.}
\label{stab:edglyxh}
\begin{tabular}{lccccc}
\toprule
 & N--H & N--H & N--H & C--H & C--H\\
\midrule
neutron (288~K) & 1.033 & 1.040 & 1.054 & 1.086 & 1.091\\
IAM & 0.977 & 1.016 & 1.051 & 0.999 & 1.137\\
ML & 0.949 & 1.012 & 1.067 & 0.969 & 1.105\\
\bottomrule
\end{tabular}
\end{table}

\subsection{Kinematical refinement: L-tyrosine, L-histidine and ciprofloxacin}
\label{ssec:kintyr}

These data sets were deposited with charges fitted to the data, so they test whether an aspherical
density without fitted parameters matches spherical atoms with fitted charges. With ML, $R_1$ is
lower than with the IAM in all of them, and on held-out reflections ML matches or improves on the
fitted charges.
The 21 L-tyrosine and L-histidine data sets of Mahmoudi et al.~\cite{mahmoudi2025} (200~keV, 163~K,
0.75~\AA; two merged sets of ten crystals with 2190 and 1786 reflections, and 19 single crystals with
1600--2100 reflections: nine of tyrosine, nine of histidine and one of the $P2_1$ histidine
polymorph; with ciprofloxacin below, 22 data sets in all) were refined from the deposited iSFAC (ionic scattering factor) models, in Olex2 with the deposited weights. In these models each site
carries one neutral and one charged spherical scatterer with a refined charge fraction, and
hydrogens are H$^+$ fractions. To compare scattering models without fitted charge parameters
against spherical atoms with fitted charges, the models were neutralized for the IAM, MATTS and ML
legs (charged
copies, constraints and charge variables removed; hydrogen positions and $U_\mathrm{iso}$ free as
deposited; \texttt{RIGU}, \texttt{SIMU}, \texttt{OMIT} and weights unchanged), and riding groups
were assigned from the connectivity. As a control, the iSFAC models were re-refined as deposited
(median 0.2 points from the deposited $R_1$, at most 0.8); the re-refinements of two histidine sets
(ds2 and ds4) do not converge, and these are left out of the fitted-charge column of
Table~\ref{stab:edkin}.

\begin{table}[tb]
\centering\small
\caption[Kinematical L-tyrosine and L-histidine: mean $R_1$]{Kinematical refinement of the 21 L-tyrosine and L-histidine data sets in Olex2: mean $R_1$
  (\%, $I\geq2\sigma$) with the IAM, MATTS, ML and the deposited fitted charges (iSFAC, mean over the
  sets with a converged re-refinement), over all reflections and in the lowest shell.}
\label{stab:edkin}
\begin{tabular}{lcccc}
\toprule
& IAM & MATTS & ML & fitted charges\\
\midrule
riding, own practice & 15.63 & 14.41 & 14.54 & --\\
free H & 14.26 & 13.77 & 13.87 & 13.10\\
lowest shell ($\sin\theta/\lambda<0.3$~\AA$^{-1}$), free H & 16.6 & 15.4 & 15.8 & 12.8\\
\bottomrule
\end{tabular}
\end{table}

With ML, $R_1$ is below the IAM in all 21 sets (riding $-7.2$, free H $-2.8\,\%$).
MATTS is 0.12 points below ML on average (ML lower in
2 of 21 sets with riding and 5 with free
hydrogens), with the difference confined to the lowest shell; MATTS leaves the four imidazole atoms
of histidine untyped. With free hydrogens, the fitted charges give an $R_1$ 5.0\,\%
below ML on average, lower in 18/19 sets with a converged re-refinement. The
deposited fitted charges of merged L-tyrosine are larger than the ML Hirshfeld charges (0.28~e RMS, all hydrogens $+0.2$ to $+0.4$~e, all carbons
negative).

Ciprofloxacin hydrochloride from the same study (Cambridge Crystallographic Data Centre deposition CCDC 2365108, 163~K, 4366 reflections), refined
with the same protocol, gives $R_1$ with free hydrogens of 22.45 (IAM), 21.59 (ML)
and 21.54\,\% (MATTS), and 21.08\,\% with the fitted charges (deposited 21.42\,\%). The
ML Hirshfeld charges of the isolated ion pair reproduce the DFT Hirshfeld charges of the original
study (six levels of theory; Pearson 0.95--0.98, RMS 0.026--0.045~e). Against the charges fitted to
the diffraction data, the ML charges in the crystal correlate with Pearson
0.73, those of the isolated ion pair with 0.68, DFT Hirshfeld charges with
0.60--0.64, and the 66 DFT charge schemes of the original study with 0.11--0.90 (highest for
L\"owdin and natural populations); the fitted charges are about twice the Hirshfeld ones in
magnitude.

In ten-fold cross-validation of the merged sets and of ciprofloxacin, $R_\mathrm{free}$ with ML is at or below that with the fitted charges, so the roughly 25 charge parameters do not generalize better than the ML density.

\paragraph{Charges fitted to the ML structure factors.} The iSFAC occupancy model was also fitted,
by linear least squares, to the ML structure factors of the converged free-hydrogen refinement
instead of the measured intensities. These model-fitted charges show what the predicted density
alone implies for the charge distribution. Against the data-fitted charges, they correlate with
Pearson $r$ of 0.93--0.96 for the two merged sets
and ciprofloxacin, 0.89--0.97 for the nine tyrosine
single crystals and 0.81--0.96 for the nine histidine
single crystals, with RMS differences of 0.11--0.25~e over these 21 sets (the two merged sets, the 18 single crystals without the polymorph, and ciprofloxacin). The data-fitted charges correlate with the
ML Hirshfeld charges of the same structure with $r$ of
0.46--0.80 (RMS~0.20--0.33~e).
The charge of a given site varies from crystal to crystal by
0.05--0.08~e for the data-fitted charges and
0.018~e for the model-fitted ones.

\subsection{Kinematical refinement: L-tyrosine charge-density set}
\label{ssec:kintyrcd}

This crystal shows how an extinction correction interacts with the aspherical gain in a kinematical
refinement: with extinction refined, the IAM gives the lowest $R_1$, because extinction and the
charge term act on the same reflections.
The single L-tyrosine crystal of Kumar et al.~\cite{kumar2025tyrosine} (95~K, 3999 kinematical
reflections to 0.59~\AA) has deposited refinements with $R(\mathrm{obs})$ of 15.2\,\% (kinematical
IAM with extinction and restrained hydrogens), 5.3\,\% (dynamical IAM) and 4.1\,\% (dynamical
multipole). Table~\ref{stab:edtyrcd} gives the kinematical $R_1$ with and without \texttt{EXTI}.
Extinction and the charge term of the aspherical scattering factors both act on the strong
low-angle reflections: below $\sin\theta/\lambda=0.3$~\AA$^{-1}$ (free hydrogens), $R_1$ is
26.1 (IAM) and 24.6\,\% (ML) without \texttt{EXTI} and
12.5 and 13.9\,\% with it. The dynamical refinement
below needs no extinction term and recovers the aspherical gain.

\begin{table}[tb]
\centering\small
\caption[Kinematical L-tyrosine charge-density set: $R_1$]{Kinematical refinement of the L-tyrosine charge-density crystal: $R_1$ (\%, 2901 reflections
  with $I\geq2\sigma$) with the IAM, MATTS and ML, without and with isotropic extinction
  (\texttt{EXTI}).}
\label{stab:edtyrcd}
\begin{tabular}{lcccccc}
\toprule
& \multicolumn{3}{c}{without \texttt{EXTI}} & \multicolumn{3}{c}{with \texttt{EXTI}}\\
\cmidrule(lr){2-4}\cmidrule(lr){5-7}
hydrogens & IAM & MATTS & ML & IAM & MATTS & ML\\
\midrule
riding, X-ray X--H & 21.82 & 20.58 & 20.65 & 17.69 & 17.69 & 17.63\\
riding, neutron X--H & 21.12 & 20.14 & 20.33 & 17.29 & 17.52 & 17.55\\
free & 20.43 & 19.74 & 19.83 & 16.80 & 17.02 & 17.05\\
\bottomrule
\end{tabular}
\end{table}

\subsection{Dynamical refinement}
\label{ssec:dyn}

Dynamical refinement removes the multiple-scattering floor of the kinematical $R$ values, so the
differences between scattering models can be judged on held-out reflections. With ML, the
full-data $R(\mathrm{obs})$ is lowest for every crystal, and the held-out $R_\mathrm{free}$ for all
but one.
The five data sets of the main text (L-tyrosine~\cite{kumar2025tyrosine}; $\alpha$-glycine,
limaspermidine, quartz and albite~\cite{klar2023}) were refined with the engine of
Section~\ref{sec:dynrefinement} and judged by 5-fold cross-validation
(Table~\ref{stab:dyn}). For all sets but L-tyrosine, only the zones used in the deposited Jana2020 refinement enter the fit and the scores, with, for $\alpha$-glycine, its cut
($\sin\theta/\lambda\le0.85$~\AA$^{-1}$). Quartz and albite lie
outside the MATTS databank (neither Si nor the Na, Al and Si sites of the feldspar are typed), so
MATTS is a spherical control there.

\paragraph{Settings per data set.}
The ML table is computed once from the starting model.
The reflection selection uses $R_{S_g}^\mathrm{max}$ and $D_{S_g}^\mathrm{min}$ (\AA$^{-1}$) of 0.66 and 0 for L-tyrosine, 0.70 and 0.0015 for $\alpha$-glycine, 0.75 and 0.0015
for albite, 0.60 and 0.002 for limaspermidine and 0.85 and 0.0014 for quartz, with $|S_g|<0.01$~\AA$^{-1}$ in the structure matrix,
$|g|<g_\mathrm{max}$ with $g_\mathrm{max}=1.9$~\AA$^{-1}$ (1.25 for limaspermidine, 2.0 for quartz) and 90 integration steps per degree (60 for $\alpha$-glycine);
L-tyrosine uses the defaults of \texttt{formfactory} and the other sets the values of the deposited Jana2020 refinements.
Every refinement, on all data or on one cross-validation fold, starts from the deposited model and
thickness, so the start is the same for IAM, MATTS and ML and does not depend on the held-out
reflections. The settings per data set are:
\begin{itemize}
\item L-tyrosine: ribbon profile with flatness 0.3 and 8 integration points, as in the deposit; thickness, tilt law (starting at the deposited $C=0.473$) and mosaic spread
  refined for each model and fold. The hydrogen positions and anisotropic displacement parameters
  are refined without restraints, starting from the deposited model. With ML, all 11 anisotropic hydrogen ADPs
  are positive definite (smallest eigenvalue $+2\times10^{-4}$~\AA$^2$, for H2); with the IAM and MATTS, H2 is not
  positive definite ($-5\times10^{-3}$ and $-8\times10^{-4}$~\AA$^2$).
\item Quartz: one thickness per frame (no profile), as in the deposit; thickness, tilt law and mosaic
  spread refined for each model and fold.
\item Limaspermidine (two crystals) and albite (three crystals), refined with the geometry of each
  crystal and a shared cell: one thickness per crystal fixed at the deposited value, $C=1$ and no
  mosaic spread, as in the deposits. Refining these parameters lowers $R_\mathrm{free}$ for every
  table, with ML still lowest (limaspermidine 13.59 / 13.39 / 13.25\,\%, albite 10.42 / 10.41 /
  9.71\,\% for IAM / MATTS / ML), but gives parameters we do not consider physical: tilt
  parameters of either sign for limaspermidine ($C=-0.46$ to $+0.33$; a negative $C$ is a thickness that falls with tilt) with a
  fold-to-fold range of up to 140~\AA{} in thickness, and tilt parameters from $-1.2$ to $4.2$
  for albite. We therefore report the fixed protocol.
\item $\alpha$-Glycine: the protocol of the Jana2020 deposit for every table. The target is its 60
  zones (the virtual frames of that refinement), with the geometry (zone axes, frame orientations and cell) and the intensities of that
  refinement, because the deposited PETS export differs from the one refined there (9242 against
  8532 frame reflections). Thickness fixed at the deposited value with $C=1$, no mosaic spread, the
  weights of the deposit ($u=0.01$), and the X--H distances restrained as in the deposit (C--H
  1.092 and N--H 1.030~\AA, esd 0.0005~\AA), because with free hydrogens every aspherical table
  shortens them (Section~\ref{ssec:ed-gly}).
\end{itemize}

\paragraph{Results.} With ML, $R$ is below IAM and MATTS for every crystal in full-data $R(\mathrm{obs})$, and in held-out
pooled $R_\mathrm{free}$ for all but limaspermidine, a neutral molecule, where ML and IAM agree within the
scatter between folds. A paired $t$-test of the held-out $R_\mathrm{free}$ of ML against IAM over the five folds gives
$p=0.0004$ for L-tyrosine, $0.007$ for $\alpha$-glycine, $0.006$ for albite, $0.25$ for quartz,
where one fold is worse with ML, and $0.96$ for limaspermidine.
Our full-data IAM $R(\mathrm{obs})$ differs from that of the deposited
Jana2020 IAM refinement by at most 0.34 points for four sets and is 0.63 points lower for limaspermidine (tyrosine 4.96 against 5.30,
glycine 6.67 against 6.80, limaspermidine 13.35 against
13.98, quartz 5.62 against 5.71, albite
9.37 against 9.31\,\%). On tyrosine, the full-data
$R(\mathrm{obs})$ falls from our IAM to ML by as much as from the deposited IAM to the deposited
multipole model (4.96 to 3.71\,\% against 5.30 to
4.08\,\%), without any parameter fitted to these data. With the
X--H restraints released, both aspherical tables (ML and MATTS) shorten the X--H bonds of $\alpha$-glycine by 31--39~m\AA{} on average relative to the neutron
structure, while $R(\mathrm{obs})$ still favors these tables, so the glycine X--H distances are
restrained in the dynamical refinements. In L-tyrosine, refined without X--H restraints, the
aspherical tables shorten the bonds by a similar amount but from IAM distances that are too long:
against standard neutron values~\cite{allen2010}, the mean (RMS) X--H deviation is
57 (60) with IAM, 11 (29) with MATTS and
12 (20)~m\AA{} with ML.

The gain on tyrosine at a fixed geometry comes from the low-angle reflections. At the IAM geometry, $R$ falls with ML by
1.1 points below $\sin\theta/\lambda=0.3$~\AA$^{-1}$ and by 0.04 points above 0.5~\AA$^{-1}$, and a hybrid table with spherical values below 0.3~\AA$^{-1}$
loses the whole gain. When each model is refined to its own geometry, $R(\mathrm{obs})$ falls from
4.09 to 1.99\,\% below 0.3~\AA$^{-1}$ and from 5.21 to 4.19\,\% above, so the gain at high angle arises from the
positions and displacement parameters that refine with the ML table. Removing the low-angle reflections from the target while keeping all beams
leaves the high-angle shell unchanged, and ML still predicts the low-angle shell better (5.23
against 6.63\,\%), so the gain survives without the coupling of the low-angle reflections to the
other beams.

\begin{table}[tb]
  \centering\small
  \caption[Dynamical refinement: $R(\mathrm{obs})$ and $R_\mathrm{free}$]{Dynamical refinement: full-data $R(\mathrm{obs})$ and pooled 5-fold held-out
    $R_\mathrm{free}$ (\%), with the deposited Jana2020 refinement of the same crystal (IAM; for
    L-tyrosine also the multipole model). Limaspermidine and albite are multi-crystal deposits.}
  \label{stab:dyn}
  \begin{tabular}{llccc}
  \toprule
  & & $R(\mathrm{obs})$ & $R_\mathrm{free}$ & $R(\mathrm{obs})$\\
  set & table & full data & pooled 5-fold & Jana2020 deposit\\
  \midrule
  L-tyrosine & IAM & 4.96 & 5.66 & 5.30\\
   & MATTS & 3.99 & 4.43 & 4.08 (multipole)\\
   & ML & 3.71 & 4.02 & --\\
  $\alpha$-glycine & IAM & 6.67 & 8.75 & 6.80\\
   & MATTS & 6.01 & 7.60 & --\\
   & ML & 5.81 & 7.31 & --\\
  limaspermidine & IAM & 13.35 & 15.48 & 13.98\\
   & MATTS & 13.40 & 15.70 & --\\
   & ML & 13.25 & 15.48 & --\\
  quartz & IAM & 5.62 & 7.52 & 5.71\\
   & MATTS (spherical) & 5.60 & 7.47 & --\\
   & ML & 5.38 & 7.16 & --\\
  albite & IAM & 9.37 & 10.64 & 9.31\\
   & MATTS (spherical) & 9.36 & 10.62 & --\\
   & ML & 9.01 & 10.18 & --\\
  \bottomrule
  \end{tabular}
\end{table}

\subsection{DFT check of the mineral densities}
\label{ssec:mineraldft}

Silicates are outside the MATTS types and have few close analogs in the molecular training data,
so the ML density of quartz and albite was compared with DFT at the reference level of the model on
clusters cut from the crystals; the ML charges of the central atoms agree with DFT to within
0.010~e. Each cluster is built around one central Si, Al or Na site at the crystal geometry; for Si and Al
it contains the tetrahedral (T) atoms within one or two T--O--T links of the central atom (5T and
15T or 17T clusters, labeled by their number of T atoms), with hydrogen caps at 0.96~\AA{} along the cut bonds and Na counterions where
needed for neutrality (33--105 atoms). The clusters were computed
with $\omega$B97M-V/def2-TZVPD in gpu4pyscf~\cite{wu2025gpu4pyscf,pyscf2020}, and the DFT density
was fitted on the auxiliary basis of the model in the Coulomb metric and passed through the same
Hirshfeld routine as the ML density, which the model predicts for the same clusters. The ML charges
of the central atoms in the periodic crystals, used in the refinements, differ from the DFT values
of the larger clusters by at most 0.04~e. Table~\ref{stab:mineraldft} gives the charges of the central
atom and the scattering-factor error. The ML charges are within 0.010~e of DFT for the central atoms and
within 0.005~e for the oxygen atoms bonded to them, and below
$\sin\theta/\lambda=0.4$~\AA$^{-1}$ the RMS difference of the ML and DFT scattering factors is at most
2\,\% of the IAM--DFT difference. The DFT central charges of the one-shell and two-shell clusters of
each site agree to 0.001~e. The reference is density-fitted DFT in PySCF, whereas OMol25 was
computed with ORCA; the clusters are unrelaxed and hydrogen-capped, so the agreement holds for
clusters cut from the crystals; and the SCF of one albite cluster (Al, 89 atoms) was started from an atomic
initial guess. All SCF calculations were converged to $10^{-7}$~Ha.

\begin{table}[tb]
  \centering\small
  \caption[Mineral clusters: ML against DFT charges]{Hirshfeld charge of the central atom of mineral clusters with DFT
    ($\omega$B97M-V/def2-TZVPD) and its ML error, ML error of the mean charge of the bonded oxygen
    atoms (O$_1$), and RMS ML--DFT difference of the central-atom scattering factor below
    $\sin\theta/\lambda=0.4$~\AA$^{-1}$ relative to the IAM--DFT difference.}
  \label{stab:mineraldft}
    \begin{tabular}{lrrrrr}
  \toprule
  cluster & atoms & $q_\mathrm{DFT}$ (e) & ML$-$DFT (e) & O$_1$ ML$-$DFT (e) & $f$ error (\%) \\
  \midrule
  quartz, Si, 5T & 33 & 0.582 & $+0.000$ & $-0.006$ & 1.0 \\
  quartz, Si, 17T & 105 & 0.582 & $-0.004$ & $-0.003$ & 0.7 \\
  albite, Si, 5T & 34 & 0.557 & $-0.009$ & $-0.001$ & 1.2 \\
  albite, Si, 15T & 92 & 0.558 & $+0.000$ & $+0.004$ & 0.3 \\
  albite, Al, 5T & 34 & 0.485 & $-0.007$ & $-0.005$ & 1.3 \\
  albite, Al, 15T & 89 & 0.484 & $-0.003$ & $-0.002$ & 0.6 \\
  albite, Na, 10T & 69 & 0.261 & $-0.008$ & $-0.003$ & 2.0 \\
  \bottomrule
  \end{tabular}%
\end{table}

\subsection{Protein microED}
\label{ssec:microed}

The two protein microED data sets test whether the aspherical gain survives in kinematical
refinements of proteins; on neither is $R_\mathrm{free}$ lower with ML than with the IAM.

\paragraph{Proteinase K (7SKX).} A CIF-converted SHELXL model (1.5~\AA) was refined kinematically in the
GPU engine, with \texttt{SWAT} and without \texttt{EXTI} (SHELXL does not combine the two). The
deposit holds only merged intensities, and dynamical refinement needs the intensities of each frame.
The \texttt{RIGU} esd scale (Section~\ref{ssec:refroutes}) was scanned against $R_\mathrm{free}$
(Table~\ref{stab:skxrigu}).

\begin{table}[tb]
\centering\small
\caption[Proteinase K (7SKX): \texttt{RIGU} scan]{Proteinase K 7SKX, kinematical refinement: $R_\mathrm{free}$ (\%, free set of 5\,\% of the
  reflections) against the \texttt{RIGU} esd scale, the factor that multiplies the esds of the
  starting model.}
\label{stab:skxrigu}
\begin{tabular}{l*{6}{c@{\hspace{1.2em}}}}
\toprule
\texttt{RIGU} esd scale & 0.2 & 0.4 & 0.8 & 1 (model) & 1.6 & 3.2\\
\midrule
IAM $R_\mathrm{free}$ (\%) & 18.87 & 18.75 & 19.09 & 19.19 & 19.56 & 20.07\\
ML $R_\mathrm{free}$ (\%) & 19.15 & 19.53 & 19.88 & 20.11 & 20.39 & 20.88\\
\bottomrule
\end{tabular}
\end{table}

$R_\mathrm{free}$ is lowest at scale 0.4 for the IAM and at 0.2 for ML, and the scale with the lowest
mean of the two, 0.2, is used for all 7SKX results. At this scale, $R_\mathrm{free}$ is 0.28 points
higher with ML than with the IAM, four times the restart standard deviation of up to 0.07 points
(Section~\ref{ssec:pdb}), and $R_1$ is 14.43\
(IAM), 14.53 (MATTS) and 14.24\,\% (ML).

The 233 water oxygens without hydrogens are left out of the density prediction and enter
as neutral spherical atoms, because the model, trained on complete molecules, gives a bare oxygen
a spurious charge, to which electron scattering is sensitive. They are found as oxygens with no
other atom within 1.7~\AA; every bonded oxygen has a neighbor well inside this distance, and the
nearest neighbor of a water oxygen lies beyond 2.4~\AA. The
lowest-angle shell (99--8~\AA) has $R_1$ above 50\,\% for both models (ML 63.3, IAM
63.3\,\%), since the single bulk-solvent term of \texttt{SWAT} describes it only
approximately.

\paragraph{Crambin (9PIS).} The authors' SHELXL model of 9PIS (0.85~\AA, 58 merged
crystals)~\cite{vasireddy2026} was refined in \texttt{SHELXL} through the \texttt{ABIN} route
(Section~\ref{ssec:refroutes}), with the instructions of the deposit (twin law, restraints, weights
and \texttt{CGLS} with 12 cycles) and with its free set, 1143 reflections that the
deposited model was not refined against. Each of ten rounds updates the ML term and runs the 12
cycles, and the IAM refinement runs the same ten rounds. $R_\mathrm{free}$ ($F>4\sigma(F)$,
870 reflections) is computed from a final run without cycles in which the free
reflections carry the solvent and ML contributions (Section~\ref{ssec:cv}). The interval of its
difference is a paired bootstrap over the free reflections (10\,000 resamples with replacement,
the same reflections for both models, 95\,\%).

\begin{table}[tb]
\centering\small
\caption[Crambin (9PIS): $R_\mathrm{free}$ on the deposited free set]{Crambin 9PIS, kinematical
  refinement in \texttt{SHELXL} with the model, instructions and free set of the deposit:
  $R_\mathrm{free}$ (\%, $F>4\sigma(F)$, 870 reflections) with the IAM and ML, and their
  difference in points with its 95\,\% paired bootstrap interval over the free reflections.}
\label{stab:pis}
\begin{tabular}{lccc}
\toprule
solvent model & IAM & ML & ML $-$ IAM \\
\midrule
deposited mask and \texttt{SWAT} & 10.43 & 10.23 & $-0.20$ [$-0.57$, $+0.18$] \\
\texttt{SWAT} & 16.46 & 16.04 & $-0.42$ [$-0.86$, $+0.01$] \\
\bottomrule
\end{tabular}
\end{table}

With the solvent mask of the deposit and \texttt{SWAT}, $R_\mathrm{free}$ is 10.43\,\%
with the IAM and 10.23\,\% with ML (Table~\ref{stab:pis}), and the interval of the
difference includes zero. The mask was computed by the depositors against the IAM structure factors
and from all reflections, the free ones included, so $R_\mathrm{free}$ with it is not independent
of the free set and likely favors the IAM. With \texttt{SWAT} alone, $R_\mathrm{free}$ is
16.46 and 16.04\,\%, but after the first round the IAM refinement gives the
same 16.04\,\%, so the difference of $-0.42$ points depends on the number
of rounds. On these data, ML and the IAM are not resolved in kinematical refinement.
\FloatBarrier
\section{Choice of atomic partition: Hirshfeld against RI}
\label{ssec:partition}

The auxiliary coefficients of the model also define an atomic partition (``RI partition''), in
which each basis function belongs to its center, and its tables build faster than the Hirshfeld
ones (Section~\ref{ssec:formfactors}). We use the Hirshfeld partition throughout, as in HAR: compared
on the same ML density with the same code (Table~\ref{stab:ri}), the RI partition is equivalent in
$R_1$ for X-ray data and in $R_\mathrm{free}$ for dynamical ED, and gives shorter X--H bonds. This section uses the structures and data sets of
Sections~\ref{ssec:small}--\ref{ssec:ed}.

On the 22 structures of Set A, with the same engine for both partitions, the median relative change of $R_1$ from Hirshfeld to RI is $-0.06$\,\% with riding hydrogens
and $-0.00$\,\% with free hydrogens, so both partitions give the same $R_1$, and the heavy atoms agree to
0.0001~\AA{} RMS. With free hydrogens, the RI partition gives shorter X--H bonds, by 6~m\AA{} on
average for polar (N--H, O--H) and 5~m\AA{} for C--H bonds, so that the 88 hydrogens with a
neutron reference deviate from it by 28~m\AA{} RMS, against 24~m\AA{} with Hirshfeld (bootstrap
95\,\% interval of the RMS difference $+1.7$ to $+5.5$~m\AA), and both are far below the
37 and 134~m\AA{} of MATTS and the IAM. The RI tables build
two to three times faster for these structures and 2.5 times faster for crambin, but a whole small-molecule
refinement is only a quarter to a third faster. For crambin (1EJG, \texttt{SWAT}),
$R_1$ with riding hydrogens is 7.57 (Hirshfeld) and 7.57\,\% (RI),
$R_\mathrm{free}$ and the median $|\Delta\mathrm{MSDA}|$ are equal within the restart noise, and
after 30 restarts of the free-hydrogen refinement the X--H distances deviate from the neutron
values by a median of 14.2 and 18.4~m\AA{} and an RMS of 95 and 101~m\AA{}
(last restart, outliers excluded as in Section~\ref{ssec:crambin}; the Hirshfeld chain is independent of the one of
Section~\ref{ssec:crambin}, which has the same settings and an RMS of 95~m\AA).

In dynamical ED, the pooled 5-fold $R_\mathrm{free}$ of the five data sets does not differ significantly between the partitions.

In ED, the two partitions differ through their net charges, and those of the RI partition are not
physical atomic charges. Without displacement parameters, both partitions give the
same structure factor of the cell (to $10^{-4}$ relative); the partition enters a refinement only
through the displacement factor of each atom, which in ED weights the large RI charges through the
$q^{-2}$ term of the Mott--Bethe formula. Charges fitted to the ML structure factors
(Section~\ref{ssec:kintyr}) therefore do not depend on the partition.

\begin{table*}[tb]
  \centering\small
  \caption[Hirshfeld against RI partition]{Hirshfeld against RI partition of the same ML density, same code for both. $\Delta$ is
    RI minus Hirshfeld. X--H: free hydrogen distance minus the neutron value, for the 88 hydrogens
    of the ten Set A structures with a neutron reference and for the 217 hydrogens of crambin
    (median and RMS). The change in
    $R_1$ for Set A is the median relative change (\%) with riding and free hydrogens.}
  \label{stab:ri}
    \begin{tabular}{llrr}
  \toprule
  data & quantity & Hirshfeld & RI \\
  \midrule
  Set A (22) & $\Delta R_1$, riding / free H (\%) &  & $-0.06$ / $-0.00$ \\
    & X--H RMS (m\AA) & 24 & 28 \\
  crambin & $R_1$, riding H (\%) & 7.57 & 7.57 \\
    & X--H median / RMS (m\AA) & 14.2 / 95 & 18.4 / 101 \\
  \bottomrule
  \end{tabular}%
\end{table*}
\FloatBarrier
\section{Data sources and licenses}
\label{ssec:data}

Table~\ref{stab:data} lists the diffraction data used in this work. Data that cannot be redistributed (CSD neutron references, MATTS2021 tables, large public records) are replaced in the Zenodo archive by fetch scripts with checksums. Molecular structures in the figures were rendered with UCSF ChimeraX~\cite{meng2023chimerax}. \texttt{SHELXL} is free for academic use and requires a license for commercial use; the MATTS2021 databank used for the comparisons is licensed for non-commercial use only and is not distributed with \texttt{formfactory}.

{\small
\newcommand{\cell}[2]{\parbox[t]{#1\textwidth}{\raggedright #2\strut}}
\begin{longtable}{lll}
  \caption[Diffraction data and sources]{Diffraction data used in this work, with the radiation and the source of the data and,
    where used, of the neutron reference structure. COD and CSD identifiers are those of the Crystallography
    Open Database and the Cambridge Structural Database.}\label{stab:data}\\
  \toprule
  data & radiation & source \\
  \midrule\endfirsthead
  \toprule
  data & radiation & source \\
  \midrule\endhead
  \bottomrule\endfoot
  Set A, 22 structures & X-ray & Dittrich et al.~\cite{dittrich2025} \\
  \quad neutron reference, L-alanine (60~K) & neutron & Wilson et al.~\cite{wilson2005}; COD 7050084 \\
  \quad neutron reference, $\alpha$-glycine (288~K) & neutron & Langan et al.~\cite{langan2002glycine}; COD 2103307 \\
  \cell{0.34}{\quad neutron reference, L-histidine, monoclinic and orthorhombic (5~K)} & neutron & Novelli et al.~\cite{novelli2021histidine}; COD 2108876, 2108879 \\
  \quad neutron reference, ibuprofen (100~K) & neutron & Shankland et al.~\cite{shankland1997ibuprofen}; COD 2006278 \\
  \quad neutron reference, acetamide (23~K) & neutron & Jeffrey et al.~\cite{jeffrey1980acetamide}; COD 9014907 \\
  \quad neutron reference, DL-serine (295~K) & neutron & Frey et al.~\cite{frey1973serine}; CSD DLSERN11 \\
  \quad neutron reference, L-threonine (295~K) & neutron & Ramanadham et al.~\cite{ramanadham1973threonine}; CSD LTHREO02 \\
  \quad neutron reference, RDX (295~K) & neutron & Choi and Prince~\cite{choi1972rdx}; CSD CTMTNA \\
  \cell{0.34}{\quad neutron reference, \emph{N}-acetyl-L-4-hydroxyproline monohydrate (9~K)} & neutron & L\"ubben et al.~\cite{luebben2014huiso}; CCDC 977814 \\
  17 refinements & X-ray & Jha et al.~\cite{jha2023} \\
  L-alanine, 23~K & X-ray & Destro et al.~\cite{destro1988}; neutron, Wilson et al.~\cite{wilson2005} \\
  tri-aspartic acid trihydrate, 8~K & X-ray & Sankolli et al.~\cite{sankolli2025} \\
  short hydrogen bonds & X-ray & Crystallography Open Database \\
  \cell{0.34}{\quad neutron structures of the COD comparison (54 structures, 132 bonds)} & neutron & \cell{0.48}{COD 1504370--1504374~\cite{piccoli2008tetraacetylethane}; 1506833--1506836~\cite{vishweshwar2004pyrazine}; 1516479--1516482~\cite{harrison2003microwave}; 2000705~\cite{mcmullan1992methanolate}; 2015236, 2015237~\cite{cowan2006cocrystals}; 2021334, 2021335~\cite{truong2018disorder}; 2100301--2100305~\cite{cowan2005pyridinedicarboxylic}; 2100593, 2100594~\cite{moggach2006serine}; 2101219--2101221~\cite{gao1994suberic}; 2101232~\cite{lebas1994cyclodextrin}; 2101544~\cite{wozniak1996naphthalene}; 2101911~\cite{cohen1997spermine}; 2102809~\cite{chitra2007glycinium}; 2103592~\cite{evdokimov2001furanosides}; 2103684~\cite{bilton2001gemalkynol}; 2103748~\cite{imamura2001cyclodecaamylose}; 2103961~\cite{madsen2003xylitol}; 2104046--2104048~\cite{mcmullan2008malonic}; 2105443, 2105942~\cite{galloismontbrun2013cyclodextrin}; 2105676~\cite{herbstein1999benzoylacetone}; 2108009~\cite{kostansek1972urea}; 2300356~\cite{chakoumakos2011hfir}; 2300393~\cite{krebs2001ephedrine}; 2312083, 2312084~\cite{kawasaki2022raffinose}; 7053822--7053827~\cite{thomas2009dibenzoylmethane}; 7225677~\cite{sovago2016chloranilic}} \\
  \cell{0.34}{\quad pairs with an X-ray and a neutron structure} & both & \cell{0.48}{benzene-1,2,4,5-tetracarboxylic acid : 4,4$'$-bipyridyl (1:2), X-ray COD 2104013 (30~K), neutron COD 2104010, 2104011~\cite{cowan2003bipyridyl}; benzoylacetone, X-ray COD 2105675 (8.4~K), neutron COD 2105676 (20~K)~\cite{herbstein1999benzoylacetone}; L-phenylalaninium hydrogen maleate, X-ray COD 2310143 (25~K), neutron COD 2310144 (12~K)~\cite{woinska2014maleate}; compound 1 of Truong et al., X-ray COD 2021336 (170~K), neutron COD 2021334, 2021335~\cite{truong2018disorder}; L-histidine, X-ray COD 2108882 (5~K), neutron COD 2108876 (5~K)~\cite{novelli2021histidine}} \\
  crambin 1EJG & X-ray & \cell{0.48}{PDB; Jelsch et al.~\cite{jelsch2000}; neutron, PDB 4FC1 at 290~K, Chen et al.~\cite{chen2012}} \\
  aldose reductase 1US0 & X-ray & PDB; Howard et al.~\cite{howard2004} \\
  protein entries below 0.8~\AA & X-ray & PDB (Table~\ref{stab:pdb}) \\
  \cell{0.34}{$\alpha$-glycine, limaspermidine, quartz, albite} & 3D ED & Klar et al.~\cite{klar2023}, Zenodo 7185657 \\
  L-tyrosine, one crystal & 3D ED & Kumar et al.~\cite{kumar2025tyrosine}, Zenodo 16752042 \\
  \cell{0.34}{L-tyrosine, L-histidine, ciprofloxacin$\cdot$HCl} & 3D ED & \cell{0.48}{Mahmoudi et al.~\cite{mahmoudi2025}, CCDC 2364979, 2365033, 2365064--2365072, 2365077, 2365081--2365083, 2365108, 2365161--2365163, 2365166, 2365167, 2427850} \\
  proteinase K 7SKX & microED & PDB \\
  crambin 9PIS & microED & \cell{0.48}{PDB; Vasireddy et al.~\cite{vasireddy2026}, Zenodo 17604193} \\
\end{longtable}}

\end{document}